\documentclass[12pt]{article}

\usepackage[nodisplayskipstretch]{setspace}
\usepackage{hyperref}
\usepackage{mathtools}
\usepackage{amsmath, amssymb, amsthm, eqnarray}
\usepackage{braket}
\usepackage{esvect}
\usepackage{xcolor}
\usepackage{bm}
\usepackage{pgf}
\usepackage{pdfpages}
\usepackage{algorithm}
\usepackage{algpseudocode}
\usepackage{ifdraft}
\usepackage{multirow}
\usepackage{multicol}
\usepackage{array}
\usepackage[numbers,sort&compress]{natbib}
\usepackage{titlesec}
\usepackage{graphicx}
\usepackage{subcaption}
\usepackage{graphicx}
\usepackage{tikz}
\usepackage{tikz-cd}
\usetikzlibrary{calc}
\usepackage{etoolbox}
\usepackage{xparse}
\usepackage{pdflscape}
\usepackage{mathdots}
\usepackage{longtable}
\usepackage{makecell}
\usepackage{accents}
\usepackage{dsfont}
\usepackage{enumerate}
\usepackage{mathrsfs}
\usepackage{float}
\usepackage[normalem]{ulem}
\usepackage[mathcal]{eucal}
\usepackage{verbatim}  
\usepackage{nccmath}
\usepackage[a4paper,margin=2cm,bottom=3cm]{geometry} 
\usepackage{xcolor}
\usepackage{tabularx}
\usepackage{authblk}
\usepackage{wasysym}
\usepackage{pgfplots}
\usepackage[nosort]{cleveref}
\usepackage{thm-restate}
\pgfplotsset{compat=1.17}
\usepgfplotslibrary{groupplots}
\usepackage{xurl}     
\usepackage{stfloats} 

\newcommand{\calF}{\mathcal F}

\newcommand{\calP}{\mathcal P}

\newcommand{\calV}{\mathcal V}
\newcommand{\calW}{\mathcal W}

\newcommand{\bbF}{\mathbb F}

\newcommand{\bbP}{\mathbb P}

\DeclareMathOperator{\im}{im}
\DeclareMathOperator{\coim}{coim}

\DeclareMathOperator{\coker}{coker}
\DeclareMathOperator{\cw}{cw}
\DeclareMathOperator{\rw}{rw}

\DeclareMathOperator{\supp}{\text{supp}}

\newcommand{\torsq}{\mathrm{TC}^{\square}}
\newcommand{\torhon}{\mathrm{TC}^{\varhexagon}}
\newcommand{\tortri}{\mathrm{TC}^{\triangle}}

\newcommand{\cc}{\mathrm{CC}}

\newcommand{\id}{I}

\newcommand{\inv}{^{-1}}
\newcommand{\p}{^\prime}

\newcommand{\abs}[1]{\left\lvert #1 \right\rvert}

\newcommand{\0}{\emptyset}

\newcommand{\nkd}[3]{$[\![#1,#2,#3]\!]$}
\DeclareMathOperator{\Ima}{im}
\newif\iffinal
\finalfalse
\iffinal
  \newcommand{\abhi}[1]{}
  \newcommand{\mv}[1]{}
  \newcommand{\etienne}[1]{}
  \newcommand{\luke}[1]{}
\else
  \newcommand{\abhi}[1]{\textcolor{magenta}{Abhishek: #1}}
  \newcommand{\mv}[1]{\textcolor{teal}{Mike: #1}}
  \newcommand{\etienne}[1]{\textcolor{blue}{Etienne: #1}}
  \newcommand{\luke}[1]{\textcolor{cyan}{Luke: #1}}
\fi

\newtheorem{thm}{Theorem}
\newtheorem{prop}{Proposition}
\newtheorem{lem}{Lemma}
\newtheorem{cor}{Corollary}

\theoremstyle{definition}
\newtheorem{dfn}{Definition}

\newtheorem{rmk}{Remark}

\iffinal\newcommand{\lu}[1]{}\else\newcommand{\lu}[1]{{\color{violet}LU: #1}}\fi

\newcounter{diagram}
\crefname{diagram}{diagram}{diagrams}
\Crefname{diagram}{Diagram}{Diagrams}

\NewDocumentEnvironment{diagram}{ o }{%
	\par\medskip\centering
}{%
	\par\refstepcounter{diagram}%
	\medskip
	\textbf{Diagram}\IfValueT{#1}{: #1}\par\medskip
}

\NewDocumentEnvironment{hexgrid}{ O{1} }{%
	\begin{tikzpicture}[scale=#1, every node/.style={inner sep=0pt}]
	\normalfont
}{%
	\end{tikzpicture}
}

\newcolumntype{Y}{>{\vcenter\bgroup\hbox\bgroup$}c<{$\egroup\egroup}}

\definecolor{ccred}{HTML}{D7191C}
\definecolor{ccblue}{HTML}{2244CC}
\definecolor{ccgreen}{HTML}{00A65A}

\colorlet{cdiff}{blue!70!black}            
\colorlet{cpertA}{orange!80!black}         
\colorlet{cpertB}{violet}                  
\colorlet{chomot}{magenta}                 
\colorlet{cdec}{green!50!black}            
\colorlet{czero}{gray!60}                  
\tikzset{
  homot/.style={chomot, dashed},
  zeromap/.style={czero, -},
}
\tikzset{hlift/.style={yshift=0.3em}}
\tikzcdset{every label/.append style={fill=white}}

\hypersetup{
    colorlinks=true,
    linkcolor=blue,
    citecolor=blue,
    urlcolor=blue,
    }

\makeatletter
\renewcommand\@maketitle{%
  \newpage\null\vskip -2.5em%
  \begin{center}%
    {\large\bfseries \@title \par}%
    \vskip 1em%
    {\normalsize\lineskip .5em\begin{tabular}[t]{c}\@author\end{tabular}\par}%
  \end{center}%
  \par\vskip 1em}
\makeatother

\titleformat*{\section}{\normalfont\Large\bfseries\raggedright}
\titleformat*{\subsection}{\normalfont\large\bfseries\raggedright}
\titleformat*{\subsubsection}{\normalfont\normalsize\bfseries\raggedright}

\makeatletter
\newcommand\mainfontsizes{%
\DeclareRobustCommand\normalsize{%
   \@setfontsize\normalsize\@xpt\@xiipt
   \abovedisplayskip 10\p@ \@plus2\p@ \@minus5\p@
   \abovedisplayshortskip \z@ \@plus3\p@
   \belowdisplayshortskip 6\p@ \@plus3\p@ \@minus3\p@
   \belowdisplayskip \abovedisplayskip
   \let\@listi\@listI}
\DeclareRobustCommand\small{%
   \@setfontsize\small\@ixpt{11}%
   \abovedisplayskip 8.5\p@ \@plus3\p@ \@minus4\p@
   \abovedisplayshortskip \z@ \@plus2\p@
   \belowdisplayshortskip 4\p@ \@plus2\p@ \@minus2\p@
   \def\@listi{\leftmargin\leftmargini
               \topsep 4\p@ \@plus2\p@ \@minus2\p@
               \parsep 2\p@ \@plus\p@ \@minus\p@
               \itemsep \parsep}%
   \belowdisplayskip \abovedisplayskip
}
\DeclareRobustCommand\footnotesize{%
   \@setfontsize\footnotesize\@viiipt{9.5}%
   \abovedisplayskip 6\p@ \@plus2\p@ \@minus4\p@
   \abovedisplayshortskip \z@ \@plus\p@
   \belowdisplayshortskip 3\p@ \@plus\p@ \@minus2\p@
   \def\@listi{\leftmargin\leftmargini
               \topsep 3\p@ \@plus\p@ \@minus\p@
               \parsep 2\p@ \@plus\p@ \@minus\p@
               \itemsep \parsep}%
   \belowdisplayskip \abovedisplayskip
}
\DeclareRobustCommand\scriptsize{\@setfontsize\scriptsize\@viipt\@viiipt}
\DeclareRobustCommand\tiny{\@setfontsize\tiny\@vpt\@vipt}
\DeclareRobustCommand\large{\@setfontsize\large\@xiipt{14}}
\DeclareRobustCommand\Large{\@setfontsize\Large\@xivpt{18}}
\DeclareRobustCommand\LARGE{\@setfontsize\LARGE\@xviipt{22}}
\DeclareRobustCommand\huge{\@setfontsize\huge\@xxpt{25}}
\DeclareRobustCommand\Huge{\@setfontsize\Huge\@xxvpt{30}}

\def\@listI{\leftmargin\leftmargini
            \parsep 4\p@ \@plus2\p@ \@minus\p@
            \topsep 8\p@ \@plus2\p@ \@minus4\p@
            \itemsep4\p@ \@plus2\p@ \@minus\p@}
\normalsize}
\newcommand\appendixfontsizes{%
\DeclareRobustCommand\normalsize{%
   \@setfontsize\normalsize\@xiipt{14.5}%
   \abovedisplayskip 12\p@ \@plus3\p@ \@minus7\p@
   \abovedisplayshortskip \z@ \@plus3\p@
   \belowdisplayshortskip 6.5\p@ \@plus3.5\p@ \@minus3\p@
   \belowdisplayskip \abovedisplayskip
   \let\@listi\@listI}
\DeclareRobustCommand\small{%
   \@setfontsize\small\@xipt{13.6}%
   \abovedisplayskip 11\p@ \@plus3\p@ \@minus6\p@
   \abovedisplayshortskip \z@ \@plus3\p@
   \belowdisplayshortskip 6.5\p@ \@plus3.5\p@ \@minus3\p@
   \def\@listi{\leftmargin\leftmargini
               \topsep 9\p@ \@plus3\p@ \@minus5\p@
               \parsep 4.5\p@ \@plus2\p@ \@minus\p@
               \itemsep \parsep}%
   \belowdisplayskip \abovedisplayskip
}
\DeclareRobustCommand\footnotesize{%
   \@setfontsize\footnotesize\@xpt\@xiipt
   \abovedisplayskip 10\p@ \@plus2\p@ \@minus5\p@
   \abovedisplayshortskip \z@ \@plus3\p@
   \belowdisplayshortskip 6\p@ \@plus3\p@ \@minus3\p@
   \def\@listi{\leftmargin\leftmargini
               \topsep 6\p@ \@plus2\p@ \@minus2\p@
               \parsep 3\p@ \@plus2\p@ \@minus\p@
               \itemsep \parsep}%
   \belowdisplayskip \abovedisplayskip
}
\DeclareRobustCommand\scriptsize{\@setfontsize\scriptsize\@viiipt{9.5}}
\DeclareRobustCommand\tiny{\@setfontsize\tiny\@vipt\@viipt}
\DeclareRobustCommand\large{\@setfontsize\large\@xivpt{18}}
\DeclareRobustCommand\Large{\@setfontsize\Large\@xviipt{22}}
\DeclareRobustCommand\LARGE{\@setfontsize\LARGE\@xxpt{25}}
\DeclareRobustCommand\huge{\@setfontsize\huge\@xxvpt{30}}
\let\Huge=\huge

\def\@listI{\leftmargin\leftmargini
            \parsep 5\p@  \@plus2.5\p@ \@minus\p@
            \topsep 10\p@ \@plus4\p@   \@minus6\p@
            \itemsep5\p@  \@plus2.5\p@ \@minus\p@}
\normalsize}
\makeatother

\tikzstyle{none}=[]

\tikzstyle{node}=[circle, fill=black, minimum size=0.5em]
\tikzstyle{graynode}=[circle, fill=gray, minimum size=0.5em]

\tikzstyle{blacklabelednode}=[circle, text=white, fill=black, draw=black, inner sep=2pt]

\tikzstyle{rednode}=[circle, text=white, fill=ccred, minimum size=0.5em]
\tikzstyle{bluenode}=[circle, text=white, fill=ccblue, minimum size=0.5em]
\tikzstyle{greennode}=[circle, text=white, fill=ccgreen, minimum size=0.5em]

\tikzstyle{emptynode}=[circle, draw=black, thick, fill=white, minimum size=1.5em]

\tikzstyle{edgelabel}=[fill=white, inner sep=1pt]
\tikzstyle{blackedgelabel}=[fill=white, draw=black, text=black, inner sep=2pt]

\tikzstyle{bond}=[gray, thick]
\tikzstyle{graybond}=[gray!35, thick]

\tikzstyle{gridline}=[gray!35, thin]

\tikzstyle{redbond}=[ccred, thick]
\tikzstyle{bluebond}=[ccblue, thick]
\tikzstyle{greenbond}=[ccgreen, thick]

\tikzstyle{fillgray}=[gray!30, text=black]
\tikzstyle{fillred}=[ccred!30, text=ccred!90!black]

\title{A General Framework for Decoding Equivalences}
\author[1,4]{Etienne~Stock\footnote{etienne.stock@inria.fr}}
\author[2]{Abhishek~Rajput\footnote{abhishek.rajput@maths.ox.ac.uk}}
\author[3,4]{Lucas~Berent}
\author[4]{Robert~Wille}
\author[1]{Michael~Vasmer\footnote{michael.vasmer@inria.fr}}
\affil[1]{Équipe-projet COSMIQ, Centre Inria de Paris, France}
\affil[2]{Mathematical Institute, Oxford University, United Kingdom}
\affil[3]{Iceberg Quantum, Germany}
\affil[4]{Technical University Munich, Germany}
\date{}

\begin{document}

\mainfontsizes
\setlength{\parskip}{0pt}
\setlength{\emergencystretch}{3em}
\addtocontents{toc}{\protect\setcounter{tocdepth}{-10}}
\twocolumn[
  \begin{@twocolumnfalse}
    \maketitle
    \vspace{-2.6em}
    \begin{center}
    \begin{minipage}{0.85\textwidth}
    \setlength{\parindent}{1.5em}\setlength{\parskip}{0pt}
    \setlength{\baselineskip}{11pt}\noindent\ignorespaces
     Designing fast, accurate, and flexible decoders is a central challenge in fault-tolerant quantum computing.
     While the structure of some quantum codes can be leveraged to develop efficient decoding algorithms for them, constructing accurate and fast decoders for a general quantum code is a hard problem.
     One way around this is to exploit relations between quantum codes induced by local deformations: if a code is related in this way to another code with a good decoder, we can map the decoding problem to the latter, solve it there, and map the solution back.
     Here we provide a general and formal framework for such decoding equivalences.
     We characterize under which conditions a decoding equivalence preserves a non-zero threshold and show how such equivalences for code-capacity noise can be extended to the more general setting of data and measurement noise.
     We also construct decoding equivalences for common homological constructions in quantum error correction including the tensor product of a quantum and a classical code, for which we can map the decoding problem to either tensor factor under certain assumptions on the classical code.
     Finally, we complement our formal results with numerical decoding simulations to investigate the performance of the decoders obtained from these equivalences.
     Our results provide a flexible framework for building and analyzing decoders for quantum codes.
    \par
    \end{minipage}
    \end{center}
    \vspace{1.5em}
  \end{@twocolumnfalse}
]
{\renewcommand\thefootnote{\fnsymbol{footnote}}%
\footnotetext[1]{etienne.stock@inria.fr}%
\footnotetext[2]{abhishek.rajput@maths.ox.ac.uk}%
\footnotetext[3]{michael.vasmer@inria.fr}%
}

\section{Introduction}

To perform error correction in a stabilizer code~\cite{gottesman1997stabilizer}, we measure parity-check operators corresponding to the stabilizers of the code.
This gives a list of measurement results called the (error) syndrome, which reveals partial information about the error that occurred.
A classical algorithm called the decoder then processes the syndrome and returns a recovery operator; error correction is successful if the recovery operator differs from the error by a stabilizer.
To be used in a fault-tolerant quantum computing architecture, a decoder should be fast, accurate, and flexible~\cite{battistel2023realtime}.

\begin{figure*}[t]
    \centering
    \captionsetup[subfigure]{position=top, justification=raggedright,
                         singlelinecheck=off,
                         labelsep=none, skip=2pt}
    \begin{subfigure}[t]{0.49\linewidth}
        \caption{}
        \label{fig:tanner-288-intro}
        \includegraphics[trim=0 0 12 0]{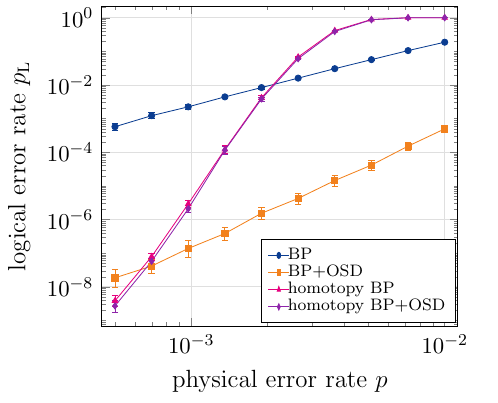}
    \end{subfigure}\hfill
    \begin{subfigure}[t]{0.49\linewidth}
        \caption{}
        \label{fig:threshold-tch-tc-intro}
        \includegraphics[trim=0 0 12 0]{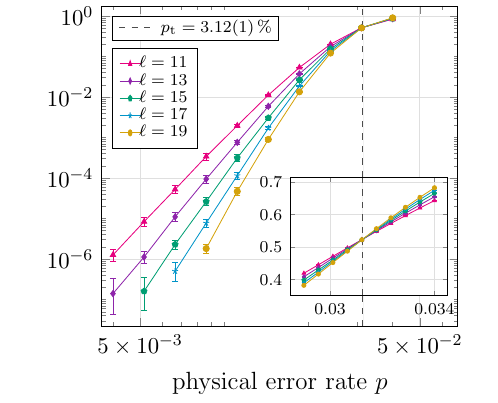}
    \end{subfigure}
    \caption{
        (a) Decoder comparison for a \nkd{288}{10}{20} quantum Tanner code under independent and identically distributed (i.i.d.)\ phenomenological noise with $20$ rounds of stabilizer measurement.
        We either decode the fault complex (BP and BP+OSD) or the quantum Tanner code (homotopy-BP and homotopy-BP+OSD), to which the decoding problem of the fault complex is mapped via a homotopy equivalence.
        Homotopy-BP outperforms BP for $p \lesssim 0.15\%$ and BP+OSD for $p \lesssim 0.05\%$.
        (b) Threshold simulation of the fault complex family $\{\mathrm{TC}(\ell)_\bullet \otimes \mathrm{Ham}^*_\bullet\}_\ell$, where $\mathrm{TC}(\ell)_\bullet$ is the distance-$\ell$ toric code and $\mathrm{Ham}_\bullet$ is the $[7,4,3]$ Hamming code.
        The homotopy decoder maps errors on the fault complex to the toric code; we estimate a threshold of $p_\mathrm{t} = 3.12(1)\%$.
        Data points show maximum-likelihood logical error rates; error bars span rates with likelihood at least $0.1\%$ of the maximum.
    }
    \label{fig:introplots}
\end{figure*}

The difficulty of the decoding problem can strongly depend on the structure of a given quantum error-correcting code.
For example, the two-dimensional toric code and color code are two families of topological quantum codes that share many properties including geometrically local stabilizer generators and string-like logical operators~\cite{kitaev2003faulttolerant,Bombin_2006}.
Despite these similarities, the minimum-weight decoding problem for independent bit-flip and phase-flip noise in the toric code has a polynomial-time algorithm~\cite{dennis2002topological,edmonds1965paths}, whereas the same problem for the color code is NP-hard~\cite{gu2026color,walters2026minimum}.
Beyond being conceptually similar, the color code and the toric code are in fact equivalent in a more formal sense, that is, up to adding auxiliary qubits and applying local Clifford circuits~\cite{yoshida2011classification,bombin2012universal,kubica2015unfolding}.
This fact has been repeatedly exploited to develop decoders for the color code, e.g.,~\cite{delfosse2014decoding,Kubica2023efficientcolorcode,sahay2022decoder,gidney2023new}.
These decoders do not solve the minimum-weight decoding problem, so they avoid the complexity-theoretic obstruction mentioned above, but they nevertheless achieve good performance in practice\footnote{A complexity-theoretic justification of this is that the approximate decoding problem for the color code is in P~\cite{gu2026polynomialtime,walters2026approximately}.}.
This approach to decoder design was extended in recent works that leverage the isomorphism between two-dimensional topological translationally invariant codes and toric codes~\cite{bombin2012universal,haah2013commuting,haah2021classification} to provide decoding algorithms~\cite{tan2026generalizedmatchingdecoders2d,sahay2026matchingdecoderbivariatebicycle} for quantum low-density parity-check (qLDPC) codes such as bivariate bicycle codes~\cite{kovalev2013quantum,Bravyi_2024}.

Here, we develop a general framework for such decoding equivalences using the language of homological algebra, building on the well-known correspondence between Calderbank--Shor--Steane (CSS) codes~\cite{calderbank1996good,steane1996error,steane1996multipleparticle} and chain complexes over $\mathbb F_2$~\cite{freedmanProjectivePlanePlanar2001,kitaev2003faulttolerant,bombin2007homological,audoux2019tensor}.
Our work also relates to previous work on decoders for product codes~\cite{tillich2013quantum,zeng2019higherdimensional,breuckmann2021balanced,panteleev2022quantum}, where the code is decoded by mapping the problem to its factors~\cite{hastings2021fiber,evra2022decodable,quintavalle2022reshape,golowich2024decoding}.
Chain homotopies provide a notion of equivalence for chain complexes~\cite{Weibel_1994}, and if the chain complex of a CSS code A with a decoder is homotopy equivalent to that of another CSS code B, then the homotopy equivalence induces a decoder for code B~\cite{hastings2021fiber}.
This decoder maps a syndrome from code B to code A, applies the decoder for code A, and then maps the result back to code B.
We call such a decoder for code B a homotopy decoder, and it inherits the success guarantee of the decoder of code A up to constants that depend only on the sparsity of the chain maps.
We generalize this observation to local random errors and we characterize when a decoding equivalence preserves a non-zero error threshold.

We use a technical tool called the homological perturbation lemma (HPL)~\cite{Brown1967,Gugenheim1972} to construct explicit homotopy equivalences for common homological constructions in quantum error correction (QEC) such as the tensor product of a CSS code and a classical linear code~\cite{zeng2019higherdimensional,evra2022decodable,hillmann2025singleshot}, the mapping cone~\cite{Ide_2025}, and the height-2 mapping cone~\cite{yuan2025unified}.
As a proof-of-principle test of our framework, we decode the toric code on triangular and honeycomb lattices, represented as height-2 mapping cones, by homotopically mapping the problem to the toric code on a square lattice (the embedded code of the height-2 mapping cone).

In the presence of measurement errors, we typically need to repeat the stabilizer measurements for a number of rounds proportional to the code distance to ensure fault tolerance~\cite{dennis2002topological}.
It is known that repeated rounds of error correction can be captured by taking a tensor product of a CSS code chain complex and a repetition code~\cite{newman2020generating,okudaAnomalyInflowCSS2024,berent2024analog}.
The resulting chain complex is an example of a fault complex, and it describes the decoding problem for the phenomenological noise model, which includes data and measurement errors~\cite{hillmann2025singleshot}.
Since the homotopy relation for chain maps is preserved under the tensor product of complexes, it follows that if two CSS code chain complexes are homotopy equivalent, then their fault complexes are also homotopy equivalent.
This equivalence allows us to construct decoders for the fault complex of a code that is homotopy equivalent to copies of the toric code, using the fact that the toric code fault complex can be decoded using minimum-weight perfect matching (MWPM)~\cite{dennis2002topological}.
We numerically verify this for the example of decoding the fault complex of the color code via the fault complex of the toric code using explicit chain maps we construct for the morphing variant of the color code--toric code equivalence~\cite{Vasmer_2022}.

We also show that via our homotopy equivalences obtained from the HPL, a fault complex can be decoded using the decoders of its tensor product factors.
For example, the fault complex of a toric code can be decoded via MWPM on the underlying toric or repetition codes.
We demonstrate the utility of this approach by numerical simulations of decoding a quantum Tanner code~\cite{leverrier2022quantuma,leverrierDB} under phenomenological noise using belief propagation (BP)~\cite{mackay2004sparsegraph,poulin2008iterative}, achieving performance superior to BP with ordered statistics decoding (OSD), denoted by BP+OSD~\cite{panteleev2021degenerate,roffe2020decoding} for low physical error rates; see \Cref{fig:tanner-288-intro}.
This is surprising as the BP decoder operates on the underlying quantum Tanner code, and will therefore have a significant speed advantage over running BP+OSD on the full fault complex, which has an order of magnitude more nodes.
The fault complex formalism also incorporates tensor products of CSS codes and general linear codes, which can be used to describe protocols such as batched syndrome extraction~\cite{xu2025batched}.
As an example, we show numerically that the tensor product of a toric code and the $[7,4,3]$ Hamming code can be decoded via the toric code; see \Cref{fig:threshold-tch-tc-intro}.

In summary, our results reduce the problem of decoder design to that of finding a homotopy equivalence between a given code and another code with a good decoder.
For sparse homotopy equivalences, the homotopy decoder will be nearly as efficient as the original decoder, and its correctness guarantees are weakened by constants that depend only on the sparsity.
The framework applies to both codes and fault complexes, but an important open question is how it can be extended to decoding logical operations, which would enable homotopy decoders for fault-tolerant quantum computation.

The remainder of the manuscript is structured as follows: we prove results about homotopy decoders in \Cref{sec:homotopydecoders} using the relevant notions from homological algebra and noise models provided in \Cref{sec:prelims}, with additional decoder properties proved in \Cref{sec:extra-decoder-props}.
\Cref{sec:ThresholdThm} proves under what conditions these decoders have a threshold for local stochastic noise.
\Cref{sec:Applications} shows the numerical results on decoding equivalences between different toric code lattices, between the color code and two copies of the toric code, and between a fault complex and its underlying tensor product factors obtained from applying the homotopy equivalences proved in \Cref{sec:HPLdecomps,sec:CellTCH2cone,sec:colorcodemorphing}.
We conclude with comments about future directions in \Cref{sec:Conclusion}.

\section{Homotopy Decoders}
\label{sec:homotopydecoders}

The notion of a chain homotopy provides a natural equivalence for chain maps: when two chain maps $f_\bullet \colon A_\bullet \to B_\bullet$ and $f'_\bullet \colon A_\bullet \to B_\bullet$ are chain homotopic, they induce the same maps in homology.
In what follows, we specifically deal with the notion of a homotopy equivalence.
This is a chain map that has a two-sided inverse up to homotopy, which implies that the maps they induce in homology are inverses of each other and therefore isomorphisms.
This raises the following question: if two CSS codes are related by a homotopy equivalence, what does this imply about their code properties?

In this section, we first detail how the parameters of CSS codes that are homotopy equivalent are related.
We then investigate the question of how a homotopy equivalence between a CSS code $A_\bullet$ with a decoder and another CSS code $B_\bullet$ induces a decoder for $B_\bullet$.
Finally, we prove a generalization of this statement for tensor product codes whose component codes are homotopy equivalent.
While some of these properties are known in the literature, we restate them in our formalism for completeness and convenience.
Background on homotopy equivalences is provided in \Cref{sec:prelims}; 
see in particular Definitions~\ref{dfn:homotopy} and~\ref{dfn:homotopy-equiv}, and \Cref{lem:homtopInduceHomology}.

First, note that if $A_\bullet$ and $B_\bullet$ are \nkd{n_A}{k_A}{d_A} and \nkd{n_B}{k_B}{d_B} CSS codes, respectively, that are homotopy equivalent, then $k_A = k_B$ since these codes are related by chain maps that induce isomorphisms in homology.
Chain homotopy equivalences do not constrain $n_A$ and $n_B$ in the same way and they can generally be different from each other.
However, we show that homotopy equivalences do preserve the code distance up to constant factors.

Let $f \colon V \to W$ be a linear map.
We define the maximum column and maximum row weight of $f$ as
\begin{equation*}
    \cw(f) = \max_j |f(v_j)|, \quad \rw(f) = \max_i \abs{f^T(w_i)},
\end{equation*}
where $v_j$ and $w_i$ denote the $j$-th and $i$-th standard basis vector of $V$ and $W$.
\begin{thm}
    \label{thm:HomEquivdistbound}
    Let $f_\bullet \colon B_\bullet \to A_\bullet$ be a homotopy equivalence between CSS codes $A_\bullet$ and $B_{\bullet}$ with parameters \nkd{n_A}{k_A}{d_A} and \nkd{n_B}{k_B}{d_B}, respectively.
    Suppose $w_\mathrm{c} = \cw(f_1)$.
    Then $d_B \geq d_A/w_\mathrm{c}$.
\end{thm}

\begin{proof}
    Let $[x]$ be a non-trivial homology class in $H_1(B_\bullet)$ with a representative $x$ such that $|x| = d_B$ and consider $f_1(x)$.
    Then $f_1(x) \in [f_1(x)] = \hat{f}_1([x])$.
    Since $\hat{f}_1$ is an isomorphism of first homology groups by our homotopy-equivalence assumption (see \Cref{lem:homtopInduceHomology}), $\hat{f}_1([x]) \neq 0$.
    Thus, $f_1(x)$ represents a non-trivial logical operator in $A_\bullet$.

    Write $y = f_1(x)$.
    Then
    \begin{align*}
        |y| &= \Big|\sum_j x_j f_1(v_j)\Big| \leq \sum_j x_j |f_1(v_j)| \\
            &\leq w_\mathrm{c}|x| = w_\mathrm{c}d_B,
    \end{align*}
    where $\{v_j\}_j$ is the canonical basis of $B_1$.
    Since $d_A \leq |y|$, we then have $d_A \leq w_\mathrm{c}d_B$ or equivalently $d_B \geq d_A/w_\mathrm{c}$.
\end{proof}

\begin{rmk}
    It suffices to require that $f_\bullet$ induces an injection in homology groups for this argument to hold; this is guaranteed if $f_\bullet$ has a homotopy left-inverse $g_\bullet \colon A_\bullet \to B_\bullet$, i.e., $g_\bullet \circ f_\bullet \sim \id^B_\bullet$.
    This result also implies that if a CSS code has large distance and is homotopy equivalent with sparse chain maps to another code, then the other code will also have a large distance.
\end{rmk}

The existence of a homotopy equivalence between two CSS codes also guarantees a certain notion of a decoding equivalence between them.
We first give a more formal definition of a decoding function.
\begin{dfn}[Decoding Function]
A \textit{decoding function} for a CSS code $A_\bullet$ with distance $d_A$ is a map $D_A \colon \im(\partial^A_1) \to A_1$ such that for all vectors $e \in A_1$ with $|e| <  r\,d_A$, where $r$ is some constant greater than $0$, we have
    \begin{equation}
        \label{eq:decodingeqn}
        [D_A(\partial_1^A(e))-e] = [0].
    \end{equation}
\end{dfn}

The largest constant $r>0$ such that \eqref{eq:decodingeqn} is still satisfied is referred to as the decoding radius of the decoding function $D_A$.
We also note that for CSS codes, one can define another decoding function $D'_A \colon \im((\partial^A_2)^T) \to A_1$ that handles $X$ errors if $D_A$ handles $Z$ errors (or vice versa).
We primarily consider the $Z$ error case throughout the paper without loss of generality, since the other case follows from identical arguments.

A common example of a decoding function is the minimum-weight decoder~\cite{dennis2002topological}, which is known to have a decoding radius of $1/2$ (see \Cref{prop:min-weight-decoding-radius}).

\begin{dfn}[Minimum-Weight Decoding Function]
\label{dfn:minwgtDF}
A \textit{minimum-weight decoding function} for a CSS code $A_\bullet$ is a decoding function $D_A$ such that for any error vector $e \in A_1$,
\[
    D_A(\partial_1^A(e)) = \mathrm{argmin}_{e'\in (\partial^A_1)^{-1}(\partial^A_1(e))} \ |e'|.
\]
\end{dfn}
Additional examples of decoding functions that often appear in our work and their properties are provided in \Cref{sec:extra-decoder-props}.

We now show that homotopy equivalences preserve the decoding radius up to constants under code-capacity noise.
A version of the following theorem was originally proved in Ref.~\cite{hastings2021fiber}.
\begin{thm}
    \label{thm:decoder_by_quasiisomorphism}
    Let $A_\bullet, B_\bullet$ be two CSS codes with distances $d_A$ and $d_B$, respectively, $f_\bullet \colon B_\bullet \to A_\bullet$ a homotopy equivalence with homotopy inverse $g_{\bullet} \colon A_{\bullet} \rightarrow B_{\bullet}$, and $w_\mathrm{c} = \cw(f_1)$.
    Suppose $A_\bullet$ has a decoding function $D_A$ with decoding radius $r$.
    Then we can define the following decoding function for $B_\bullet$
    \begin{equation*}
        D_B \coloneqq g_1 \circ D_A \circ f_0 - h_0,
    \end{equation*}
    which has the property that
        \[
            [D_B(\partial^B_1(e))-e]=[0]
        \]
    for any vector $e \in B_1$ with $|e| < r\,d_A/w_\mathrm{c}$.
\end{thm}
\begin{proof}
    Since $f_\bullet$ is a homotopy equivalence, there exists a chain map $g_\bullet \colon A_\bullet \to B_\bullet$ such that
    \begin{equation}
        \label{eq:chainhomotopy-for-decoding}
        g_1 \circ f_1 - \id^B_1 = h_0 \circ \partial_1^B + \partial_2^B \circ h_1
    \end{equation}
    in particular, where $h_0 \colon B_0 \to B_1$ and $h_1 \colon B_1 \to B_2$ are our homotopy maps.
    The maps are summarized in the following diagram:
    \begin{equation*}
		\def\diagcolsep{5.00em}
		\def\diagrowsep{5.00em}
		\def\labellift{0em}
		\def\diagelemsep{0.0em}
		\begin{tikzcd}[column sep=\diagcolsep, row sep=\diagrowsep]
			B_2 \arrow[r, "\partial^B_2"{yshift=\labellift}, shift left, cdiff]
			& B_1 \arrow[r, "\partial^B_1"{yshift=\labellift}, shift left, cdiff] \arrow[l, "h_1"{yshift=\labellift}, homot, shift left]
			& B_0 \arrow[l, "h_0"{yshift=\labellift}, homot, shift left]
			\\[\diagelemsep-\diagrowsep]
			\arrow[d, "f_2"', shift right, cpertA]
			& e \arrow[d, "f_1"', shift right, cpertA]
			& s \arrow[d, "f_0"', shift right, cpertA]
			\\
			A_2 \arrow[r, "\partial^A_2"{yshift=\labellift}, shift left, cdiff] \arrow[u, "g_2"', shift right, cpertA]
			& A_1 \arrow[u, "g_1"', shift right, cpertA] \arrow[r, "\partial^A_1"{yshift=\labellift}, shift left, cdiff]
			& A_0 \arrow[u, "g_0"', shift right, cpertA] \arrow[l, "D_A", shift left, cdec]
		\end{tikzcd}
	\end{equation*}
    Define
    \[
        D_B \coloneqq g_1 \circ D_A \circ f_0 - h_0
    \]
    and let $s = \partial_1^B(e)$, where $|e| < r\,d_A/w_\mathrm{c}$.
    Then by the definition of a chain map,
    \[
        f_0(s) = f_0(\partial^B_1(e)) = \partial^A_1(f_1(e)).
    \]
    Note that by the proof of \Cref{thm:HomEquivdistbound} and our assumption on $|e|$, $|f_1(e)| \leq w_\mathrm{c} |e| < r\, d_A$.
    Then
    \[
        [D_A(\partial_1^A(f_1(e)))-f_1(e)] = [0]
    \]
    by the definition of $D_A$.
    Since $g_\bullet$ induces a well-defined linear map $\hat{g}_1 \colon H_1(A_\bullet) \to H_1(B_\bullet)$, applying $\hat{g}_1$ to the above and using $f_0 \circ \partial_1^B = \partial_1^A \circ f_1$ yields
    \begin{align*}
        &\hat{g}_1([D_A(f_0(\partial_1^B(e)))- f_1(e)]) = \hat{g}_1[0] \\
        \iff& [(g_1 \circ D_A \circ f_0)(\partial_1^B(e)) - (g_1 \circ f_1)(e)] = [0] \\
        \iff& [(D_B + h_0)(\partial_1^B(e))-e \\
             & \qquad -(h_0 \circ \partial_1^B)(e) - (\partial_2^B \circ h_1)(e)] = [0] \\
        \iff &[D_B(\partial_1^B(e)) - e - (\partial_2^B \circ h_1)(e)]=[0] \\ \iff &[D_B(\partial_1^B(e)) - e] = [0].
    \end{align*}
    We used the definition of $D_B$ in the second line, the definition of $g_1 \circ f_1$ in terms of our homotopy maps $h_0$ and $h_1$ in the third line, and the fact that $\partial_2^B(h_1(e))$ is $0$ in $H_1(B_\bullet)$ in the fifth line.
\end{proof}

The proof above shows that the induced decoder $D_B$, which we henceforth call the \textit{homotopy decoder}, has a decoding radius that is smaller by a factor that depends on the maximum column weight of the $f_1$ part of the chain map in the worst case.
We can also generalize this theorem by showing that the same result holds under a milder set of conditions.
\begin{thm}
\label{thm:weakerdecoding}
    Let $A_\bullet, B_\bullet$ be two CSS codes with distances $d_A$ and $d_B$, respectively.
    Let $f_\bullet \colon B_\bullet \to A_\bullet$ and $g_\bullet \colon A_\bullet \to B_\bullet$ be chain maps and define $w_\mathrm{c} = \cw(f_1)$.
    Suppose there exist maps $h_0 \colon B_0 \to B_1$ and $h_1 \colon B_1 \to B_2$ such that
    \[
        g_1 \circ f_1 - \id^B_1 = h_0 \circ \partial^B_1 + \partial_2^B \circ h_1
    \]
    and that $A_\bullet$ has a decoding function $D_A$ with decoding radius $r$.
    Then we can define for $B_\bullet$ the decoding function
    \begin{equation*}
        D_B \coloneqq g_1 \circ D_A \circ f_0 - h_0,
    \end{equation*}
    which has the property that
    \[
        [D_B(\partial^B_1(e))-e]=[0]
    \]
    for any $e \in B_1$ with $|e| < r\,d_A/w_\mathrm{c}$.
\end{thm}

In other words, we do not need homotopy maps $h_i$ defined everywhere on the complex we wish to induce a decoder on, but only homotopy maps to and from its first degree ($h_0$ and $h_1$) as this is the degree relevant for decoding.
This guarantees that the chain map $g_\bullet: B_\bullet \to A_\bullet$ acts as a left-inverse in the first homology of the chain map in the other direction.
We also note that $d_B \geq d_A/w_\mathrm{c}$ by \Cref{thm:HomEquivdistbound} and the remark following it, so the condition on the weight of the errors $e$ in \Cref{thm:weakerdecoding} implies $|e| < r\, d_B$.

Together with \Cref{prop:induced_homotopy_tensor_product}, 
Theorems~\ref{thm:decoder_by_quasiisomorphism}~and~\ref{thm:weakerdecoding} generalize to tensor products of codes.

\begin{cor}
    \label{cor:tensproddecoding}
    Let $A_\bullet$, $A^\prime_\bullet$, $B_\bullet$, and $B^\prime_\bullet$ be CSS codes and $f_\bullet \colon B_\bullet \to A_\bullet$ and $f'_\bullet \colon B^\prime_\bullet \to A^\prime_\bullet$ be homotopy equivalences.
    Assume that $A_\bullet\otimes A^\prime_\bullet$ admits a decoder with decoding radius $r$.
    Then $B_\bullet\otimes B^\prime_\bullet$ admits a decoder with decoding radius $r/w_\mathrm{c}^{\otimes}$ for some $w_\mathrm{c}^{\otimes} > 0$.
\end{cor}
\begin{proof}
    \Cref{prop:induced_homotopy_tensor_product} shows that we have a homotopy equivalence $f_\bullet \otimes f'_\bullet \colon B_\bullet\otimes B^\prime_\bullet \to A_\bullet \otimes A^\prime_\bullet$.
    Letting $w_\mathrm{c}^{\otimes} = \cw((f_\bullet\otimes f'_\bullet)_1)$, the statement then follows from \Cref{thm:decoder_by_quasiisomorphism}.
\end{proof}

\begin{rmk}
    We can again weaken the conditions of this corollary in accordance with \Cref{thm:weakerdecoding}.
    It is important to assume that the tensor product code $A_\bullet \otimes A^\prime_\bullet$ admits a decoder, since having individual decoders for $A_\bullet$ and $A^\prime_\bullet$ does not imply the existence of a decoding function for $A_\bullet \otimes A_\bullet^\prime$ or $B_\bullet \otimes B^\prime_\bullet$ built from them.
\end{rmk}

\begin{figure*}[t]
    \centering
    \captionsetup[subfigure]{position=top, justification=raggedright,
                         singlelinecheck=off,
                         labelsep=none, skip=2pt}
    \begin{subfigure}[t]{0.49\linewidth}
        \caption{}
        \label{fig:tessellations-tri-sq}
        \includegraphics[trim=0 0 12 0]{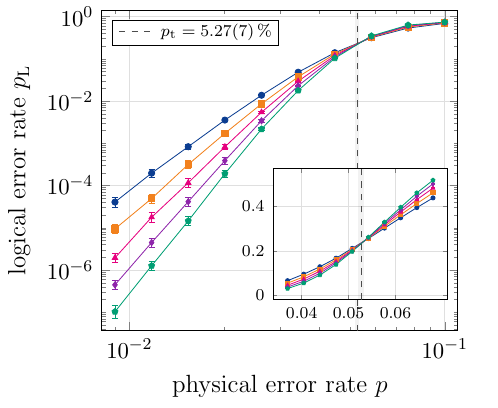}
    \end{subfigure}\hfill
    \begin{subfigure}[t]{0.49\linewidth}
        \caption{}
        \label{fig:tessellations-sq-tri}
        \includegraphics[trim=0 0 12 0]{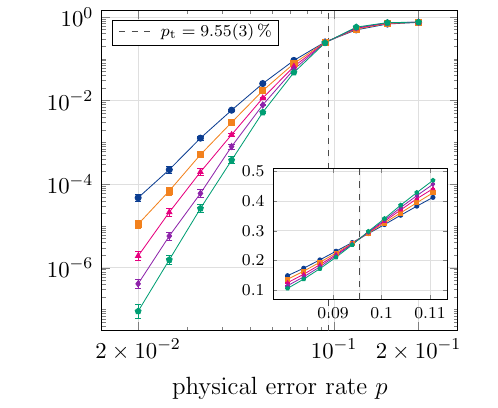}
    \end{subfigure}

    \medskip
    \includegraphics{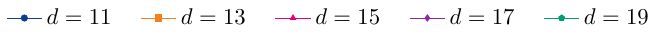}
    \caption{
        Threshold simulations of the triangular- and square-lattice toric codes under code-capacity $Z$ noise.
        In both cases, the decoding problem is mapped via the homotopy equivalence of \Cref{subsec:TriangTCandSquareTC} to the other code and solved with PyMatching.
        (a) Decoding the triangular-lattice toric code via the square-lattice toric code.
        We estimate a threshold of $p_\mathrm{t} = 5.27(7)\%$, compared to $p_\mathrm{t} = 6.49(1)\%$ when matching directly on the triangular-lattice toric code.
        (b) Decoding the square-lattice toric code via the triangular-lattice toric code.
        We estimate a threshold of $p_\mathrm{t} = 9.55(3)\%$, compared to $p_\mathrm{t} = 10.2(1)\%$ when matching directly on the square-lattice toric code.
    }
    \label{fig:tessellations}
\end{figure*}

It is known in the literature that there are mappings between codes that preserve a threshold under a certain decoding algorithm, as proved for instance for the color code in Ref.~\cite{delfosse2014decoding}.
There are also known examples, however, where mappings degrade the threshold~\cite{quintavalle2022reshape}.
Here, we address the question of when a homotopy equivalence between qLDPC codes preserves a finite threshold under local stochastic phenomenological noise.
Our main result is summarized in the following theorem, whose full statement and proof are given in \Cref{sec:ThresholdThm}.
\begin{thm}[Informal Version of \Cref{cor:threshold_transfer_fault_complex}]\label{thm:threshold-transfer-pheno-informal}
    Let $\{A^{(i)}_\bullet\}_i$ be a family of qLDPC codes whose distance grows faster than logarithmically in the number of qubits, and let $\{B^{(i)}_\bullet\}_i$ be a family of CSS codes.
    Suppose there are homotopy equivalences $f^{(i)}_\bullet \colon B^{(i)}_\bullet \to A^{(i)}_\bullet$ such that $f^{(i)}_1$ and $f^{(i)}_0$ are sparse, with column and row weights at most $w_\mathrm{c}$ and $w_\mathrm{r}$.
    Consider a memory experiment with polynomially many rounds of noisy stabilizer measurement, in which data and measurement faults are subject to local stochastic noise.
    Then the homotopy decoder on the fault complex of $B^{(i)}_\bullet$ induced by minimum-weight decoding on the fault complex of $A^{(i)}_\bullet$ has a threshold.
    That is, for every physical error rate
    \begin{equation*}
        p < \left( (2\mathrm{e}\Delta)^2\, w_\mathrm{r} \right)^{-w_\mathrm{c}},
    \end{equation*}
    the logical error rate vanishes as $i \to \infty$.
    Here, $\Delta$ is a constant that depends only on the check weights of the codes $A^{(i)}_\bullet$.
\end{thm}
Intuitively, we show this by proving that sparse homotopy equivalences between codes preserve the local stochastic noise of the fault complex.
We then adapt the qLDPC threshold theorem of Ref.~\cite{gottesman2013fault} to the fault complex setting.

While the existence of a homotopy equivalence between two codes ensures that decoders can be transferred between them, as can thresholds under certain conditions, this still raises the question of how one can systematically construct these equivalences in the first place.
In \Cref{sec:HPLdecomps,sec:CellTCH2cone,sec:colorcodemorphing}, we use the HPL to construct a number of such equivalences for situations that commonly arise in QEC.
These form the basis of the applications we consider in \Cref{sec:Applications}.

\section{Applications}

\label{sec:Applications}

To show how our decoding equivalences can be useful for concrete code instances and to complement the formal constructions in \Cref{sec:HPLdecomps,sec:CellTCH2cone,sec:colorcodemorphing}, we now provide explicit examples of transferring decoders between codes in both the code-capacity and phenomenological noise settings.
We estimate their performance using Monte Carlo simulations, whose common aspects we now describe.

In the simulations, the decoders all use either PyMatching~\cite{higgott2021pymatching,Higgott2025sparseblossom}, BP, or BP+OSD~\cite{panteleev2021degenerate,roffe2020decoding} as subroutines.
For the BP-based decoders, we use the implementation provided in the \texttt{ldpc} package~\cite{roffe2022ldpc}.
Specifically, for BP we use the min-sum algorithm with a serial update schedule, at most $1000$ iterations, and an adaptive scaling factor of $1 - 2^{-t}$ in iteration $t$.
For OSD, we use the combination-sweep strategy (OSD-CS) with order $10$.

The simulations all follow the same structure: we first sample an i.i.d.\ error with probability $p$, compute the syndrome, and then use a decoder to find a recovery operator.
In the code-capacity case we consider only $Z$ errors, and in the phenomenological noise case we consider $Z$ errors and measurement errors.
A trial is successful if the sum of the original error and the recovery operator is a stabilizer; the logical error rate is the fraction of unsuccessful trials.
There is no difference in the method for code-capacity and phenomenological noise, as we represent the latter using the fault complex.

\begin{figure*}[tb]
    \centering
    \captionsetup[subfigure]{position=top, justification=raggedright,
                         singlelinecheck=off,
                         labelsep=none, skip=2pt, margin={10pt,0pt}}
    \begin{subfigure}[t]{0.49\linewidth}
        \caption{}
        \label{fig:colorcode-codecapacity-scan}
        \includegraphics[trim=0 0 12 0]{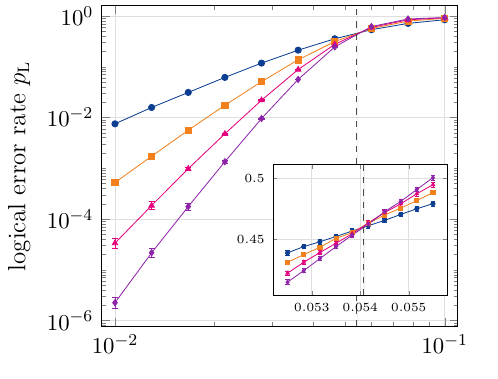}
    \end{subfigure}\hfill
    \begin{subfigure}[t]{0.49\linewidth}
        \caption{}
        \label{fig:colorcode-codecapacity-collapse}
        \includegraphics[trim=0 0 12 0]{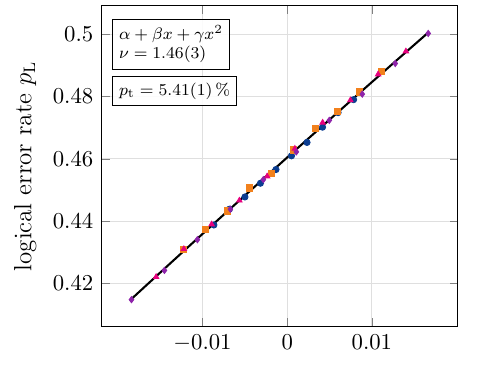}
    \end{subfigure}

    \medskip
    \begin{subfigure}[t]{0.49\linewidth}
        \caption{}
        \label{fig:colorcode-pheno-scan}
        \includegraphics[trim=0 0 12 0]{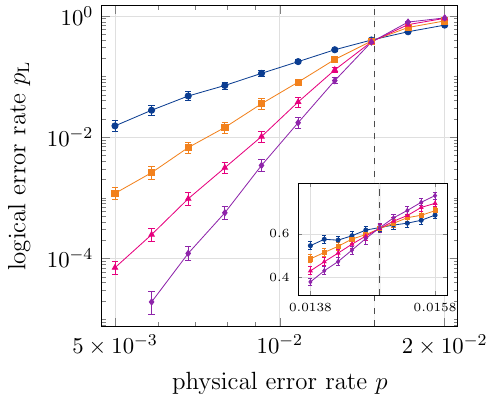}
    \end{subfigure}\hfill
    \begin{subfigure}[t]{0.49\linewidth}
        \caption{}
        \label{fig:colorcode-pheno-collapse}
        \includegraphics[trim=0 0 12 0]{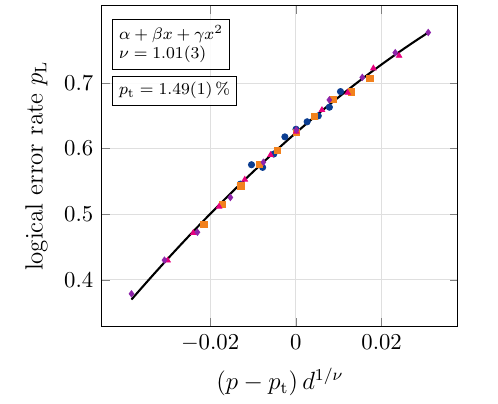}
    \end{subfigure}

    \medskip
    \includegraphics{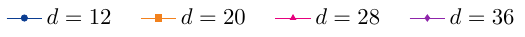}
    \caption{
        Threshold simulation of the hexagonal color code under (a, b) code-capacity $Z$ noise and (c, d) phenomenological $Z$ noise with $d$ rounds of stabilizer measurement, represented as a fault complex.
        The decoding problem is mapped via the morphing homotopy equivalence (\Cref{sec:colorcodemorphing}) to two copies of the square-lattice toric code (a, b) or to two toric code fault complexes (c, d), each of which is decoded with PyMatching.
        (a, c) Logical versus physical error rate; the inset magnifies the threshold region used for the fit.
        (b, d) Data collapse onto the fit function in the rescaled variable $x = (p - p_\mathrm{t})\,d^{1/\nu}$.
        The estimated thresholds are $p_\mathrm{t} = 5.41(1)\%$ for code-capacity noise and $p_\mathrm{t} = 1.49(1)\%$ for phenomenological noise.
    }
    \label{fig:colorcode-codecapacity}
    \label{fig:colorcode-pheno}
\end{figure*}

In all plots, each data point is the observed fraction of unsuccessful trials, which is the binomial maximum-likelihood estimate of the logical error rate.
Throughout this work, error bars show likelihood intervals as computed by \texttt{sinter}~\cite{Gidney2021stimfaststabilizer}: they contain all logical error rates whose binomial likelihood is at least $0.1\%$ of the maximum likelihood.
Near the threshold, we fit the logical error rate using the standard second-order polynomial in the rescaled variable~\cite{wang2003confinementhiggs,harringtonAnalysisQuantumErrorCorrecting2004a}
\begin{equation*}
    p_\mathrm{L} = \alpha + \beta x + \gamma x^2,
    \quad
    x = (p - p_\mathrm{t})\, d^{1/\nu},
\end{equation*}
where $\alpha$, $\beta$, $\gamma$, the threshold $p_\mathrm{t}$, and the critical exponent $\nu$ are fit parameters.

The backend of the numerical simulations is publicly available at \url{https://github.com/3ti3nn3/homotopydecoding}.

\subsection{Decoding Different Toric Code Lattices}
\label{subsec:DecodingTCs}

Here, we provide numerical results for decoding equivalences between toric codes defined on different lattices.
We build on Ref.~\cite{yuan2025unified}, where Yuan expressed the toric code on a triangular lattice as a regular height-2 mapping cone.
Its embedded code is given by the $H_2$ column of the diagram in \Cref{fig:height2coneHomology} and represents the toric code on a square lattice.
Our main technical contribution is to describe the homotopy equivalence between these two codes in the language of Haah's polynomial formalism~\cite{Haah_2017} (\Cref{sec:CellTCH2cone}), which may be of independent interest.
\Cref{sec:CellTCH2cone} also contains an analogous construction of a homotopy equivalence between the toric code on a honeycomb lattice and the toric code on a square lattice as its embedded code, and presents numerical results on the thresholds of the resulting homotopy decoders.


\Cref{fig:tessellations-tri-sq} shows the threshold simulation for decoding the triangular-lattice toric code ($\tortri$) under code-capacity $Z$ noise via PyMatching on the square-lattice toric code ($\torsq$).
The threshold fit yields a value of $p_\mathrm{t} = 5.27(7)\%$.
The reverse situation is shown in \Cref{fig:tessellations-sq-tri}, i.e., decoding $\torsq$ via PyMatching on $\tortri$, yielding a threshold of $p_\mathrm{t} = 9.55(3)\%$.
As both toric codes can also be decoded directly using PyMatching, these results provide some intuition for how much performance is lost when using a homotopy decoder.
Direct PyMatching yields thresholds of $p_\mathrm{t} = 6.49(1)\%$ for $\tortri$ and $p_\mathrm{t} = 10.2(1)\%$ for $\torsq$, aligning with Ref.~\cite{fujiiErrorLossTolerances2012}.
The threshold loss is likely due to PyMatching using uniform weights, which do not reflect the distribution imposed by the push-forward noise model introduced in \Cref{dfn:pushforward}.

\subsection{Decoding the Hexagonal Color Code via Square Toric Codes}
\label{subsec:DecodingColorCodes}

The toric code examples in the previous section serve as a benchmark: since errors produce pairs of flipped checks, these codes can be decoded directly by PyMatching in polynomial time, which allows a direct comparison with decoding via the homotopy equivalence.
The framework is most useful, however, for codes that are difficult to decode directly but are homotopy equivalent to a code that is easier to decode.


\begin{figure*}[t]
    \centering
    \captionsetup[subfigure]{position=top, justification=raggedright,
                         singlelinecheck=off,
                         labelsep=none, skip=2pt, margin={10pt,0pt}}
    \begin{subfigure}[t]{0.49\linewidth}
        \caption{}
        \label{fig:tanner-108}
        \includegraphics[trim=0 0 12 0]{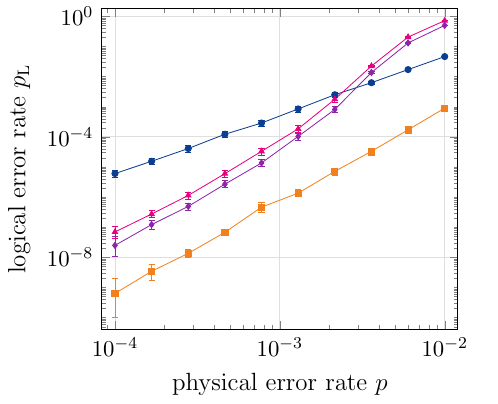}
    \end{subfigure}\hfill
    \begin{subfigure}[t]{0.49\linewidth}
        \caption{}
        \label{fig:tanner-288}
        \includegraphics[trim=0 0 12 0]{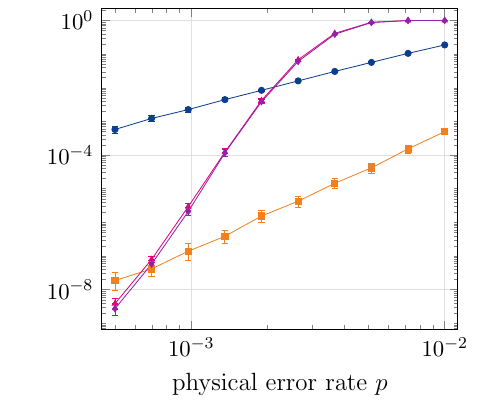}
    \end{subfigure}

    \medskip
    \includegraphics{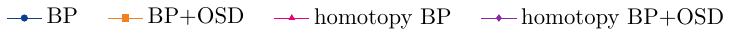}
    \caption{Decoder comparison for \nkd{108}{2}{12} (a) and \nkd{288}{10}{20} (b) quantum Tanner codes, both for $d$ rounds of stabilizer measurement under phenomenological noise.
        We either decode the fault complex (BP and BP+OSD) or the quantum Tanner code (homotopy-BP and homotopy-BP+OSD), to which the decoding problem of the fault complex is mapped via a homotopy equivalence.
        In both cases, the homotopy decoders achieve a lower logical error rate than BP for $p \lesssim 0.15\%$.
        (a) For the \nkd{108}{2}{12} code, neither homotopy decoder reaches the performance of BP+OSD.
        (b) For the \nkd{288}{10}{20} code, homotopy decoding outperforms BP+OSD for $p \lesssim 0.05\%$.}
    \label{fig:tanner}
\end{figure*}

The morphing procedure first introduced in Ref.~\cite{Vasmer_2022} transforms the two-dimensional color code into two copies of the toric code and auxiliary qubits, building on previous work showing that the color code and the toric code are local-unitary equivalent~\cite{yoshida2011classification,bombin2012universal,kubica2015unfolding}.
In \Cref{sec:colorcodemorphing}, we give an explicit description of this procedure using Haah's polynomial formalism for the hexagonal (or 6.6.6) color code, which is transformed into two copies of the square-lattice toric code (with twisted boundary conditions) and auxiliary qubits.
Since the auxiliary system is represented by an exact chain complex and is therefore null-homotopic (\Cref{thm:retractComplexofVS}), the color code complex is homotopy equivalent to two copies of the square-lattice toric code (see \Cref{lem:homotopyrelations}).
This homotopy equivalence provides a natural test case for our framework: unlike in the toric code where errors flip checks in pairs, a single error in the color code flips three stabilizer generators, so the decoding problem does not directly reduce to matching, and minimum-weight decoding becomes NP-hard~\cite{gu2026color,walters2026minimum}.

\Cref{fig:colorcode-codecapacity} shows the results of decoding the hexagonal color code via two copies of the square-lattice toric code.
We use the same linear lattice size $\ell$ in the $x$- and $y$-directions and simulate $\ell= 9, 15, 21, 27$, corresponding to distances $d = 12, 20, 28, 36$ (see \Cref{sec:colorcodemorphing} for details on the lattices).
The fit yields a threshold of $p_\mathrm{t} = 5.41(1)\%$.
This is smaller than the thresholds of other similar decoders such as $p_{\mathrm t} \approx 8.7\%$ for the projection decoder~\cite{delfosse2014decoding} and $p_\mathrm{t} = 7.31(5)\%$ for the cell-matching decoder~\cite{tan2026generalizedmatchingdecoders2d}.
By mapping the color code onto the random 3-bond Ising model, it can be shown that the optimal threshold in this case is $p_\mathrm{t} = 10.9\%$~\cite{PhysRevLett.103.090501}.
We expect that our decoder could be improved by updating the PyMatching weights using the structure of the push-forward noise model (\Cref{dfn:pushforward}).

As explained in \Cref{subsec:faultcomplex}, the fault complex describes a memory experiment with $t$ rounds of noisy stabilizer measurement under phenomenological noise, i.e., with errors on the data qubits and on the measurement outcomes.
Since the morphing procedure yields a homotopy equivalence, tensoring its chain maps and homotopy with the identity on $\mathrm{Rep}^*(t)_\bullet$ gives a homotopy equivalence between the fault complexes of the hexagonal color code and of two copies of the square-lattice toric code (\Cref{prop:induced_homotopy_tensor_product}).
The toric code fault complex is still matchable, i.e., every fault flips at most two checks, so it can be decoded with PyMatching.
By \Cref{cor:tensproddecoding}, this decoder induces a decoder for the color code fault complex.


We numerically simulate the performance of the homotopy decoder for the color code under phenomenological $Z$ noise for $t =d$ rounds.
\Cref{fig:colorcode-pheno-scan} shows the logical error rate as a function of the physical error rate, and \Cref{fig:colorcode-pheno-collapse} the corresponding data collapse.
As before, we simulate $\ell = 9, 15, 21, 27$, corresponding to distances $d = 12, 20, 28, 36$, and obtain a threshold of $p_\mathrm{t} = 1.49(1)\%$.
To our knowledge, no other decoder has been benchmarked for exactly this setting.
For comparison, mapping the problem to a three-dimensional disordered lattice gauge theory gives the optimal threshold $p_\mathrm{t} = 4.8(2)\%$~\cite{Andrist_2011}, which is an upper bound for any decoder.

The thresholds we obtain are lower than the optimal thresholds in both noise models and, under code-capacity noise, also lower than those of decoders tailored to the color code.
This is the price of generality: our framework is not specific to mapping the color code to toric codes.
Previous works have extended code-capacity decoders to phenomenological noise on a case-by-case basis~\cite{chamberland2020triangular,beverland2021cost,sahay2022decoder,sahay2026matchingdecoderbivariatebicycle,tan2026generalizedmatchingdecoders2d}, whereas using our approach any decoder obtained for code-capacity noise transfers directly to phenomenological noise by tensoring with the repetition code.

We again expect that the performance of our decoder can be improved by adapting the matching weights to the push-forward noise model instead of using uniform weights; this approach has previously been used to improve similar decoders~\cite{chamberland2020triangular,beverland2021cost,sahay2022decoder,gidney2023new,Benhemou2025minimisingsurface,liu2025correlated}.
More generally, different choices of the chain map in the homotopy equivalence lead to different push-forward noise models, and we leave the question of which choices yield the best thresholds for future work.

\subsection{Decoding Fault Complexes}
\label{sec:decodingfaultcomplexes}

In this section, we construct homotopy decoders for fault complexes from homotopy equivalences between a fault complex and its tensor factors.
For a more detailed introduction to fault complexes and their associated terminology and notation, see \Cref{subsec:faultcomplex}.
In particular, we use the chain complex $C^*_\bullet$ associated with a classical linear code $C_\bullet$.

\subsubsection{Decoding Quantum Tanner Codes}
\label{sec:decQT}

\Cref{prop:tens-len2-with-len1-classical} gives a homotopy equivalence between $Q_{\bullet} \otimes C_{\bullet}$ and $Q_{\bullet} \otimes H_{\bullet}(C_{\bullet})$, where $Q_{\bullet}$ is a CSS code and $C_{\bullet}$ is a classical linear code.
If $C_{\bullet}$ has an injective boundary map so that $H_1(C_{\bullet}) = 0$, this reduces to a homotopy equivalence between $Q_{\bullet} \otimes C_{\bullet}$ and $Q_{\bullet} \otimes H_0(C_{\bullet})$ (see \Cref{fig:Tot-QxC-quantpert-pert}).
For $C_{\bullet} = \mathrm{Rep}^*(d)_\bullet$, the discussion in \Cref{subsec:faultcomplex} shows that the primal decoding problem of $Q_{\bullet} \otimes \mathrm{Rep}^*(d)_\bullet$ describes a memory experiment with $d$ rounds of noisy stabilizer measurement.
Since $\mathrm{Rep}^*(d)_\bullet$ has an injective boundary map, the discussion above implies that there is a homotopy equivalence between $Q_{\bullet} \otimes \mathrm{Rep}^*(d)_\bullet$ and
\begin{align*}
    Q_{\bullet} \otimes H_{\bullet}(\mathrm{Rep}^*(d)_\bullet) &= Q_{\bullet} \otimes H_0(\mathrm{Rep}^*(d)_\bullet) \\
    &= Q_{\bullet}\otimes \bbF_2 \cong Q_{\bullet}.
\end{align*}
\Cref{thm:decoder_by_quasiisomorphism} then transfers a decoder on $Q_{\bullet}$ to a decoder on $Q_{\bullet} \otimes \mathrm{Rep}^*(d)_\bullet$.
Thus, we can decode the fault complex $Q_{\bullet} \otimes \mathrm{Rep}^*(d)_\bullet$ using a decoder for $Q_{\bullet}$.


\begin{table*}[t]
    \centering
    \renewcommand{\arraystretch}{1.3}
    \begin{tabular}{ccccccc}
        \hline
        Figure & $Q^{(\ell)}_\bullet$ & $C^{(\ell)}_\bullet$ & $B^{(\ell)}_\bullet$ & $A^{(\ell)}_\bullet$ & $w_\mathrm{c}$ & $w_\mathrm{r}$ \\ \hline
        \Cref{fig:threshold-tc-tc} & $\mathrm{TC}(\ell)_\bullet$ & $\mathrm{Rep}^*(\ell)_\bullet$ & $\mathrm{TC}(\ell)_\bullet \otimes \mathrm{Rep}^*(\ell)_\bullet$ & $\mathrm{TC}(\ell)_\bullet \otimes H_0(\mathrm{Rep}^*(\ell)_\bullet)$ & $\ell$ & $1$ \\
        \Cref{fig:threshold-tcfixedRep-tc} & $\mathrm{TC}(\ell)_\bullet$ & $\mathrm{Rep}^*(19)_\bullet$ & $\mathrm{TC}(\ell)_\bullet \otimes \mathrm{Rep}^*(19)_\bullet$ & $\mathrm{TC}(\ell)_\bullet \otimes H_0(\mathrm{Rep}^*(19)_\bullet)$ & $19$ & $1$ \\
        \Cref{fig:threshold-tc-rep} & $\mathrm{TC}(\ell)_\bullet$ & $\mathrm{Rep}(\ell)_\bullet$ & $\mathrm{TC}(\ell)_\bullet \otimes \mathrm{Rep}(\ell)_\bullet$ & $H_\bullet(\mathrm{TC}(\ell)_\bullet) \otimes \mathrm{Rep}(\ell)_\bullet$ & $\ell^2$ & $1$ \\
        \Cref{fig:threshold-tcfixed-rep} & $\mathrm{TC}(19)_\bullet$ & $\mathrm{Rep}(\ell)_\bullet$ & $\mathrm{TC}(19)_\bullet \otimes \mathrm{Rep}(\ell)_\bullet$ & $H_\bullet(\mathrm{TC}(19)_\bullet) \otimes \mathrm{Rep}(\ell)_\bullet$ & $19^2$ & $1$ \\
        \Cref{fig:threshold-tch-h} & $\mathrm{TC}(\ell)_\bullet$ & $\mathrm{Ham}_\bullet$ & $\mathrm{TC}(\ell)_\bullet \otimes \mathrm{Ham}_\bullet$ & $H_\bullet(\mathrm{TC}(\ell)_\bullet) \otimes \mathrm{Ham}_\bullet$ & $\ell^2$ & $1$ \\
        \Cref{fig:threshold-tch-tc} & $\mathrm{TC}(\ell)_\bullet$ & $\mathrm{Ham}^*_\bullet$ & $\mathrm{TC}(\ell)_\bullet \otimes \mathrm{Ham}^*_\bullet$ & $\mathrm{TC}(\ell)_\bullet \otimes H_0(\mathrm{Ham}^*_\bullet)$ & $4$ & $3$ \\ \hline
    \end{tabular}
    \caption{
        Codes and chain maps simulated in \Cref{fig:threshold-transfer}.
        Here, $\mathrm{TC}(\ell)_\bullet$ denotes the square-lattice toric code with linear size $\ell$, $\mathrm{Rep}(\ell)_\bullet$ the repetition code of length $\ell$, and $\mathrm{Ham}_\bullet$ the $[7,4,3]$ Hamming code.
        The chain maps $f^{(\ell)}_\bullet \colon B^{(\ell)}_\bullet \to A^{(\ell)}_\bullet$ from \Cref{sec:tens-Len2-with-Len1} have column weight $\leq w_\mathrm{c}$ and row weight $\leq w_\mathrm{r}$, which enter the bound $\left( (2\mathrm{e}\Delta)^2 w_\mathrm{r} \right)^{-w_\mathrm{c}}$ of \Cref{thm:threshold-transfer-cc}.
        For the code families in \Cref{fig:threshold-tc-tc,fig:threshold-tc-rep,fig:threshold-tch-h}, the column weight grows with the lattice size $\ell$, so the bound is not constant.}
    \label{tab:threshold}
\end{table*}

We numerically investigate the performance of this homotopy decoder for quantum Tanner codes~\cite{leverrier2022quantuma} with parameters \nkd{108}{2}{12} and \nkd{288}{10}{20}~\cite{leverrierDB}.
We compare the performance of decoding the fault complex directly using BP and BP+OSD with homotopy decoders that first map the decoding problem to the underlying quantum Tanner code and then apply BP or BP+OSD; see \Cref{fig:tanner}.
In both cases, decoding the fault complex with BP has poor performance, likely due to the short symmetric cycles introduced by the tensor product~\cite{chytas2026temporal}.
BP+OSD applied to the fault complex performs significantly better, but at the price of the additional OSD processing.
For both quantum Tanner codes, homotopy-BP and homotopy-BP+OSD achieve similar performance, indicating that OSD post-processing is rarely needed.
Below $p \approx 0.15\%$, the homotopy decoders outperform BP.
For the \nkd{288}{10}{20} code, homotopy-BP even outperforms BP+OSD below $p \approx 0.05\%$.
Since the decoding graph of the code has an order of magnitude fewer nodes than the decoding graph of the fault complex, homotopy-BP is likely to be significantly faster than BP+OSD even with speed improvements in post-processing such as localized statistics decoding~\cite{hillmannLocalizedStatisticsDecoding2025}.
We note that certain asymptotically good families of quantum Tanner codes have been shown to admit single-shot decoding using the sequential and parallel decoders of Leverrier and Zémor~\cite{leverrier2023decoding,gu2024single}, but we leave it to future work to investigate the utility of our decoders in this setting.

\subsubsection{Numerical Results for Threshold Transfer}
\label{subsec:ThresholdTransferNumerics}

This section numerically validates our threshold transfer theorem (\Cref{thm:threshold-transfer-cc}) by considering fault complexes with the toric code $\mathrm{TC}(\ell)$ on the square lattice of size $\ell$ as the quantum code, and the repetition code $\mathrm{Rep}(\ell)$ or the $[7,4,3]$ Hamming code $\mathrm{Ham}$ as the classical code.
Since $\mathrm{Rep}(\ell)$ and $\mathrm{Ham}$ have surjective parity-check matrices and the toric code is isomorphic to its dual, we consider the following two cases.


\begin{figure*}[p]
    \centering
    \captionsetup[subfigure]{position=top, justification=raggedright,
                         singlelinecheck=off,
                         labelsep=none, skip=2pt, margin={10pt,0pt}}
    \begin{subfigure}[t]{0.49\linewidth}
        \caption{}
        \label{fig:threshold-tc-tc}
        \includegraphics[trim=0 0 12 0]{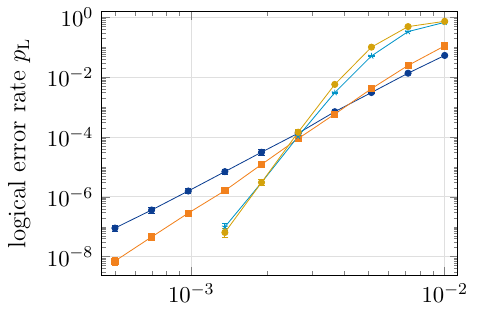}
    \end{subfigure}\hfill
    \begin{subfigure}[t]{0.49\linewidth}
        \caption{}
        \label{fig:threshold-tcfixedRep-tc}
        \includegraphics[trim=0 0 12 0]{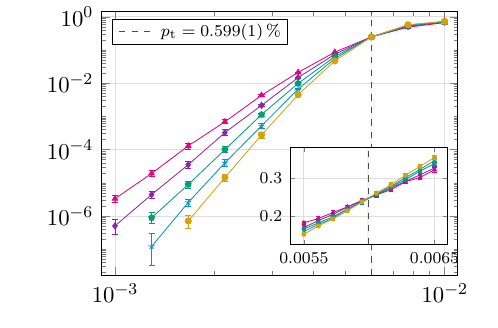}
    \end{subfigure}

    \smallskip
    \begin{subfigure}[t]{0.49\linewidth}
        \caption{}
        \label{fig:threshold-tc-rep}
        \includegraphics[trim=0 0 12 0]{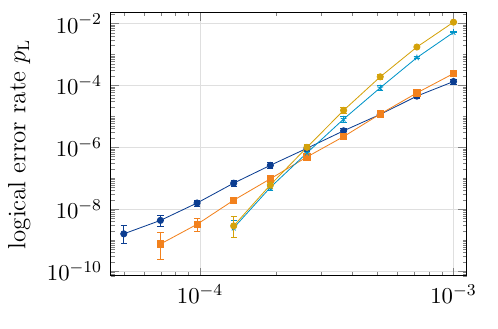}
    \end{subfigure}\hfill
    \begin{subfigure}[t]{0.49\linewidth}
        \caption{}
        \label{fig:threshold-tcfixed-rep}
        \includegraphics[trim=0 0 12 0]{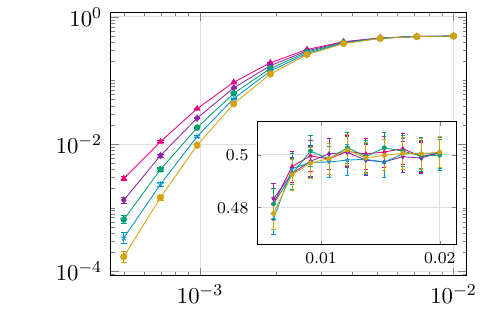}
    \end{subfigure}

    \smallskip
    \begin{subfigure}[t]{0.49\linewidth}
        \caption{}
        \label{fig:threshold-tch-h}
        \includegraphics[trim=0 0 12 0]{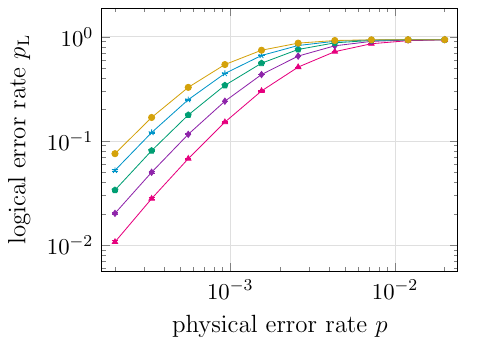}
    \end{subfigure}\hfill
    \begin{subfigure}[t]{0.49\linewidth}
        \caption{}
        \label{fig:threshold-tch-tc}
        \includegraphics[trim=0 0 12 0]{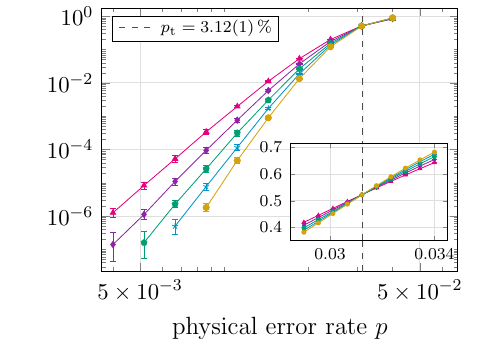}
    \end{subfigure}

    \smallskip
    \includegraphics{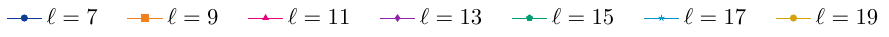}
    \caption{
        Homotopy decoder performance for the fault complexes (a, b) $\mathrm{TC}_\bullet \otimes \mathrm{Rep}^*_\bullet$, (c, d) $\mathrm{TC}_\bullet \otimes \mathrm{Rep}_\bullet$, and (e, f) $\mathrm{TC}_\bullet \otimes \mathrm{Ham}_\bullet$ and $\mathrm{TC}_\bullet \otimes \mathrm{Ham}^*_\bullet$, where $\mathrm{Ham}_\bullet$ is the $[7,4,3]$ Hamming code (see \Cref{tab:threshold}).
        We map syndromes on the fault complex to the toric code (a, b, f) or to the repetition code (c, d) and decode with PyMatching, or to the Hamming code (e) and decode with a lookup table, and then map the recovery operator back to the complex.
        (a) For $\mathrm{TC}(\ell)_\bullet \otimes \mathrm{Rep}^*(\ell)_\bullet$, the column weight of the chain maps grows with $\ell$ and we observe no threshold, consistent with \Cref{thm:threshold-transfer-cc}.
        (b) For $\mathrm{TC}(\ell)_\bullet \otimes \mathrm{Rep}^*(19)_\bullet$, the column and row weights of the chain maps are constant, so \Cref{thm:threshold-transfer-cc} applies, and we observe a threshold of $p_\mathrm{t} = 0.599(1)\%$.
        (c) For $\mathrm{TC}(\ell)_\bullet \otimes \mathrm{Rep}(\ell)_\bullet$, the column weight of the chain maps grows as $\ell^2$ and we observe no threshold, consistent with \Cref{thm:threshold-transfer-cc}.
        (d) For $\mathrm{TC}(19)_\bullet \otimes \mathrm{Rep}(\ell)_\bullet$, the column and row weights of the chain maps are constant, so \Cref{thm:threshold-transfer-cc} applies. We observe suppression of the logical error rate for larger code lengths but no clear intersection of the curves consistent with a threshold, possibly because the column weight $w_{\mathrm c} = 19^2$, while constant, is rather large.
        (e) For $\mathrm{TC}(\ell)_\bullet \otimes \mathrm{Ham}_\bullet$, decoding fails because the Hamming code is overwhelmed by a growing number of errors as $\ell$ grows.
        (f) For $\mathrm{TC}(\ell)_\bullet \otimes \mathrm{Ham}^*_\bullet$, the column and row weights of the chain maps are constant, so \Cref{thm:threshold-transfer-cc} applies, and we observe a threshold of $p_\mathrm{t} = 3.12(1)\%$.
    }
    \label{fig:threshold-transfer}
    \label{fig:threshold-tc}
    \label{fig:threshold-rep}
    \label{fig:threshold-ham}
\end{figure*}

First, we consider the primal decoding problem of the fault complexes $\mathrm{TC}(\ell)_\bullet \otimes \mathrm{Rep}^*(\ell)_\bullet$ and $\mathrm{TC}(\ell)_\bullet \otimes \mathrm{Ham}^*_\bullet$.
Since the parity-check matrices of $\mathrm{Rep}^*(\ell)_\bullet$ and $\mathrm{Ham}^*_\bullet$ are injective, we can decode these fault complexes using a decoder of the quantum code as described in \Cref{sec:decQT}.
\Cref{prop:tens-len2-with-len1-classical} and the injectivity of the parity-check matrices give us homotopy equivalences $\mathrm{TC}(\ell)_\bullet \otimes \mathrm{Rep}^*(\ell)_\bullet \sim \mathrm{TC}(\ell)_\bullet \otimes H_0(\mathrm{Rep}^*(\ell)_\bullet)$ and $\mathrm{TC}(\ell)_\bullet \otimes \mathrm{Ham}^*_\bullet \sim \mathrm{TC}(\ell)_\bullet \otimes H_0(\mathrm{Ham}^*_\bullet)$.
Then \Cref{prop:decodingradius-tensprod} allows us to transfer PyMatching on $\mathrm{TC}(\ell)_\bullet$ to a decoder on $\mathrm{TC}(\ell)_\bullet \otimes H_0(\mathrm{Rep}^*(\ell)_\bullet)$ and $\mathrm{TC}(\ell)_\bullet \otimes H_0(\mathrm{Ham}^*_\bullet)$ and thus, by \Cref{thm:decoder_by_quasiisomorphism}, to a decoder on  $\mathrm{TC}(\ell)_\bullet \otimes \mathrm{Rep}^*(\ell)_\bullet$ and $\mathrm{TC}(\ell)_\bullet \otimes \mathrm{Ham}^*_\bullet$.

In the second case, we wish to solve the primal decoding problems of the fault complexes $\mathrm{TC}(\ell)_\bullet \otimes \mathrm{Rep}(\ell)_\bullet$ and $\mathrm{TC}(\ell)_\bullet \otimes \mathrm{Ham}_\bullet$.
We recall that the tensor product $Q_\bullet \otimes \mathrm{Ham}_\bullet$ is a fault complex that can be interpreted as an example of batched syndrome extraction~\cite{xu2025batched}.
In this protocol, instead of repeating stabilizer measurements on a single code block, the syndromes of multiple data blocks are measured simultaneously in a single round, and the blocks are coupled to auxiliary code blocks via transversal gates structured by a linear code to catch syndrome errors.

We cannot apply the same strategy as in the previous case since $\mathrm{Ham}$ and $\mathrm{Rep}(\ell)$ have surjective parity-check matrices, but note that there is a homotopy equivalence $Q_{\bullet} \otimes C_{\bullet} \sim H_{\bullet}(Q_{\bullet}) \otimes C_{\bullet}$ by \Cref{prop:tens-len2-with-len1-quantum}.
The subcomplex of $H_\bullet(Q_{\bullet}) \otimes C_\bullet$ in degrees $0$, $1$, and $2$ (see \Cref{fig:Tot-QxC-classpert-pert}) satisfies the conditions of \Cref{prop:decoding-via-classical-code}, which implies that we can transfer a decoder for $C_\bullet$ to a decoder for $H_\bullet(Q_{\bullet}) \otimes C_\bullet$.
By \Cref{thm:decoder_by_quasiisomorphism}, this in turn yields a decoder for $Q_\bullet \otimes C_\bullet$.
To decode $\mathrm{TC}(\ell)_\bullet \otimes \mathrm{Rep}(\ell)_\bullet$ and $\mathrm{TC}(\ell)_\bullet \otimes \mathrm{Ham}_\bullet$, we can therefore use PyMatching on the repetition code and the lookup-table decoder of the Hamming code.

\Cref{fig:threshold-transfer} shows fault complex decoding results that fall within these two cases, and \Cref{tab:threshold} lists the corresponding codes and chain map parameters.
First, we consider fault complexes of the form $Q_\bullet \otimes C^*_\bullet$, whose distance is lower bounded by the distance of the quantum code $Q_\bullet$.
In this case, we reduce the decoding problem of the fault complex to decoding the quantum code.
The threshold bound provided by \Cref{thm:threshold-transfer-cc} is $\left( (2\mathrm{e}\Delta)^2 w_\mathrm{r} \right)^{-w_\mathrm{c}}$, which depends on the column weight $w_\mathrm{c}$ and the row weight $w_\mathrm{r}$ of the chain map.
For this bound to be a genuine threshold, it must be independent of the code distance.



For $\mathrm{TC}(\ell)_\bullet \otimes \mathrm{Rep}^*(\ell)_\bullet$, both the quantum and the classical codes have growing length, so $w_\mathrm{c}$ grows linearly with the linear lattice size $\ell$.
The bound therefore vanishes as $\ell$ increases and does not yield a threshold, as the lines for $\ell =7$ and $\ell=9$ intersect for smaller $p$ than the ones for $\ell=17$ and $\ell = 19$; see \Cref{fig:threshold-tc-tc}.
If we instead fix the size of the classical code and allow the size of the quantum code to grow, we expect to observe an error threshold since the column weight no longer depends on $\ell$.
This is indeed what we observe in simulations for $\mathrm{TC}(\ell)_\bullet \otimes \mathrm{Rep}^*(19)_\bullet$ (\Cref{fig:threshold-tcfixedRep-tc}) and $\mathrm{TC}(\ell)_\bullet \otimes \mathrm{Ham}^*_\bullet$ (\Cref{fig:threshold-tch-tc}).

Next, we consider fault complexes of the form $Q_\bullet \otimes C_\bullet$, whose distance is equal to the distance of the classical code $C_\bullet$.
For $\mathrm{TC}(\ell)_\bullet \otimes \mathrm{Rep}(\ell)_\bullet$ and $\mathrm{TC}(\ell)_\bullet \otimes \mathrm{Ham}_\bullet$, $w_\mathrm{c}$ grows quadratically with $\ell$ and we observe no threshold; see \Cref{fig:threshold-tc-rep,fig:threshold-tch-h}.
For $\mathrm{TC}(19)_\bullet \otimes \mathrm{Rep}(\ell)_\bullet$, $w_\mathrm{c} = 19^2$ is a large constant and the distance of the fault complex grows with $\ell$, so \Cref{thm:threshold-transfer-cc} applies.
Although we observe suppression of the logical error rate as the fault complex length increases, we do not observe a clear intersection of the curves consistent with a threshold; see \Cref{fig:threshold-tcfixed-rep}.
Finally, we investigate decoding $\mathrm{TC}(\ell)_\bullet \otimes \mathrm{Ham}_\bullet$ using the decoder of the Hamming code.
\Cref{thm:threshold-transfer-cc} does not apply in this case due to the Hamming code distance not growing with $\ell$, and we indeed observe no threshold numerically; see \Cref{fig:threshold-tch-h}.

\section{Conclusion}
\label{sec:Conclusion}

In this work, we show that decoders can be transferred between chain homotopy equivalent CSS codes not only under code-capacity noise, where this was previously known, but also under phenomenological noise.
This follows because homotopy equivalences are stable under tensor products of complexes over arbitrary commutative rings, so a homotopy equivalence between two codes lifts to one between the chain complexes describing repeated rounds of noisy stabilizer measurements.
The full assumption of a homotopy equivalence is in fact unnecessary: if there is a chain map between two CSS codes that admits a homotopy left-inverse at the qubit degree, then any decoder on the CSS code in the target of the chain map transfers to a decoder on the code in the source.

We call these decoders induced by mappings between codes homotopy decoders.
We prove that if there is a family of homotopy equivalences between two code families, one of which has a threshold under local stochastic noise, then the induced homotopy decoder on the other code family also has a threshold, which we bound from below.
The threshold is degraded by factors that depend on the maximum row and column weights of the matrices forming the chain maps between the codes.
The contrapositive of this result implies that if no threshold exists, then the maps at each degree in the chain map family have unbounded row or column weight.

Moreover, we show how to construct homotopy equivalences for complexes of vector spaces by using the HPL and the result that every complex of vector spaces is homotopy equivalent to its (co)homology.
This lets us give explicit homotopy equivalences for a number of constructions, several of which commonly appear in the QEC literature: the tensor product of a length-1 and a length-2 chain complex, the tensor product of two length-2 complexes, the mapping cone, and the height-2 mapping cone.

We then apply these theoretical results to several concrete codes to investigate the utility of our decoding framework and our threshold transfer theorem.
As an initial proof of principle, we consider the square-, honeycomb-, and triangular-lattice toric codes, and construct homotopy equivalences between them by representing them as height-2 mapping cones.
We then give numerical results for decoding one of these via PyMatching on another.
Since these toric codes can be decoded directly by PyMatching, we also consider the harder problem of decoding the color code.
To this end, we give an explicit description of the color code morphing procedure in the polynomial formalism, yielding a homotopy equivalence between the color code and two copies of the toric code.
The resulting homotopy decoder achieves a threshold of $p_\mathrm{t} = 5.41(1)\%$ under code-capacity noise.
Notably, the corresponding phenomenological decoder follows directly from the same homotopy equivalence and achieves a threshold of $p_\mathrm{t} = 1.49(1)\%$.
While the code-capacity threshold is below those of existing color code decoders based on analogous mappings~\cite{delfosse2014decoding,tan2026generalizedmatchingdecoders2d}, this illustrates a key advantage of our framework: a decoder constructed for code-capacity noise immediately yields one for phenomenological noise.

Finally, we show how to apply our techniques to the decoding of fault complexes, which are defined as the tensor product of a CSS code and a (classical) linear code.
If the classical parity-check matrix is injective or surjective, then our framework allows us to decode the fault complex using a decoder of the CSS or classical code, respectively.
We use this strategy to decode a quantum Tanner code fault complex using BP applied to the quantum Tanner code, which outperforms direct fault complex decoding using BP+OSD for low physical error rates.
We also validate our threshold transfer theorem numerically, showing that the fault complex of the toric code and a linear code can be decoded using MWPM applied to the toric code, as long as the length of the linear code is constant.

Our framework leaves several open questions and directions for future research.
While we prove that the assumption of a homotopy equivalence can be weakened in our decoding theorems, we do not make use of this in our applications.
Finding the weakest set of conditions on our chain maps and homotopies such that \eqref{eq:chainhomotopy-for-decoding} is satisfied and developing a more general method to find such maps would extend decoding equivalences to a broader class of codes.
There is the important caveat, however, that these maps are not guaranteed to be sparse and are not generally sparse even in the applications developed here.
Related to this is the fact that homotopy equivalences can significantly impact distance scaling; for example, the homology complex of an \nkd{n}{k}{d} CSS code is homotopy equivalent to it but has parameters \nkd{k}{k}{1}.
We leave for future work the question of how one can choose the sparsest possible chain maps and chain homotopies to minimize the impact on decoding performance.

Several recent results show that families of codes are homotopy equivalent to simpler ones, e.g., two-dimensional translationally invariant and, more generally, multivariate multicyclic codes to direct sums of toric codes after removing auxiliary qubits, and quantum Tanner codes to direct sums of sheaf codes~\cite{gulshen2025quantum, wang2026decoupling2dtranslationinvarianttopological, li2026classificationtranslationinvariantquantumcodes}.
All applications in Ref.~\cite{yuan2025unified} can be viewed as homotopy equivalences between a height-2 mapping cone and its (horizontal) homology, and certain weight-reduction and subdivision procedures are also homotopy equivalences~\cite{hsieh2025simplified, eggerickx2025almost}.
We leave the application of our framework to these settings for future investigation.

For mapping cones, the homotopy equivalence with $\ker(f)_\bullet \oplus \coker(f)_\bullet$ in \Cref{sec:mappingcone-HPL} did not yield meaningful numerical decoding results.
In qLDPC surgery, $\ker(f)_\bullet$ is a subcomplex of an auxiliary system and $\coker(f)_\bullet$ a quotient of a CSS code.
Their direct sum is not a split complex, however, so decoders for the two cannot simply be transferred to the deformed code.
While the mapping cone is homotopy equivalent to $\coker(f)_\bullet$ when $f_{\bullet}$ is injective, the expansion-boosting modifications used in most surgery schemes break injectivity~\cite{cowtan2025fast, Ide_2025}.
Whether such modifications also preserve weaker conditions under which $\ker(f)_\bullet \oplus \coker(f)_\bullet$ splits is unclear.
The cokernel equivalence may still be relevant for homomorphic CNOTs however, since the chain maps there are naturally injective~\cite{homomorphicLogMeas,xu2025fast,cowtan2025fast,li2026transversaldimensionjumpproduct}.

Our fault complex results reduce decoding under phenomenological noise to decoding in the code-capacity setting.
Whether an analogous homological reduction exists from circuit-level to phenomenological noise remains open.
This is likely possible for certain classes of codes, or via mappings between circuits and chain complexes of subsystem codes~\cite{pesah2025faulttoleranttransformationsspacetimecodes}.

We work over fields in our applications since every complex of vector spaces is homotopy equivalent to its (co)homology.
While this fails over general rings, the HPL and the compatibility of tensor products with homotopy equivalences hold over any ring, so decoding equivalences can still be formulated in that setting, with product codes such as those of Refs.~\cite{panteleev2022quantum,golowich2024decoding} serving as a natural starting point.
More broadly, the fact that decoding equivalences depend only on the homotopy class of a complex indicates a connection with derived categories.
For bounded-above complexes of projective modules, the derived category is equivalent to the homotopy category, whose distinguished triangles may yield further decoding equivalences for mapping cone codes.
Derived isomorphisms of CSS codes~\cite{Breuckmann_2026} could also allow $X$ and $Z$ decoding to be treated symmetrically, rather than separately as in this work.
Overall, we expect these categorical connections to yield deeper structural insights into decoding relationships between codes.

\section*{AI Disclosure Statement}

We used Claude Opus 5.5 to generate Python code for the simulations in \Cref{sec:Applications}, as well as the \LaTeX{} code for plotting the resulting data, and to refine the diagrams.
We also used it to check and rewrite parts of the proof idea of \Cref{sec:ThresholdThm}, check for notational inconsistencies, and improve the language throughout the paper.
All edits in the paper were reviewed by humans.

\section*{Acknowledgments}

We are grateful to Timo Hillmann for his suggestion to apply our framework to the fault complexes of quantum Tanner codes.
We thank
Andrew Graham, 
Ewan Murphy, 
Surya Raghavendran, and
Armands Strikis
for valuable discussions.
We thank Armanda O. Quintavalle, Alex Cowtan, and Kaavya Sahay for insightful comments on an earlier draft of this manuscript.
A.R.\ is supported by the UKRI through the Future Leaders Fellowship Theory to Enable Practical Quantum Advantage (MR/Y015843/1).
E.S.\ and M.V.\ were supported by Plan France 2030 through the project NISQ2LSQ ANR-22-PETQ-0006.
L.B.\ and R.W.\ acknowledge funding from the European Research Council (ERC) under the European Union's Horizon 2020 research and innovation program (grant agreement No.\ 101001318), the Munich Quantum Valley (MQV-K5), which is supported by the Bavarian state government with funds from the Hightech Agenda Bayern Plus, and the Deutsche Forschungsgemeinschaft (DFG, German Research Foundation) -- 563402549.
Part of this work was done while E.S., A.R., and M.V.\ attended the FTQT 2026 workshop at the Centro de Ciencias de Benasque Pedro Pascual.
For the purposes of Open Access, the authors have applied a CC BY public copyright license to any Author Accepted Manuscript version arising from this submission.

\bibliographystyle{quantum}
\bibliography{refs}

\onecolumn
\appendixfontsizes
\addtocontents{toc}{\protect\setcounter{tocdepth}{3}}
\tableofcontents
\newpage
\appendix

\crefalias{section}{appendix}
\crefalias{subsection}{appendix}

\section{Preliminaries}
\label{sec:prelims}

In this section, we review concepts in homological algebra and the basic noise models in QEC that are relevant to the paper and adapt parts of the introductory exposition in Ref.~\cite{symons2026sequencesbivariatebicyclecodes}.
Familiarity with basic algebraic structures such as rings, fields, vector spaces, and modules is assumed.

\subsection{Homological Algebra}
\label{sec:homalgintro}

We let $R$ denote a commutative ring throughout.
We assume by definition that all rings have an identity.

\begin{dfn}[Chain and Cochain Complexes]
    A \textit{chain complex} is a sequence of $R$-modules $C_i$ and $R$-module homomorphisms $\partial_i$ called \textit{boundary maps}
\begin{equation*}
    \def\diagcolsep{3.0em}
    \def\diagrowsep{2.5em}
    \def\labellift{0.0em}
    C_\bullet \colon
    \begin{tikzcd}[column sep=\diagcolsep, row sep=\diagrowsep]
        \cdots \arrow[r, "\partial_{i+2}"{yshift=\labellift}]
        & C_{i+1} \arrow[r, "\partial_{i+1}"{yshift=\labellift}]
        & C_{i} \arrow[r, "\partial_{i}"{yshift=\labellift}]
        & C_{i-1} \arrow[r, "\partial_{i-1}"{yshift=\labellift}]
        & \cdots
    \end{tikzcd}
\end{equation*}
with the property that $\partial_{i} \circ \partial_{i+1} = 0$ for all $i$.
We use the notation $(C_\bullet, \partial_\bullet)$ to denote a chain complex, or $C_\bullet$ when the boundary maps are implicit.

A \textit{cochain complex} is a sequence of $R$-modules $C^i$ and $R$-module homomorphisms $\delta^i$ called \textit{coboundary maps}
\begin{equation*}
    \def\diagcolsep{3.0em}
    \def\diagrowsep{2.5em}
    \def\labellift{0.0em}
    C^\bullet \colon
    \begin{tikzcd}[column sep=\diagcolsep, row sep=\diagrowsep]
        \cdots \arrow[r, "\delta^{i-1}"{yshift=\labellift}]
        & C^{i} \arrow[r, "\delta^{i}"{yshift=\labellift}]
        & C^{i+1} \arrow[r, "\delta^{i+1}"{yshift=\labellift}]
        & C^{i+2} \arrow[r, "\delta^{i+2}"{yshift=\labellift}]
        & \cdots
    \end{tikzcd}
\end{equation*}
with the property that $\delta^{i+1} \circ \delta^i = 0$ for all $i$.
A cochain complex is denoted as $(C^\bullet, \delta^\bullet)$, or as $C^\bullet$ when the coboundary maps are implicit.
\end{dfn}

We will sometimes use the term \textit{complex} when it is clear from the context whether a chain or cochain complex is meant.

We will often use the following terminology:

\begin{dfn}[Degree of a Complex]
    The $i$\textit{-th} \textit{degree} of a complex is the $i$-th position in the chain complex.
\end{dfn}

\begin{dfn}[Length of a Complex]
    A complex has \textit{length} $|j-i|$ if it has only the $0$ module above degree $j$ and below degree $i$.
\end{dfn}

The defining condition of a (co)chain complex $\partial_i \circ \partial_{i+1} = 0$ ($\delta^{i+1} \circ \delta^i = 0$) is equivalent to $\Ima \partial_{i+1} \subseteq \ker \partial_i$ ($\im \delta^i \subseteq \ker \delta^{i+1}$).
If the reverse containment also holds at a particular $i$, then we have the following notion:

\begin{dfn}[Exactness of a Complex]
    Let $C_\bullet$ ($C^\bullet$) be a (co)chain complex and suppose $\Ima \partial_{i+1} = \ker \partial_i$ ($\ker \delta^{i} = \im \delta^{i-1}$).
    Then the complex is said to be \textit{exact at degree} $i$.
    If this holds for every $i$, the complex is said to be \textit{exact}.
\end{dfn}

More generally, we have the following concept:
\begin{dfn}[Homology and Cohomology]
    The $i$\textit{-th homology} of $C_\bullet$ is defined as
    \[
        H_i(C_\bullet) = \frac{\ker \partial_i}{\Ima \partial_{i+1}}.
    \]

    The $i$\textit{-th cohomology} of $C^\bullet$ is defined as
    \[
        H^i(C^\bullet) = \frac{\ker \delta^i}{\Ima \delta^{i-1}}.
    \]
\end{dfn}

The group $H_i(C_\bullet)$ ($H^i(C^\bullet)$) is non-zero in general but is $0$ if and only if $\Ima \partial_{i+1} = \ker \partial_i$ (if and only if $\Ima \delta^{i-1} = \ker \delta^i$), i.e., if the complex is exact at degree $i$.
(Co)homology thus quantifies the failure of exactness at a particular degree in the (co)chain complex.

Given two (co)chain complexes, we also want a suitable notion of a ``map'' between them that preserves the (co)chain complex property that successive (co)boundary maps compose to $0$.
This is given as follows:

\begin{dfn}[Chain Map]
    Let $(C_\bullet,\partial^C_\bullet)$ and $(D_\bullet,\partial^D_\bullet)$ be chain complexes.
    A \textit{chain map} or \textit{morphism of chain complexes} between $C_\bullet$ and $D_\bullet$ is denoted as $f_\bullet \colon C_\bullet \to D_\bullet$ and consists of a collection of $R$-module homomorphisms $f_i \colon C_i \to D_i$ at each degree $i$ such that
    \[
        f_i \circ \partial^C_{i+1} = \partial^D_{i+1} \circ f_{i+1} \ \ \forall i.
    \]
\begin{equation*}
    \def\diagcolsep{3.75em}
    \def\diagrowsep{2.81em}
    \def\labellift{0.00em}
    \begin{tikzcd}[column sep=\diagcolsep, row sep=\diagrowsep]
        \ldots \arrow[r, ""{yshift=\labellift}]
        & C_{i+1} \arrow[r, "\partial^C_{i+1}"{yshift=\labellift}] \arrow[d, "f_{i+1}" description]
        & C_{i} \arrow[d, "f_{i}" description] \arrow[r, "\partial^C_i"{yshift=\labellift}]
        & C_{i-1} \arrow[d, "f_{i-1}" description] \arrow[r,""{yshift=\labellift}]
        & \ldots  \\
        \ldots\arrow[r, ""{yshift=\labellift}]
        & D_{i+1} \arrow[r, "\partial^D_{i+1}"{yshift=\labellift}]
        & D_{i}  \arrow[r, "\partial^D_i"{yshift=\labellift}]
        & D_{i-1} \arrow[r,""{yshift=\labellift}]
        & \ldots
    \end{tikzcd}
\end{equation*}
In this case, the diagram above is said to \textit{commute}.
\end{dfn}

The notion of a cochain map of cochain complexes is analogous.

A chain complex $B_\bullet$ is a \textit{subcomplex} of a chain complex $C_\bullet$ if each $B_i$ is a submodule of $C_i$ and the boundary maps on $B_\bullet$ are restrictions of those on $C_\bullet$.
Equivalently, this means that the inclusion maps $\iota_i \colon B_i \to C_i$ form a chain map.

In this situation, we can form the \textit{quotient complex}
\begin{equation*}
    \def\diagcolsep{3.0em}
    \def\diagrowsep{2.5em}
    \def\labellift{0.0em}
    \begin{tikzcd}[column sep=\diagcolsep, row sep=\diagrowsep]
        \cdots \arrow[r, "\partial_{i+2}"{yshift=\labellift}]
        & \dfrac{C_{i+1}}{B_{i+1}} \arrow[r, "\partial_{i+1}"{yshift=\labellift}]
        & \dfrac{C_i}{B_i} \arrow[r, "\partial_{i}"{yshift=\labellift}]
        & \dfrac{C_{i-1}}{B_{i-1}} \arrow[r, "\partial_{i-1}"{yshift=\labellift}]
        & \cdots
    \end{tikzcd}
\end{equation*}

Given a chain map $f_\bullet \colon B_\bullet \to C_\bullet$, the collections of modules
\begin{itemize}
    \item $\{\ker(f_i)\}$ form a subcomplex $\ker(f)_\bullet$ of $B_\bullet$
    \item $\{\im(f_i)\}$ form a subcomplex $\im(f)_\bullet$ of $C_\bullet$
    \item $\{\coker(f_i)\}$ form a quotient complex $\coker(f)_\bullet$ of $C_\bullet$
    \item $\{\coim(f_i)\}$, where $\coim(f_i) \coloneqq B_i/\ker(f_i)$, form a quotient complex $\coim(f)_\bullet$ of $B_\bullet$ isomorphic to $\im(f)_\bullet$
\end{itemize}

Morphisms of complexes automatically induce well-defined maps between the homologies of the complexes for any degree $i$ defined as follows:

\begin{dfn}[Induced Maps in (Co)homology]
    \label{dfn:InducedHomMap}
    Let $f_\bullet \colon C_\bullet \to D_\bullet$ be a chain map.
    The \textit{induced map on homology at degree} $i$ is defined as
    \begin{align*}
        \hat{f}_i \coloneqq H_i(f_\bullet) \colon H_i(C_\bullet) &\longrightarrow H_i(D_\bullet) \\
        [x] &\longmapsto [f_i(x)],
    \end{align*}
    where $[x] \in H_i(C_\bullet)$ is an equivalence class.
    An analogous definition holds for the induced maps between the cohomologies of two cochain complexes given a cochain map.
\end{dfn}

\begin{prop}[Functoriality of (Co)homology]
    \label{prop:funcofHom}
    Let $\id^C_\bullet \colon C_\bullet \to C_\bullet$ be the identity chain map and suppose $f_\bullet \colon B_\bullet  \to C_\bullet$ and $g_\bullet \colon C_\bullet \to D_\bullet$ are two chain maps.
    Then $H_i$ preserves the identity map and the composition of chain maps as follows:
    \begin{align*}
        \id^{H(C)}_i \coloneqq H_i(\id^C_\bullet) \colon H_i(C_\bullet) &\longrightarrow H_i(C_\bullet) \\
        [x] &\longmapsto [\id^C_i(x)] = [x],
    \end{align*}
    and
    \begin{equation*}
        H_i(g_\bullet \circ f_\bullet) = H_i(g_\bullet) \circ H_i(f_\bullet).
    \end{equation*}

    The same holds for $H^i$ and the composition of cochain maps.\footnote{This is because (co)homology is an additive covariant functor from the category of (co)chain complexes of $R$-modules to $R$-modules.}
\end{prop}

We are often interested in chain maps that satisfy additional properties.
An \textit{isomorphism} of chain complexes is a chain map $f_\bullet \colon C_\bullet \to D_\bullet$ such that each $f_i$ is an $R$-module isomorphism.
This notion is too strong for most applications.
A less strict notion of fundamental importance in homological algebra is the following:

\begin{dfn}[Quasi-Isomorphism of Chain Complexes]
    A chain map $f_\bullet \colon C_\bullet \to D_\bullet$ is said to be a \textit{quasi-isomorphism} if it induces an isomorphism in homology at each degree $i$, i.e., if $\hat{f}_i \colon H_i(C_\bullet) \to H_i(D_\bullet)$ is an isomorphism for every $i$.
    We say that $C_\bullet$ and $D_\bullet$ are \textit{quasi-isomorphic} chain complexes if there exists a quasi-isomorphism between them.
\end{dfn}

Thus, an isomorphism of chain complexes is necessarily a quasi-isomorphism, but the converse need not be true.
There is a useful construction for detecting when a chain map is a quasi-isomorphism and for characterizing induced maps in homology in general, however.
First, note that given a complex, we may want to shift the indices labeling the spaces.
The following notion formalizes this, with an analogous notion holding for cochain complexes:

\begin{dfn}[Translation Functor]
    Let $C_\bullet$ be a complex.
    The \textit{translation functor} $C_\bullet \mapsto C[t]_\bullet$ is defined by
\begin{align*}
    C[t]_i &\coloneqq C_{i+t}, \\
    \partial^{C[t]}_i &\coloneqq (-1)^t \partial^C_{i+t}.
\end{align*}
\end{dfn}

We then have the following construction:

\begin{dfn}[Mapping Cone]
\label{dfn:mappingcone}
    Let $f_\bullet \colon A_\bullet \to B_\bullet$ be a chain map.
    The \textit{mapping cone} of $f_\bullet$, denoted by $MC(f)_\bullet$, is a complex with objects
    \[
        MC(f)_i = A_{i-1} \oplus B_i
    \]
    and boundary maps
    \[
        \partial^{MC(f)}_i = \begin{pmatrix}
        -\partial_{i-1}^A & 0 \\
        -f_{i-1} & \partial_i^B
    \end{pmatrix}.
    \]
\end{dfn}

It can be shown that \textit{$f_\bullet$ is a quasi-isomorphism if and only if $MC(f)_\bullet$ is exact}.
One can in fact derive a long exact sequence relating the homologies of the mapping cone to those of $A_\bullet$ and $B_\bullet$, which is useful for determining the properties of the induced maps $\hat{f}_i$ such as their kernel and cokernel.

For chain complexes of arbitrary $R$-modules, the notion of a quasi-isomorphism does not necessarily yield an equivalence relation.
The following notion, inspired by the notion of a homotopy in topology, however, does:

\begin{dfn}[Chain Homotopy]
    \label{dfn:homotopy}
    A \textit{chain homotopy} between two chain maps $f_\bullet, g_\bullet \colon C_\bullet \to D_\bullet$ is a collection of maps $h_i \colon C_{i} \to D_{i+1}$ such that
    \[
        f_i - g_i = \partial_{i+1}^D \circ h_i + h_{i-1} \circ \partial_i^C.
    \]
    We say that $f_\bullet$ is \textit{homotopic} to $g_\bullet$ and write $f_\bullet \sim g_\bullet$ if there is a homotopy $h$  between them.
\end{dfn}
It is important to note that the maps $h_i$ do \textit{not} necessarily form a chain map!

\begin{dfn}[Homotopy Equivalence]
    \label{dfn:homotopy-equiv}
    A chain map $f_\bullet \colon C_\bullet \to D_\bullet$ is a \textit{homotopy equivalence} if there is a chain map $g_\bullet \colon D_\bullet \to C_\bullet$ such that $f_\bullet \circ g_\bullet \sim \id^D_\bullet$ and $g_\bullet \circ f_\bullet \sim \id^C_\bullet$. $g_{\bullet}$ is then said to be a \textit{homotopy-inverse} of $f_{\bullet}$. 
    The complexes $C_\bullet$ and $D_\bullet$ are said to be \textit{homotopy equivalent} if there is a homotopy equivalence $f_\bullet \colon C_\bullet \to D_\bullet$ between them, and we then write $C_\bullet \sim D_\bullet$.
    If only $g_\bullet \circ f_\bullet \sim \id^C_\bullet$ is satisfied, we say that $g_{\bullet}$ is a \textit{homotopy left-inverse} of $f_{\bullet}$.
\end{dfn}

In other words, two complexes are homotopy equivalent if they admit chain maps in both directions that are not necessarily inverses of each other directly but merely up to homotopy.
In the case where a chain map is homotopic to the zero chain map or a complex is homotopy equivalent to the zero complex, we say they are \textit{null-homotopic}.

It can be verified that the homotopy relation between chain maps and the relation of homotopy equivalence between complexes are both equivalence relations.
We also have the following results on the properties of homotopies under basic operations on (co)chain maps:

\begin{lem}
\label{lem:homotopyrelations}
    Let \(f_\bullet,f^0_\bullet,f^1_\bullet,\tilde{f}^0_\bullet,\tilde{f}^1_\bullet \colon L_\bullet \to M_\bullet\) and \(g_\bullet,g^0_\bullet,g^1_\bullet \colon M_\bullet\to N_\bullet\) be chain maps.
    Then
    \begin{enumerate}
        \item[(i)] If $f^0_\bullet \sim \tilde{f}^0_\bullet$ and $f^1_\bullet \sim \tilde{f}^1_\bullet$, then $f^0_\bullet \pm f^1_\bullet \sim \tilde{f}^0_\bullet \pm \tilde{f}^1_\bullet$.
        \item[(ii)] If $f_\bullet^0 \sim \tilde{f}^0_\bullet$ and $f_\bullet^1 \sim \tilde{f}^1_\bullet$, then $f_\bullet^0 \oplus f_\bullet^1 \sim \tilde{f}^0_\bullet \oplus \tilde{f}^1_\bullet$.
        \item[(iii)] If \(f_\bullet\sim 0\) or \(g_\bullet\sim 0\), then \(g_\bullet \circ f_\bullet\sim 0\).
        \item[(iv)] If \(f^0_\bullet\sim f^1_\bullet\) and \(g^0_\bullet \sim g^1_\bullet\), then \(g^0_\bullet \circ f^0_\bullet \sim g^1_\bullet \circ f^1_\bullet\).
    \end{enumerate}
\end{lem}

\begin{proof}
    \begin{enumerate}
        \item[(i)] The required homotopies are the sums or differences of the original ones.
        \item[(ii)] The required homotopies are the direct sums of the original ones.
        \item[(iii)] Without loss of generality, let $g_\bullet$ be homotopic to the $0$ chain map.
            Then there exist maps $h_i \colon M_i \to N_{i+1}$ such that $g_i = \partial^N_{i+1} \circ h_i + h_{i-1} \circ \partial^M_i$.
            Then
        \[
            g_i \circ f_i = \partial^N_{i+1} \circ h_i \circ f_i + h_{i-1} \circ \partial^M_i \circ f_i.
        \]
        Since $f_\bullet$ is a chain map, we have $\partial^M_i \circ f_i = f_{i-1} \circ \partial^L_i$.
        Then
        \[
            g_i \circ f_i = \partial^N_{i+1} \circ h_i \circ f_i + h_{i-1} \circ f_{i-1} \circ \partial^L_i.
        \]
        The maps $k_i \coloneqq h_i \circ f_i \colon L_i \to N_{i+1}$ thus form a homotopy between $g_\bullet \circ f_\bullet$ and the zero chain map.
        \item[(iv)] $f_\bullet^0 \sim f^1_\bullet$ and $g^0_\bullet \sim g^1_\bullet$ immediately imply $f_\bullet^1 - f^0_\bullet \sim 0$ and $g^1_\bullet - g^0_\bullet \sim 0$.
            The result of the previous part then implies $g^1_\bullet \circ (f^1_\bullet - f^0_\bullet) \sim 0$ and $(g^1_\bullet - g^0_\bullet) \circ f^0_\bullet \sim 0$.
            Adding these two gives
        \begin{align*}
            &g^1_\bullet \circ (f^1_\bullet - f^0_\bullet) + (g^1_\bullet - g^0_\bullet) \circ f^0_\bullet \\
            &= g^1_\bullet \circ f^1_\bullet - g^1_\bullet \circ f^0_\bullet + g^1_\bullet \circ f^0_\bullet - g^0_\bullet \circ f^0_\bullet \\
            &= g^1_\bullet \circ f^1_\bullet - g^0_\bullet \circ f^0_\bullet \sim 0,
        \end{align*}
       which implies $g^1_\bullet \circ f^1_\bullet \sim g^0_\bullet \circ f^0_\bullet$. \qedhere
    \end{enumerate}
    \end{proof}
The significance of the concept of a chain homotopy is due to the following result:

\begin{lem}
    Let $f_\bullet, g_\bullet \colon A_\bullet \to B_\bullet$ be homotopic chain maps.
    Then they induce the same maps on (co)homology.
    Homotopy equivalent chain complexes have isomorphic (co)homology.
    \label{lem:homtopInduceHomology}
\end{lem}

\begin{proof}
    Let $[x] \in H_i(A_\bullet)$.
    Then $x \in \ker \partial_i^A$.
    Since $f_\bullet,g_\bullet$ are homotopic, there exist maps $h_i \colon A_i \to B_{i+1}$ such that
    \[
        g_i(x) - f_i(x) = \partial_{i+1}^B(h_i(x)) + h_{i-1}(\partial_i^A(x)).
    \]
    Since $x \in \ker \partial_i^A$, the last term above vanishes.
    Then $g_i(x) - f_i(x) \in \im \partial_{i+1}^B$, so it vanishes in the $i$-th homology of $B_\bullet$.
    This shows that $f_\bullet, g_\bullet$ induce the same map in homology.

    It then follows that if $\alpha_\bullet \colon A_\bullet \to B_\bullet$ and $\beta_\bullet \colon B_\bullet \to A_\bullet$ are chain maps such that $\alpha_\bullet \circ \beta_\bullet \sim \id^B_\bullet$ and $\beta_\bullet \circ \alpha_\bullet \sim \id^A_\bullet$, they induce maps in homology that are inverses of each other.
    Thus, these induced maps in homology are isomorphisms.
\end{proof}

\Cref{lem:homtopInduceHomology} implies that homotopy equivalent chain complexes are quasi-isomorphic, but the converse is not true in general.
However, there is an important setting where both notions coincide:

\begin{thm}
    Let $f_\bullet \colon C_\bullet \to D_\bullet$ be a quasi-isomorphism between bounded-above complexes of projective $R$-modules.
    Then $f_\bullet$ is a homotopy equivalence.
\end{thm}

By ``bounded-above complexes'', we mean complexes whose terms $C_i$ are all $0$ above a certain index $j$.
Examples of projective $R$-modules include vector spaces and free $R$-modules, i.e., $R$-modules $M$ such that $M \cong R^n$.
Thus, bounded-above complexes of projective $R$-modules cover most applications of homological algebra to QEC.
In the decoding applications to follow, however, the notion of a homotopy equivalence is more useful and we will use this terminology unless otherwise specified.

Two notions that appear often in this work are as follows:

\begin{dfn}[Retract and Deformation Retract]
\label{dfn:defretract}
    Let $\iota_\bullet \colon A_\bullet \to B_\bullet$ and $\rho_\bullet \colon B_\bullet \to A_\bullet$ be chain maps.
    The complex $A_\bullet$ is called a \textit{retract} of $B_\bullet$ if $\rho_\bullet \circ \iota_\bullet = \id^A_\bullet$.
    If $\iota_\bullet \circ \rho_\bullet \sim \id^B_\bullet$ also holds, then we say $A_\bullet$ is a \textit{deformation retract} of $B_\bullet$.
\end{dfn}

When we have a deformation retract, \Cref{prop:funcofHom,lem:homtopInduceHomology} immediately imply that the two complexes are quasi-isomorphic.

Given two chain complexes $C_\bullet$ and $D_\bullet$, there are a variety of ways in homological algebra for combining them to build other chain complexes.
The most important for error correction applications is the following:

\begin{dfn}[Tensor Product of Chain Complexes]
Let $(A_\bullet,\partial_\bullet^A)$ and $(B_\bullet,\partial_\bullet^B)$ be chain complexes of $R$-modules.
The \textit{tensor product} of $A_\bullet$ and $B_\bullet$ is the chain complex $A_\bullet \otimes_R B_\bullet$ consisting of the $R$-modules
\[
    (A_\bullet \otimes_R B_\bullet)_{n} = \bigoplus_{i+j=n} A_i \otimes_R B_j
\]
and boundary maps
\begin{equation*}
    \partial^{A \otimes B}_n = \bigoplus_{i+j=n} \partial^A_i \otimes_R \id^B_j + (-1)^i \id^A_i \otimes_R \partial_j^B,
\end{equation*}
where $\id^A_i$ ($\id^B_j$) refers to the identity map on $A_i$ ($B_j$).
\end{dfn}

\begin{rmk}
\label{rmk:tenschainmaps}
     Let $f_\bullet \colon A_\bullet \to B_\bullet$ and $g_\bullet \colon C_\bullet \to D_\bullet$ be chain maps and consider the tensor product complexes $A_\bullet \otimes C_\bullet$ and $B_\bullet \otimes D_\bullet$.
     There is a natural chain map between these given as follows:
     \[
         f_\bullet \otimes g_\bullet \colon A_\bullet \otimes C_\bullet \to B_\bullet \otimes D_\bullet,
     \]
     where
     \[
         (f_\bullet \otimes g_\bullet)_n = \bigoplus_{i+j=n} f_i \otimes g_j.
     \]
     It obeys the composition
     \[
         f_\bullet \otimes g_\bullet = (f_\bullet \otimes \id^D_\bullet)(\id^A_\bullet \otimes g_\bullet),
     \]
     where $\id^D_\bullet \colon D_\bullet \to D_\bullet$ ($\id^A_\bullet \colon A_\bullet \to A_\bullet$) is the identity chain map consisting of the identity $R$-module maps $\id^D_i \colon D_i \to D_i$ ($\id^A_i \colon A_i \to A_i$) defined by $\id^D_i(x) = x$ ($\id^A_i(x) = x$) at each degree.
\end{rmk}

It is natural to consider whether homotopy equivalences interact nicely with other operations on chain complexes such as the tensor product.
The following result demonstrates that this is the case.

\begin{prop}
    \label{prop:induced_homotopy_tensor_product}
    Let $C_\bullet, D_\bullet, D'_\bullet, C'_\bullet$ be complexes of $R$-modules and suppose $C_\bullet \sim C_\bullet'$ and $D_\bullet \sim D_\bullet'$.
    Then $C_\bullet \otimes_R D_\bullet \sim C'_\bullet \otimes_R D_\bullet'$.
\end{prop}

Before proving \Cref{prop:induced_homotopy_tensor_product}, we first establish the following lemma.
For notational convenience, we suppress the subscript $R$ in the tensor product.

\begin{lem}
\label{lemma:tensorprodhomotopy}
    Let $f^0_\bullet, f^1_\bullet \colon C _\bullet \to C_\bullet'$ and $g^0_\bullet, g^1_\bullet \colon D_\bullet \to D'_\bullet$ be chain maps such that $f^0_\bullet \sim f^1_\bullet$ and $g^0_\bullet \sim g^1_\bullet$.
    Then $f^0_\bullet \otimes g^0_\bullet \sim f^1_\bullet \otimes g^1_\bullet$.
\end{lem}

\begin{proof}
    By \Cref{lem:homotopyrelations}, chain homotopies are preserved under composition.
    Since $(f^0_\bullet \otimes g^0_\bullet) = (f^0_\bullet \otimes \id^{D'}_\bullet)(\id^C_\bullet \otimes g^0_\bullet)$ by \Cref{rmk:tenschainmaps}, it suffices to prove the statement for $f^0_\bullet = f^1_\bullet = \id^C_\bullet$.

    Let $h^D_j \colon D_j \to D'_{j+1}$ be the homotopies.
    For $i+j = n$, we define the maps
    \begin{align*}
        h^{C \otimes D}_{i,j} \colon C_i \otimes D_j &\longrightarrow C_i \otimes D'_{j+1} \\
        c \otimes d &\longmapsto (-1)^i c \otimes h^D_j(d)
    \end{align*}
    on pure tensors $c \otimes d \in C_i \otimes D_j$ and extend them $R$-linearly.
    With these, we can define the degree-1 map $h^{C \otimes D}_n \colon (C \otimes D)_n \to (C \otimes D')_{n+1}$ via the maps $h^{C \otimes D}_{i,j}$ as $h^{C \otimes D}_n = \oplus_{i+j=n} h^{C \otimes D}_{i,j}$.
    By $R$-linearity, it suffices to prove that $h_n^{C \otimes D}$ is a homotopy for pure tensors and for one part of the direct sum.
    Note that for $c \otimes d \in C_i \otimes D_j$,
    \begin{align*}
        &h^{C \otimes D}_{n-1}(\partial^{C \otimes D}_n(c \otimes d))=h^{C \otimes D}_{n-1}(\partial^C_i(c) \otimes d + (-1)^i c \otimes \partial^D_j(d)) \\
        &\quad=(-1)^{i-1} \partial^C_i(c) \otimes h^D_j(d) + (-1)^{i+i} c \otimes h^D_{j-1}(\partial^D_j(d)).
    \end{align*}
    On the other hand,
    \begin{align*}
       &\partial^{C \otimes D}_{n+1} (h^{C \otimes D}_n(c \otimes d))= (-1)^i \partial^{C \otimes D}_{n+1} (c \otimes h^D_j(d)) \\
        &\quad=(-1)^i \partial^C_i(c) \otimes h^D_j(d) + (-1)^{i+i} c \otimes \partial^D_{j+1}(h^D_j(d)).
    \end{align*}
    Adding these together gives
\begin{align*}
    &h^{C \otimes D}_{n-1}(\partial^{C \otimes D}_n(c \otimes d)) + \partial^{C \otimes D}_{n+1} (h^{C \otimes D}_n(c \otimes d)) = c \otimes (h^D_{j-1}(\partial^D_j(d))+ \partial^D_{j+1}(h^D_j(d)))\\
    &\quad= c \otimes (g^0_j(d) - g^1_j(d)) \\
    &\quad= (\id^C_i \otimes g^0_j)(c \otimes d) - (\id^C_i \otimes g^1_j)(c \otimes d)
\end{align*}
as needed.
\end{proof}

\begin{proof}[Proof of \Cref{prop:induced_homotopy_tensor_product}]
    Let $f_\bullet \colon C_\bullet \to C'_\bullet$ and $f'_\bullet \colon D_\bullet \to D'_\bullet$ be homotopy equivalences with homotopy inverses $g_\bullet \colon C'_\bullet \to C_\bullet$ and $g'_\bullet \colon D'_\bullet \to D_\bullet$, respectively.
    We will show that $f_\bullet \otimes f'_\bullet \colon C_\bullet \otimes_R D_\bullet \to C'_\bullet \otimes_R D'_\bullet$ is a homotopy equivalence by showing that $g_\bullet \otimes g'_\bullet$ is a homotopy inverse.

    This, however, immediately follows from \Cref{lemma:tensorprodhomotopy} by considering the pairs of homotopies $f_\bullet \circ g_\bullet \sim \id^{C'}_\bullet$, $f'_\bullet \circ g'_\bullet \sim \id^{D'}_\bullet$ and $g_\bullet \circ f_\bullet \sim \id^C_\bullet$, $g'_\bullet \circ f'_\bullet \sim \id^D_\bullet$.
\end{proof}

\begin{rmk}
    In general, if $h^C_i \colon C_i \to C'_{i+1}$ and $h^D_j \colon D_j \to D'_{j+1}$ are the homotopies between $f^0_\bullet, f^1_\bullet$ and $g^0_\bullet, g^1_\bullet$ in \Cref{lemma:tensorprodhomotopy}, the homotopy $h^{C \otimes D}_n$ at the tensor product level is
    \[
        h^{C \otimes D}_n(c \otimes d) = h^C_i(c) \otimes g^0_j(d) + (-1)^i f^1_i(c) \otimes h^D_j(d)
    \]
    for an element $c \otimes d \in C_i \otimes D_j$.
\end{rmk}

\subsubsection{Double Complexes and Spectral Sequences}
\label{sec:doubcomps&SS}

We do not rigorously define double complexes and spectral sequences here but merely establish the notation and conventions we will use throughout the paper, following the exposition in Ref.~\cite{balasubramanian2026passiveselfcorrectingquantummemory}.

A double complex can be thought of as a two-dimensional grid of modules where each row and each column of the grid forms a complex and each square in the grid anti-commutes.
Double complexes often appear in the context of spectral sequences.

A spectral sequence consists of a collection of modules $\{E_{p,q}^r\}$ for all integers $p,q$ and $r \geq 0$, boundary maps $d^{r,0}_{p,q} \colon E^r_{p,q} \to E^r_{p+r-1, q-r}$, and isomorphisms
\[
    E^{r+1}_{p,q} \cong \ker(d^{r,0}_{p,q})/\im(d^{r,0}_{p-r+1, q+r}) = H_{p,q}(E^r_{p,q}).
\]

The index $r$ denotes the $r$-th \textit{page} of the spectral sequence.
Each page can be visualized as a collection of modules laid out on a two-dimensional grid with coordinates $(p,q)$.
Note that in the applications to follow, we may have other morphisms $d^{r,i}_{p,q} \colon E^r_{p,q} \to E^r_{p+r+i-1, q-r-i}$ for $i > 0$ present on a given page $r$.
These additional maps are not necessarily assumed to be the boundary maps of a complex unless otherwise specified.

A few examples of the maps between the modules in a page of a spectral sequence are shown in \eqref{eq:SSpage} for $r = 0$.
\begin{equation}
    \label{eq:SSpage}
    \def\diagcolsep{3.75em}
    \def\diagrowsep{2.81em}
    \def\labellift{0.00em}
    \begin{tikzcd}[column sep=\diagcolsep, row sep=\diagrowsep,
        execute at end picture={
            \draw[->] ([xshift=1em, yshift=-1em]\tikzcdmatrixname-4-4.south east)
                -- node[right] {$q$} ([xshift=1em]\tikzcdmatrixname-1-4.north east);
            \draw[->] ([xshift=1em, yshift=-1em]\tikzcdmatrixname-4-4.south east)
                -- node[below] {$p$} ([yshift=-1em]\tikzcdmatrixname-4-1.south west);
        }]
        E^0_{p+1,q+1} & E^0_{p,q+1} & E^0_{p-1,q+1} & E^0_{p-2,q+1} \\
        E^0_{p+1,q}
        & E^0_{p,q}
            \arrow[r, "d^{0,0}_{p,q}"{yshift=\labellift}]
            \arrow[d, "d^{0,1}_{p,q}" description]
            \arrow[ddl, "d^{0,2}_{p,q}" {description, pos=1/3}]
        & E^0_{p-1,q} & E^0_{p-2,q} \\
        E^0_{p+1,q-1} & E^0_{p,q-1} & E^0_{p-1,q-1} & E^0_{p-2,q-1} \\
        E^0_{p+1,q-2} & E^0_{p,q-2} & E^0_{p-1,q-2} & E^0_{p-2,q-2}
    \end{tikzcd}
\end{equation}

We define the \textit{total complex} $\mathrm{Tot}(E^r)$ of the $r$-th page to consist of the objects
\[
    \mathrm{Tot}(E^r)_n \coloneqq \bigoplus_{p+q = n} E^r_{p,q}
\]
and boundary maps
\begin{align*}
    \partial^{\mathrm{Tot},r}_n &\colon \mathrm{Tot}(E^r)_n \longrightarrow \mathrm{Tot}(E^r)_{n-1} \\
    \partial^{\mathrm{Tot},r}_n &= \sum_{p+q = n} \sum_i d^{r,i}_{p,q}
\end{align*}
called the \textit{total boundary map}.

The assumption that $\partial^{\mathrm{Tot},r}_{n-1} \circ \partial^{\mathrm{Tot},r}_n = 0$ implies that $\sum_{i+j=k} d^{r,i} \circ d^{r,j} = 0$ for any $k \geq 0$.
In the context of \eqref{eq:SSpage}, where we assume for each $E^0_{p,q}$ the existence of only the three maps $d^{0,0}, d^{0,1}, d^{0,2}$ indicated there, this implies the following conditions we will use later:\footnote{The second and third conditions here differ by a minus sign from our usual conventions for chain maps and homotopies, but this is immaterial for the QEC applications to follow since we specialize to $R = \bbF_2$.}
\begin{enumerate}
    \item For $k = 0$: $d^{0,0}_{p-1,q} \circ d^{0,0}_{p,q} = 0$.
        This implies the maps $d^{0,0}$ are boundary maps.
    \item For $k=1$: $d^{0,0}_{p,q-1} \circ d^{0,1}_{p,q} + d^{0,1}_{p-1,q} \circ d^{0,0}_{p,q} = 0$.
        This implies that the squares in the diagram anti-commute, so we can view the maps $d^{0,1}$ as chain maps.
    \item For $k=2$: $d^{0,1}_{p,q-1} \circ d^{0,1}_{p,q} + d^{0,0}_{p+1,q-2} \circ d^{0,2}_{p,q} + d^{0,2}_{p-1,q} \circ d^{0,0}_{p,q} = 0$.
        This implies that $d^{0,1} \circ d^{0,1}$ is null-homotopic under the homotopy maps $d^{0,2}$.
\end{enumerate}

When dealing with spectral sequences for vector spaces in particular, there is a systematic procedure that we outline in \Cref{sec:HPLdecomps} for obtaining the boundary map $\partial^{\mathrm{Tot},r+1}$ on the total complex of the $(r+1)$-th page of a spectral sequence given the data on the preceding page such that $(\mathrm{Tot}(E^r), \partial^{\mathrm{Tot},r})$ and $(\mathrm{Tot}(E^{r+1}), \partial^{\mathrm{Tot},r+1})$ are homotopy equivalent.

\subsection{Homological QEC}

In this section, we specialize to $R = \bbF_2$ and chain complexes $C_\bullet$ of finite-dimensional $\bbF_2$-vector spaces of length at most 2.
We also assume all vector spaces are equipped with a basis.

There is a correspondence between chain complexes of $\bbF_2$-vector spaces and classical error-correcting codes as follows:

\begin{rmk}
   An $[n,k,d]$ classical linear code $C$, where $n$ is the number of bits, $k$ the number of logical bits, and $d$ the distance, is specified by an $(n-k) \times n$ parity-check matrix $\partial_1$ with entries in $\bbF_2$.
   Its kernel is the codespace and the dimension of the kernel is $k$.
   We can represent this parity-check matrix by the following chain complex:
    \begin{equation*}
        \def\diagcolsep{2.5em}
        \def\diagrowsep{2.5em}
        \def\labellift{0.0em}
        C_\bullet \colon
        \begin{tikzcd}[column sep=\diagcolsep, row sep=\diagrowsep]
            0 \arrow[r]
            & C_1 = \bbF_2^n \arrow[r, "\partial_1"{yshift=\labellift}]
            & C_0 = \bbF_2^{n-k} \arrow[r]
            & 0 \mathrlap{.}
        \end{tikzcd}
    \end{equation*}
    Note that the homology of the above complex at $C_1$ is
    \[
        H_1(C_\bullet) = \frac{\ker \partial_1}{\Ima(0 \to C_1)} \cong \ker \partial_1,
    \]
    which implies that $k = \dim H_1(C_\bullet)$.

    Let $|c|$ be the \textit{Hamming weight} of a vector $c \in \bbF_2^n$, i.e., the number of non-zero entries it has.
    The distance $d$ of the code is
    \[
        d = \min \{|c| \ | \ c \in \ker \partial_1, c \neq 0 \}.
    \]
    In general, any matrix with entries in $\bbF_2$ defines a classical error-correcting code by taking its kernel to be the codespace.
\end{rmk}

\begin{rmk}
    A binary \nkd{n}{k}{d} CSS code $Q$ is specified by two classical codes that are the kernels $\ker H_X$ and $\ker H_Z$ of two binary parity-check matrices $H_X$ and $H_Z$, respectively.
    Both matrices have $n$ columns corresponding to the $n$ qubits of the code.
    The $n_X$ rows of $H_X$ represent the $X$ stabilizers of the code and the $n_Z$ rows of $H_Z$ represent the $Z$ stabilizers.

    These stabilizers are all required to pairwise commute, which is equivalent to the condition that $H_Z H_X^T = 0$ or, equivalently, $H_X H_Z^T = 0$.
    We can therefore represent this code as a length-2 chain complex\footnote{We can also define the chain complex with $H_X^T$ first and $H_Z$ second.}
\begin{equation}
\label{eq:CSScodecomplex}
    \def\diagcolsep{2.5em}
    \def\diagrowsep{2.5em}
    \def\labellift{0.0em}
    Q_\bullet \colon
    \begin{tikzcd}[column sep=\diagcolsep, row sep=\diagrowsep]
        0 \arrow[r]
        & Q_2 = \bbF_2^{n_Z} \arrow[r, "H_Z^T"{yshift=\labellift}]
        & Q_1 = \bbF_2^{n} \arrow[r, "H_X"{yshift=\labellift}]
        & Q_0 = \bbF_2^{n_X} \arrow[r]
        & 0 \mathrlap{.}
    \end{tikzcd}
\end{equation}

Conversely, any chain complex $Q_\bullet$ of $\bbF_2$-vector spaces can be used to define a CSS code $Q$ by selecting any three consecutive terms $Q_{i+1}, Q_i, Q_{i-1}$ to be the space of $Z$ checks, qubits, and $X$ checks, respectively, and defining $H_Z^T \coloneqq \partial_{i+1}$ and $H_X \coloneqq \partial_i$.

For a CSS code represented as a chain complex, we henceforth adopt the convention that $\partial_1$ is the $X$-type parity-check matrix and $\partial_2^T$ is the $Z$-type parity-check matrix.
\end{rmk}

\begin{rmk}
    \label{rmk:kofCSScode}
        Note that by definition, the $Z$ logical operators of $Q$ commute with the $X$ stabilizers but are not themselves $Z$ stabilizers.
        The first condition implies that they are in $\ker H_X$ and the second condition that they are \textit{not} in $\Ima H_Z^T$.
        Thus, they are elements of $H_1(Q_\bullet) = \ker H_X/\Ima H_Z^T$, where the $[0]$ equivalence class in $H_1(Q_\bullet)$ represents the stabilizers and the non-zero equivalence classes the non-trivial logical operators.

    Taking the transpose of the maps in \eqref{eq:CSScodecomplex} gives the cochain complex
    \begin{equation*}
        \def\diagcolsep{2.5em}
        \def\diagrowsep{2.5em}
        \def\labellift{0.0em}
        Q^\bullet \colon
        \begin{tikzcd}[column sep=\diagcolsep, row sep=\diagrowsep]
            0
            & Q^2 = \bbF_2^{n_Z} \arrow[l]
            & Q^1 = \bbF_2^{n} \arrow[l, "H_Z"'{yshift=\labellift}]
            & Q^0 = \bbF_2^{n_X} \arrow[l, "H_X^T"'{yshift=\labellift}]
            & 0 \arrow[l] \mathrlap{.}
        \end{tikzcd}
    \end{equation*}
    By similar logic, $H^1(Q^\bullet) = \ker H_Z/\Ima H_X^T$ represents the vector space of $X$ logical operators.
    It can be shown that $H^1(Q^\bullet) \cong H_1(Q_\bullet)$.\footnote{This isomorphism is not true in general, but holds when working with complexes of finite-dimensional vector spaces.}
    Then $k$ in fact equals
    \[
        k = \dim H^1(Q^\bullet) = \dim H_1(Q_\bullet).
    \]
    Let
    \begin{align*}
        d_X &= \min \{ |c| \ | \ c \in \bbF_2^n, [c] \in H^1(Q^\bullet), [c] \neq [0] \}, \hspace{1em} \\
        d_Z &= \min \{ |c| \ | \ c \in \bbF_2^n, [c] \in H_1(Q_\bullet), [c] \neq [0] \}
    \end{align*}
    denote the $X$ \textit{distance} and $Z$ \textit{distance} of the code, respectively.
    Then we define
    \[
        d = \min\{d_X, d_Z\}
    \]
    to be the \textit{distance} of the code.
\end{rmk}

\subsection{Noise Models and Fault Complexes}
\label{sec:noisemodels}

There are several ways to model the noise afflicting systems in QEC.
The most restrictive setting is that of data qubit noise, which is also referred to as the code-capacity setting.
Examples of this kind of noise include single-qubit depolarizing noise and independent bit- and phase-flip noise.
Note that for CSS codes, it is common to split the decoding problem into an $X$ and a $Z$ part.
We therefore focus on a single parity-check matrix in what follows, as results for the other Pauli-type checks hold analogously.
A phase-flip ($Z$) error is then modeled as an $n$-qubit vector $e \in \mathbb{F}_2^n$.
The corresponding syndrome $s \in \mathbb{F}_2^m$ can be computed as $s = \partial_1 e$, where $m$ is the number of rows of $\partial_1 = H_X$.

More generally, the syndrome is obtained by measurement operations that are also noisy.
In what is called the phenomenological noise model, we instead obtain a noisy syndrome
\[
    s = \partial_1 e + e_\text{s},
\]
where $e \in \mathbb{F}_2^n$ models the data qubit error and $e_\text{s} \in \mathbb{F}_2^m$ the syndrome error.
In circuit-level noise, we instantiate a quantum circuit for measuring the syndrome and consider errors on all of the operations that make up that circuit.

\subsubsection{The Fault Complex}
\label{subsec:faultcomplex}

Let $C_{\bullet}$ be the chain complex of an $[n,k,d]$ classical code $C$ with parity-check matrix $\partial^C_1$, i.e.,
\[
    C_\bullet \colon
    \begin{tikzcd}[column sep=2.5em]
        \bbF_2^n \arrow[r, "\partial^C_1"] & \bbF_2^{n-k} \mathrlap{.}
    \end{tikzcd}
\]
In what follows, we define $C^*_{\bullet}$ to be the chain complex that has the transpose of the parity-check matrix of $C$ as its boundary map:
\[
    C^*_\bullet \colon
    \begin{tikzcd}[column sep=2.5em]
        \bbF_2^{n-k} \arrow[r, "(\partial^C_1)^T"] & \bbF_2^n \mathrlap{.}
    \end{tikzcd}
\]
We use the notation $C(t)$ for a family of classical codes indexed by some parameter $t$ and write $C^*(t)_{\bullet}$ and $C(t)_{\bullet}$ for families of the two kinds of induced chain complexes mentioned above. 

A fault complex $F_\bullet$ is a length-3 chain complex that describes a QEC protocol under phenomenological noise~\cite{hillmann2025singleshot}.
We write it as
\begin{equation*}
    F_\bullet \colon
    \begin{tikzcd}[column sep=2.5em]
        F_3 \arrow[r, "\partial_3^F"] & F_2 \arrow[r, "\partial_2^F"] & F_1 \arrow[r, "\partial_1^F"] & F_0 \mathrlap{.}
    \end{tikzcd}
\end{equation*}
Here, we focus on fault complexes of the form $F_\bullet = Q_\bullet \otimes C_\bullet$, where $Q_\bullet$ is a CSS code and $C_\bullet$ is a classical linear code.
In a fault complex, there are two types of faults called primal and dual, which are analogous to $X$ and $Z$ faults in CSS codes.
For primal faults, $F_0$ corresponds to the primal detectors, $F_1$ the primal errors, $F_2$ the primal symmetries, and $F_3$ the relations between primal symmetries.
The primal decoding problem is the same as for the CSS code described by the subcomplex
\begin{equation*}
    F_2 \xrightarrow{\partial_2^F}
    F_1 \xrightarrow{\partial_1^F}
    F_0.
\end{equation*}
The logical correlations of the fault complex represent the information preserved by the protocol in the absence of errors, and the logical errors represent operators that flip the logical correlations but have no (detector) syndrome.
By the K\"{u}nneth formula, these are
\begin{align*}
    &H^1(F^{\bullet}) \cong H^0(C^{\bullet}) \otimes H^1(Q^{\bullet}) \oplus H^1(C^{\bullet}) \otimes H^0(Q^{\bullet})
    \quad &&\text{primal logical correlations}, \\
    &H_1(F_{\bullet}) \cong H_0(C_{\bullet}) \otimes H_1(Q_{\bullet}) \oplus H_1(C_{\bullet}) \otimes H_0(Q_{\bullet})
    \quad &&\text{primal logical errors}.
\end{align*}
In the corresponding cochain complex $F^\bullet$, $F^3$ are the dual detectors, $F^2$ the dual errors, $F^1$ the dual symmetries, and $F^0$ the relations between the dual symmetries.
The dual decoding problem is then described by the subcomplex
\begin{equation*}
    F^3 \xleftarrow{\delta^2_F}
    F^2 \xleftarrow{\delta^1_F}
    F^1.
\end{equation*}
Dual logical errors correspond to $H^2(F^\bullet)$ and dual logical correlations to $H_2(F_\bullet)$:
\begin{align*}
    &H^2(F^{\bullet}) \cong H^0(C^{\bullet}) \otimes H^2(Q^{\bullet}) \oplus H^1(C^{\bullet}) \otimes H^1(Q^{\bullet})
    \quad &&\text{dual logical errors}, \\
    &H_2(F_{\bullet}) \cong H_0(C_{\bullet}) \otimes H_2(Q_{\bullet}) \oplus H_1(C_{\bullet}) \otimes H_1(Q_{\bullet})
    \quad &&\text{dual logical correlations}.
\end{align*}

To give the fault complex an interpretation for specific choices of $C_{\bullet}$, we briefly review memory and stability experiments.
In a $Z$-basis memory experiment, the physical qubits of a CSS code are prepared in the state $\ket{0}^{\otimes n}$, $t$ noisy stabilizer measurement rounds are performed, and the qubits are then destructively measured in the $Z$ basis.
This experiment tests how well the eigenvalue of logical $Z$ is preserved; a logical $X$ error during the protocol is an undetectable logical error that flips the logical $Z$ observable.

An $X$-basis stability experiment has the same structure, except now the observable being preserved is a product of stabilizer generators equal to the identity; the logical error that flips this observable is a string of measurement errors spanning the experiment~\cite{Gidney2022stability}.
The $X$-basis memory experiment and $Z$-basis stability experiment are defined analogously.

Different choices of the classical linear code $C$ lead to different applications.
There are three we consider in \Cref{sec:Applications}:
\begin{itemize}
    \item $C_\bullet = \mathrm{Rep}(t)_\bullet$: The parity-check matrix of the length-$t$ repetition code $\mathrm{Rep}(t)$ has full row rank, i.e., it is surjective.
        Therefore, $H_0(\mathrm{Rep}(t)_{\bullet}) \cong H^0(\mathrm{Rep}(t)^{\bullet}) = 0$ and $H_1(\mathrm{Rep}(t)_{\bullet}) = H^1(\mathrm{Rep}(t)^{\bullet}) = \mathbb F_2$.
        In this case, the primal logical correlations of $F_\bullet = Q_\bullet \otimes \mathrm{Rep}(t)_\bullet$ are generated by $H^0(Q^{\bullet})$, namely products of $X$ stabilizers equal to the identity, and the primal decoding problem is that of an $X$-basis stability experiment.
        On the other hand, the dual logical correlations in $F^\bullet = Q^\bullet \otimes \mathrm{Rep}(t)^\bullet$ are generated by $H_1(Q_{\bullet})$, which represents the logical $Z$ operators.
        It follows that the dual decoding problem is that of a $Z$-basis memory experiment.
        The space of primal errors decomposes as
    \begin{equation*}
        F_1 = (Q_0 \otimes \mathrm{Rep}(t)_1) \oplus (Q_1 \otimes \mathrm{Rep}(t)_0),
    \end{equation*}
    where $\mathrm{Rep}(t)_1$ indexes the $X$-type stabilizer measurement rounds and $\mathrm{Rep}(t)_0$ the $Z$-type stabilizer measurement rounds in between.
    The first summand therefore represents measurement errors, i.e., flips of the outcomes of $X$-type checks, and the second summand represents data errors, i.e., $Z$ errors on qubits between consecutive $X$-type rounds.
    The dual errors in $F^2$ are analogous, with the roles of $X$ and $Z$ exchanged.
    Therefore, local stochastic noise on the fault complex corresponds to local stochastic phenomenological noise.
    \item $C_\bullet = \mathrm{Rep}^*(t)_\bullet$: The boundary map of $\mathrm{Rep}^*(t)_\bullet$ is injective, so
    \begin{align*}
        &H_1(\mathrm{Rep}^*(t)_\bullet) = H^1(\mathrm{Rep}^*(t)^{\bullet}) = 0, \\
        &H_0(\mathrm{Rep}^*(t)_\bullet) = H^0(\mathrm{Rep}^*(t)^{\bullet}) = \mathbb F_2.
    \end{align*}
    By an analogous argument, the primal decoding problem is that of an $X$-basis memory experiment and the dual decoding problem is that of a $Z$-basis stability experiment.
    \item $C_\bullet = \mathrm{Ham}_\bullet$: The $[7,4,3]$ Hamming code, which we denote by $\mathrm{Ham}_\bullet$, has a surjective parity-check matrix, so the same arguments made for $\mathrm{Rep}(t)_\bullet$ apply.
        We note that the fault complex also has an interpretation as ``batched syndrome extraction''~\cite{xu2025batched} when $C_{\bullet}$ is not the repetition code.
\end{itemize}

We only consider primal decoding in this paper, so we say that $Q_{\bullet} \otimes \mathrm{Rep}^*(t)_{\bullet}$ represents an ($X$-basis) stability experiment and $Q_{\bullet} \otimes \mathrm{Rep}^*(t)_\bullet$ represents an ($X$-basis) memory experiment.

\section{Decoding Function Properties}
\label{sec:extra-decoder-props}

We collect here a few statements about decoding functions that arise in the applications we consider.

Recall the minimum-weight decoding function in \Cref{dfn:minwgtDF}.
The following result was first shown in Ref.~\cite{dennis2002topological}:

\begin{prop}
    The minimum-weight decoding function $D_A$ for a CSS code $A_\bullet$ with distance $d_A$ has decoding radius $r= 1/2$.
    \label{prop:min-weight-decoding-radius}
\end{prop}

\begin{proof}
We restrict the following proof to decoding $Z$ errors since an analogous argument holds for $X$ errors.

Let $e \in A_1$ be an error with weight $|e|<\frac{d_A}{2}$.
By the definition of the minimum-weight decoding function, it follows that $|D_A(\partial^A_1(e))| < d_A/2$ since $e \in (\partial^A_1)^{-1}(\partial^A_1(e))$ and the minimum-weight element in $(\partial^A_1)^{-1}(\partial^A_1(e))$ must have Hamming weight at most $|e|$.
It then follows by the triangle inequality that $|D_A(\partial^A_1(e)) - e| < d_A/2 + d_A/2 = d_A$.
By the definition of the code distance, it follows that $D_A(\partial^A_1(e)) - e$ is a stabilizer and therefore that $[D_A(\partial^A_1(e)) - e] = 0$.

We now show there exists an $e \in A_1$ with weight $|e|\geq \frac{d_A}{2}$ such that minimum-weight decoding fails.
Suppose $e_\text{L} \in \ker \partial^A_1 \setminus \im \partial^A_2$ acts as a logical $Z$ error of minimum weight, so that $|e_\text{L}| = d_A$.
Let $e \in A_1$ be an error acting as a $Z$ operator on a $\lfloor \frac{d_A+1}{2} \rfloor$-sized subset of the support of $e_\text{L}$.
Note that since $e_\text{L} \in \ker \partial^A_1$, $\partial^A_1(e) = \partial^A_1(e + e_\text{L})$.
Moreover,
\[
    |e+e_\text{L}| = \left\lceil \frac{d_A-1}{2} \right\rceil \leq \left\lfloor \frac{d_A+1}{2} \right\rfloor = |e|
\]
since $e$ and $e_\text{L}$ cancel each other on $\lfloor \frac{d_A+1}{2} \rfloor$-many overlapping qubits.
Then the minimum-weight decoder may select the recovery operator $e + e_\text{L}$, which causes the decoding to fail since $D_A(\partial^A_1(e)) - e = e_\text{L}$ and $[e_\text{L}] \neq [0]$.
\end{proof}

One property of a decoding function on a CSS code is that when the code is tensored with a fixed vector space, one can define a new decoding function with the same decoding radius on the resulting code in terms of the original decoding function:

\begin{prop}
    \label{prop:decodingradius-tensprod}
    Let $A_\bullet$ be a CSS code with decoding function $D_A$ of decoding radius $r$ and let $V$ be an $\bbF_2$-vector space.
    Define the function
    \begin{align*}
        D_{A \otimes V} \colon \im \partial_1^A \otimes V &\longrightarrow A_1 \otimes V \\
        s \otimes v &\longmapsto D_A(s) \otimes v.
    \end{align*}
    Then $D_{A \otimes V}$ is a decoding function for $A_\bullet \otimes V$ with decoding radius $r$.
\end{prop}

\begin{proof}
    It can be shown that if $A_\bullet, B_\bullet$ are two CSS codes with distances $d_A$ and $d_B$, respectively, then the distance $d$ of the code $A_\bullet \oplus B_\bullet$ is $d = \min\{d_A, d_B\}$ (see Proposition 1.10 in Ref.~\cite{audoux2019tensor}).
    It immediately follows from this that the distance of $A_\bullet \otimes V \cong A_\bullet^{\oplus \dim V}$ is $d_A$.

    Using this, we can let $e \otimes v \in A_1 \otimes V$ be such that $|e \otimes v| < r\, d_A$.
    Since $|e \otimes v| = |e| \cdot |v|$, $|e| < r\, d_A$.
    Note that by the Künneth formula, $H_1(A_\bullet \otimes V) \cong H_1(A_\bullet) \otimes V$.
    It then follows from this and the definitions of $D_A$ and $D_{A \otimes V}$ that
    \begin{align*}
        &[D_{A \otimes V}((\partial^A_1 \otimes \id)(e \otimes v)) - e \otimes v]  \\
        &\quad= [D_{A \otimes V}(\partial^A_1(e) \otimes v) - e \otimes v] \\
        &\quad= [D_A(\partial^A_1(e)) \otimes v - e \otimes v] \\
        &\quad= [D_A(\partial^A_1(e)) - e] \otimes v \\
        &\quad= [0].
    \end{align*}

    To show the maximality of $r$, suppose there is an $r' > r$ such that
    \[
        [D_{A \otimes V}((\partial^A_1 \otimes \id)(e \otimes v)) - e \otimes v] = [0]
    \]
    for all $e \otimes v \in A_1 \otimes V$ with $|e \otimes v| < r'\, d_A$.
    Repeating the preceding computation then shows this contradicts the assumption that $D_A$ has decoding radius $r$.
\end{proof}

In some applications we consider in \Cref{sec:Applications}, we also need the following result:

\begin{prop}
\label{prop:decoding-via-classical-code}
    Let $Q_\bullet$ be the CSS code
    \def\diagcolsep{6.5em}
    \def\diagrowsep{2.5em}
    \def\labellift{0.2em}
    \[
        Q_\bullet \colon
        \begin{tikzcd}[ampersand replacement=\&, column sep=\diagcolsep, row sep=\diagrowsep]
            Q_2
                \arrow[r, "{\partial^Q_2 = \begin{pmatrix} 0 \\ \partial_2 \end{pmatrix}}"{yshift=\labellift}]
            \& Q^1_1 \oplus Q^2_1
                \arrow[r, "{\partial^Q_1 = \begin{pmatrix} \partial_1 & 0 \end{pmatrix}}"{yshift=\labellift}]
            \& Q_0 \mathrlap{,}
    \end{tikzcd}
    \]
    where $\partial_2$ is surjective.
    Let $D_C \colon \im \partial_1 \to Q^1_1$ be a decoding function with decoding radius $r$ for the classical code $C_\bullet \colon Q^1_1 \xrightarrow{\partial_1} Q_0$ and define the function $D_Q \colon \im \partial^Q_1 \to Q^1_1 \oplus Q^2_1$ by $D_Q(s) \coloneqq (D_C(s),0)$.
    Then $D_Q$ is a decoding function for $Q_\bullet$ with decoding radius $r$.
\end{prop}

\begin{proof}
    Note that
    \[
        H_1(Q_\bullet) = \frac{\ker \partial^Q_1}{\im \partial^Q_2} = \frac{\ker \partial_1 \oplus Q^2_1}{0 \oplus \im \partial_2} = \ker \partial_1
    \]
    by the assumption that $\partial_2$ is surjective.
    Let $(e_1, e_2) \in Q^1_1 \oplus Q^2_1$ be such that $|(e_1, e_2)| = |e_1| + |e_2| < r\, d_Q$, where $d_Q$ is the distance of $Q_\bullet$.
    By the preceding observation, $d_Q \leq d_C$, where $d_C$ is the distance of the classical code $C_\bullet$.
    Then since $|e_1| \leq |e_1| + |e_2| < r\, d_Q \leq r\, d_C$ and $(0,e_2) \in \im \partial^Q_2$,
    \begin{align*}
        &[D_Q(\partial^Q_1(e_1, e_2)) - (e_1, e_2)] \\
        &\quad= [D_Q(\partial_1(e_1)) - (e_1, e_2)] \\
        &\quad= [(D_C(\partial_1(e_1)),0) - (e_1, e_2)] \\
        &\quad= [(D_C(\partial_1(e_1)) - e_1,0) - (0,e_2)] \\
        &\quad= [0].
    \end{align*}
    To show the maximality of $r$, let $(e_1, e_2) \in Q^1_1 \oplus Q^2_1$ be such that $|(e_1, e_2)| < r'\, d_Q$ for $r < r'$ and suppose for contradiction that $[D_Q(\partial^Q_1(e_1, e_2)) - (e_1, e_2)] = [0]$.
    Repeating the above argument then shows this contradicts the assumption that $D_C$ has decoding radius $r$.
\end{proof}

\section{Threshold Transfer for Homotopy Decoders}
\label{sec:ThresholdThm}

In this section, we characterize when a non-zero error threshold for one code transfers to a second code related to it by a homotopy equivalence.
It is important to note that an error threshold is a property of a code family, decoder, and noise model.
Intuitively, for physical error rates below the threshold, the logical error rate can be made arbitrarily small by choosing a sufficiently large code from the family~\cite{gottesmanbook}.

For an $\bbF_2$-vector space $V$ with canonical basis $\calV$, there is a map between the vectors of $V$ and the power set $\calP(\calV)$ of the canonical basis, i.e., the set of all subsets of the basis:
\begin{align*}
    \sigma_V \colon V &\longrightarrow \calP(\calV) \\
    v &\longmapsto \supp(v) = \{ u \in \calV \mid u^T v = 1 \}.
\end{align*}
The map $\sigma_V$ is a bijection with inverse
\begin{align*}
    \sigma_V^{-1} \colon \calP(\calV) &\longrightarrow V \\
    \{v_i\}_i &\longmapsto \sum_i v_i.
\end{align*}
An $\bbF_2$-linear map $f \colon V \to W$ induces a map between the power sets $\tilde{f} \colon \calP(\calV) \to \calP(\calW)$ via $\tilde{f} = \sigma_W \circ f \circ \sigma_V^{-1}$.
For a CSS code $Q_\bullet$, $\calP(Q_1)$ denotes the power set of the canonical basis of $Q_1$.
An error $e$ is an element of the vector space $Q_1$, but it can also be interpreted as a subset of the canonical basis via $\sigma_{Q_1}$.
By slight misuse of notation, we write $e \subseteq Q_1$ instead of $\sigma_{Q_1}(e) \subseteq \sigma_{Q_1}(Q_1)$ to indicate that $e$ is regarded as a subset via $\sigma_{Q_1}$.
Likewise, $u \in e$ refers to $e$ as a subset of the canonical basis and $u$ as an element of this subset, i.e., $u \in \sigma_{Q_1}(e)$.

For a chain complex of $\mathbb{F}_2$-vector spaces $A_\bullet$, we fix the following notation throughout this section.
The integers $n_A \coloneqq \dim A_1$ and $m_A \coloneqq \dim A_0$ denote the dimensions of the first two chain spaces.
The integers $w^A_\mathrm{r} \coloneqq \rw(\partial^A_1)$ and $w^A_\mathrm{c} \coloneqq \cw(\partial^A_1)$ denote the row and the column weight, respectively.
An upper bound on the degree of the adjacency graph is given by
\begin{equation*}
    \Delta_A \coloneqq (w^A_\mathrm{r} - 1)\, w^A_\mathrm{c}.
\end{equation*}
The adjacency graph of the boundary map $\partial^A_1$ consists of $n_A$ nodes, in which two nodes are adjacent if and only if they appear in a common row of $\partial^A_1$.
If it is clear from the context, we just write $n$, $m$, and $\Delta$.

\subsection{Fault Complex Threshold Theorem}
\label{subsec:gottesman}

The results of this section build on Gottesman's threshold proof for qLDPC code families under local stochastic noise with minimum-weight decoding~\cite{gottesman2013fault}.
Before restating Gottesman's first theorem in our setting, we need the definitions of a local stochastic noise model and of a robust decoder.
\begin{dfn}[Local Stochastic Noise Model]
\label{dfn:ls-noise}
    For a CSS code $Q_\bullet$ and an error probability $p \in [0,1]$, a \textit{$p$-local stochastic noise model} on $Q_\bullet$ is a probability space $(\Omega, \calF, \bbP)$ with the set of possible errors $\Omega = \calP(Q_1)$, the set of events $\calF \coloneqq \calP(\Omega)$, and a probability measure $\bbP \colon \calF \to [0,1]$ such that the probability that an error contains a fixed error $e \in \Omega$ decays exponentially in the weight of $e$:
    \begin{equation*}
        \bbP[e \subseteq e'] \coloneqq \bbP\left(\{ e' \in \Omega \mid e \subseteq e' \}\right) \leq p^{|e|}.
    \end{equation*}
\end{dfn}
Throughout this section, we assume that any decoder always outputs a recovery operator with the same syndrome as the error that occurred.
A decoder $D \colon \im \partial_1^Q \to Q_1$ fails for a given error $e$ if the residual error $e + \hat e$ is not a stabilizer, where $\hat{e} \coloneqq (D \circ \partial_1^Q)(e)$ is the recovery operator.
Equivalently, $e + \hat{e} \notin \im \partial_2^Q$, i.e., $e + \hat e$ is a non-trivial logical operator.
Thus, the set of all errors that cause a logical error is
\begin{equation*}
    \mathrm{Fail}(D) \coloneqq \{ e \in \calP(Q_1) \mid e + D(\partial_1^Q(e)) \notin \im \partial_2^Q \}.
\end{equation*}
\begin{dfn}[Robust Decoder]
\label{dfn:robust-decoder}
    For a CSS code $Q_\bullet$ and a noise model $(\Omega, \calF, \bbP)$, a decoder $D \colon \im \partial_1^Q \to Q_1$ is called \textit{$(p,\varepsilon)$-robust} for some probability $p$ and some small positive number $\varepsilon$ if and only if the probability of an error that causes a logical error is bounded by $\varepsilon$:
    \begin{equation*}
        \bbP[\mathrm{Fail}(D)] \leq \varepsilon.
    \end{equation*}
\end{dfn}
Among other results, Gottesman proves a theorem that amounts to a threshold proof for a qLDPC code $Q_\bullet$ affected by $p$-local stochastic noise with perfect stabilizer measurements and a (not necessarily efficient) minimum-weight decoder.
For the analysis the syndrome adjacency graph is used, which is a spacetime graph consisting of vertices that represent data and measurement qubits, and whose connections are dictated by the check matrix of the code~\cite{gottesman2013fault}.
\begin{thm}[Gottesman~{\cite[Theorem~3]{gottesman2013fault}}]
\label{thm:gottesman}
    Let $Q_\bullet$ be an \nkd{n}{k}{d} CSS code.
    Assume that the row and column weights of its parity-check matrix are bounded, $\rw(\partial_1^Q) \leq w^Q_\mathrm{r}$ and $\cw(\partial_1^Q) \leq w^Q_\mathrm{c}$, for some integers $w^Q_\mathrm{r} \geq 2$ and $w^Q_\mathrm{c} \geq 1$, and let $\Delta \coloneqq (w^Q_\mathrm{r}-1)\,w^Q_\mathrm{c}$ be the resulting bound on the degree of the syndrome adjacency graph.
    Let $D$ be a minimum-weight decoding function on $Q_\bullet$.
    Let $(\calP(Q_1), \calP(\calP(Q_1)), \bbP)$ be a $p$-local stochastic noise model on $Q_\bullet$.
    If $\lambda \coloneqq 2\mathrm{e}\Delta\, p^{1/2} < 1$, then $D$ is $(p,\varepsilon)$-robust with
    \begin{equation*}
        \varepsilon \coloneqq \frac{n}{\mathrm{e}\Delta} \sum_{j \geq d} \lambda^j = \frac{n}{\mathrm{e}\Delta} \frac{\lambda^d}{1 - \lambda}.
    \end{equation*}
\end{thm}
To see how this implies the existence of a threshold, consider the following corollary.
\begin{cor}
\label{cor:threshold_gottesman}
    Let $\{Q^{(i)}_\bullet\}_i$ be a family of \nkd{n_i}{k_i}{d_i} CSS codes.
    Assume that the row and column weights of their parity-check matrices are bounded independently of $i$, $\rw(\partial_1^{Q^{(i)}}) \leq w^Q_\mathrm{r}$ and $\cw(\partial_1^{Q^{(i)}}) \leq w^Q_\mathrm{c}$, and that their distances grow faster than logarithmically in the number of qubits, i.e., $d_i / \log n_i \to \infty$ as $i \to \infty$ (e.g., $d_i \propto \sqrt{n_i}$).
    Let $D^{(i)}$ be minimum-weight decoding functions on $Q^{(i)}_\bullet$.
    Let $(\calP(Q^{(i)}_1), \calP(\calP(Q^{(i)}_1)), \bbP^{(i)})$ be $p$-local stochastic noise models on $Q^{(i)}_\bullet$.
    If $p < p_\mathrm{t} \coloneqq (2\mathrm{e}\Delta)^{-2}$, then $\bbP^{(i)}[\mathrm{Fail}(D^{(i)})] \to 0$ as $i \to \infty$, i.e., $p_\mathrm{t}$ is a threshold.
\end{cor}
\begin{proof}
    Since the row and column weights of the parity-check matrix are bounded, the degree $\Delta$ of the adjacency graph is also bounded.
    If $p < p_{\mathrm{t}}$, or equivalently if $\lambda \coloneqq 2\mathrm{e}\Delta p^{1/2} < 1$, then
    \begin{equation*}
        \varepsilon_i \coloneqq \frac{1}{\mathrm{e}\Delta(1-\lambda)} \exp\left( \log n_i - d_i \log(1/\lambda) \right) \longrightarrow 0 \quad (i \to \infty),
    \end{equation*}
    By \Cref{thm:gottesman}, $D^{(i)}$ is $(p,\varepsilon_i)$-robust, and, by definition of a $(p,\varepsilon_i)$-robust decoder, the probability of an error that causes a logical error converges to zero as the code size grows:
    \begin{equation*}
        \bbP^{(i)}[\mathrm{Fail}(D^{(i)})] \leq \varepsilon_i \longrightarrow 0 \quad (i \to \infty).
    \end{equation*}
\end{proof}
We note that since $\varepsilon$ is decreasing in $d$, the statement also holds when $d$ is a lower bound on the distance.

\Cref{thm:gottesman,cor:threshold_gottesman} directly apply to fault complexes.
Only the condition that the distance of the fault complex grows faster than logarithmically in the number of faults needs to be verified.
The following corollary gives two sufficient conditions.
\begin{cor}
    \label{cor:threshold_faultcomplex}
    Let $\{Q^{(i)}_\bullet\}_i$ be a family of \nkd{n^Q_i}{k^Q_i}{d^Q_i} CSS codes, let $\{C^{(i)}_\bullet\}_i$ be a family of $[n^C_i, k^C_i, d^C_i]$ classical codes, and let $\{F^{(i)}_\bullet \coloneqq Q^{(i)}_\bullet \otimes C^{(i)}_\bullet\}_i$ be the family of their fault complexes.
    Assume that the row and column weights of the quantum and classical parity-check matrices are bounded independently of $i$, that these matrices have no zero rows, and that, for some constant $a>0$, one of the following holds:
    \begin{itemize}
        \item The classical parity-check matrices are surjective and the quantum ones are not, the number of qubits is bounded by $n^Q_i \leq (n^C_i)^a$, and the classical distances grow faster than logarithmically in the number of bits, i.e., $d^C_i/ \log n^C_i \to \infty$ as $i \to \infty$.
        \item The classical parity-check matrices are injective but not surjective, the number of bits is bounded by $n^C_i \leq (n^Q_i)^a$, and the quantum distances grow faster than logarithmically in the number of qubits, i.e., $d^Q_i/ \log n^Q_i \to \infty$ as $i \to \infty$.
    \end{itemize}
    Then the distances of the fault complexes grow faster than logarithmically in the number of faults, i.e., $d^F_i/ \log n^F_i \to \infty$ as $i \to \infty$.
    Moreover, let $D^{(i)}_F$ be minimum-weight decoding functions on the primal decoding problem of $F^{(i)}_\bullet$.
    Let $(\calP(F^{(i)}_1), \calP(\calP(F^{(i)}_1)), \bbP^{(i)})$ be $p$-local stochastic noise models on $F^{(i)}_\bullet$.
    If $p < p_\mathrm{t} \coloneqq (2\mathrm{e}\Delta_F)^{-2}$, then $\bbP^{(i)}[\mathrm{Fail}(D^{(i)}_F)] \to 0$ as $i \to \infty$, i.e., $p_\mathrm{t}$ is a threshold.
\end{cor}
\begin{proof}
    By the surjectivity of the classical parity-check matrix and the Künneth formula, the first homology of the fault complex is $H_1(F^{(i)}_\bullet) = H_0(Q^{(i)}_\bullet) \otimes H_1(C^{(i)}_\bullet)$.
    By the non-surjectivity of the quantum parity-check matrix, the distance then is $d^F_i = d^C_i$.
    Since the classical and quantum parity-check matrices have no zero rows, we have the following bounds on the number of quantum and classical syndromes: $m^C_i \leq w^C_\mathrm{c} n^C_i$ and $m^Q_i \leq w^Q_\mathrm{c} n^Q_i \leq w^Q_\mathrm{c} (n^C_i)^a$.
    Thus, the number of faults in the fault complex is bounded by
    \begin{equation*}
        n^F_i = n^Q_i m^C_i + m_i^Q n^C_i \leq (n^C_i)^{a+1} \left( w^Q_\mathrm{c} + w^C_\mathrm{c}\right).
    \end{equation*}
    Then the assumption $d^C_i/ \log n^C_i \to \infty$ as $i \to \infty$ implies
    \begin{equation*}
        \frac{d^F_i}{\log n^F_i} \geq \frac{d^C_i}{(a+1) \log n^C_i + \text{const.}} \to \infty \quad (i \to \infty).
    \end{equation*}
    The second set of assumptions is also sufficient for this distance scaling of the fault complex.
    To see this, swap the roles of $Q_\bullet$ and $C_\bullet$ and the indices of $Q$ and $C$.
    Since the row and the column weights of the classical and quantum parity-check matrices are bounded, the row and column weights of the boundary map $\partial^F_1$ are also bounded, and hence so is the degree of the syndrome adjacency graph:
    \begin{equation*}
        \Delta_F = (w^F_\mathrm{r} -1) w^F_\mathrm{c} =(w^Q_\mathrm{r} + w^C_\mathrm{r} -1)\max\{w^Q_\mathrm{c}, w^C_\mathrm{c}\} < \infty.
    \end{equation*}
    Therefore, \Cref{cor:threshold_gottesman} applies and the statement follows.
\end{proof}

\Cref{cor:threshold_faultcomplex} also covers the phenomenological noise model, i.e., repeated noisy stabilizer measurements.
It is formulated for a single error correction cycle within a longer fault-tolerant computation: all stabilizer measurement rounds are noisy, the code block may carry errors from the previous cycle at a separate error rate, and the theorem additionally guarantees that the residual error passed on to the next cycle is again local stochastic and bounded.
Instead, here we consider an $X$-basis memory experiment: the code is initialized in $\ket{+}^{\otimes n}$, $t$ noisy stabilizer measurement rounds follow, and then each qubit is measured destructively in the $X$ basis.
In this setting, local stochastic phenomenological noise is equivalent to local stochastic noise on the fault complex $Q_\bullet \otimes \mathrm{Rep}^*(t)_\bullet$; see \Cref{sec:noisemodels}.

For $C_\bullet = \mathrm{Rep}^*(t)_\bullet$, the fault complex corresponds to a memory experiment and the distance of the fault complex is at least as large as the distance $d$ of the quantum code~\cite{zeng2019higherdimensional,hillmann2025singleshot}.
In contrast to Theorem 4 of Ref.~\cite{gottesman2013fault}, the destructive measurement closes the time boundary of the fault complex.
Therefore, a failing cluster of size $j$, i.e., a connected set of $j$ faults and corrections that contains a logical error, always contains at least $j/2$ errors rather than $j/4$, the exponent is $p^{1/2}$ instead of $p^{1/4}$, the threshold is $(2\mathrm{e}\Delta_F)^{-2}$ instead of $(2\mathrm{e}\Delta_F)^{-4}$, and neither a separate initial error rate nor a residual-error analysis is needed.
For $w^{Q}_\mathrm{c} \geq 2$, the degree bound $\Delta_F = (w^{Q}_\mathrm{r}+1)\,w^{Q}_\mathrm{c}$ coincides with the degree $\Delta' = (w^{Q}_\mathrm{r}-1)\,w^{Q}_\mathrm{c} + 2w^{Q}_\mathrm{c}$ of the syndrome adjacency graph.

\subsection{Thresholds Under Homotopy Equivalences}
\label{subsec:thresholdtransfer}

The setting of \Cref{thm:weakerdecoding} is a chain map $f_\bullet \colon B_\bullet \to A_\bullet$ between CSS codes $A_\bullet$ and $B_\bullet$, where the qubits are encoded in degree $1$.
For simplicity, we assume a $p_B$-local stochastic noise model on $B_\bullet$.
The code $A_\bullet$ does not correspond to a physical system; it is an auxiliary construction that only exists during decoding.
Therefore, the noise model on $A_\bullet$ is induced by $B_\bullet$ via $f_\bullet$.
The appropriate mathematical construction is the push-forward noise model, which is motivated by the definition of the push-forward probability measure.
\begin{dfn}[Push-Forward Noise Model]
\label{dfn:pushforward}
    For a chain map $f_\bullet \colon B_\bullet \to A_\bullet$ between two CSS codes $A_\bullet$ and $B_\bullet$ and a noise model $(\calP(B_1), \calP(\calP(B_1)), \bbP)$ on $B_\bullet$, the \textit{push-forward noise model} on $A_\bullet$ is the noise model $(\calP(A_1), \calP(\calP(A_1)), f_*\bbP)$ with the push-forward measure
    \begin{align*}
        f_*\bbP \colon \calP(\calP(A_1)) &\longrightarrow [0,1] \\
        \{e_i\}_i &\longmapsto \bbP\left(\tilde{f}_1^{-1}(\{e_i\}_i)\right).
    \end{align*}
\end{dfn}
The push-forward measure assigns to every set of error patterns in $A_\bullet$ the probability of its preimage.
This definition raises the natural question of whether a local stochastic noise model on $B_\bullet$ translates into a local stochastic noise model on $A_\bullet$.
The following proposition answers this question.
\begin{prop}[Noise Model Mapping]
\label{prop:noise-model-mapping}
    Let $f_\bullet \colon B_\bullet \to A_\bullet$ be a chain map between two CSS codes $A_\bullet$ and $B_\bullet$ with bounded column and row weights, $\cw(f_1) \leq w_\mathrm{c}$ and $\rw(f_1) \leq w_\mathrm{r}$.
    If $(\calP(B_1), \calP(\calP(B_1)), \bbP)$ is a $p_B$-local stochastic noise model on $B_\bullet$, then $(\calP(A_1), \calP(\calP(A_1)), f_*\bbP)$ is a $p_A$-local stochastic noise model on $A_\bullet$ with
    \begin{equation*}
        p_A \coloneqq \min\left\{ 1, w_\mathrm{r}\, p_B^{1/w_\mathrm{c}} \right\}.
    \end{equation*}
\end{prop}
\begin{proof}
    Let $\{b_i\}_i$ denote the canonical basis of $B_1$ and $\{a_j\}_j$ the canonical basis of $A_1$.
    By \Cref{dfn:ls-noise}, it has to be shown that
    \begin{align*}
        & \quad \bbP[e_B \subseteq e_B'] \leq p_B^{|e_B|} \quad \forall e_B \in \calP(B_1) \\
        \implies & \quad f_*\bbP[e_A \subseteq e_A'] \leq p_A^{|e_A|} \quad \forall e_A \in \calP(A_1).
    \end{align*}
    The proof is structured into four claims.
    \begin{enumerate}
        \item \textit{Claim:} $\tilde{f}_1(e_B) \subseteq \bigcup_{b_i \in e_B} \supp(f_1(b_i))$.

        \textit{Proof:} It holds that
        \begin{align*}
            & \quad a \in \tilde{f}_1(e_B) \\
            \iff & \quad a^T f_1\Big( \sum_{b_i \in e_B} b_i \Big) = \sum_{b_i \in e_B} a^T f_1(b_i) = 1 \\
            \implies & \quad \exists\, b \in e_B : a^T f_1(b) = 1, \text{ i.e., } a \in \supp(f_1(b)) \\
            \iff & \quad a \in \bigcup_{b_i \in e_B} \supp(f_1(b_i)).
        \end{align*}
    \end{enumerate}
    For $e_A\in\mathcal P(A_1)$, define the following set of maps:
    \begin{equation*}
        \Phi(e_A) \coloneqq \left\{ \varphi \colon e_A \to \{ b_i \}_i \;\middle|\; a^T f_1(\varphi(a)) = 1 \ \forall a \in e_A \right\}.
    \end{equation*}
    Note that $\Phi(e_A)$ may be empty, namely if some $a\in e_A$ satisfies $f_1^T(a)=0$.
    In that case, no $e_B$ satisfies $e_A\subseteq\tilde f_1(e_B)$ by the first claim.
    \begin{enumerate}
        \setcounter{enumi}{1}
        \item \textit{Claim:} $\{ e_B \in \calP(B_1) \mid e_A \subseteq \tilde{f}_1(e_B) \} \subseteq \bigcup_{\varphi \in \Phi(e_A)} \{ e_B \in \calP(B_1) \mid \varphi(e_A) \subseteq e_B \}$.

        \textit{Proof:} Let $e_A$ be an error in $A_1$ and $e_B$ an error in $B_1$ such that $e_A \subseteq \tilde{f}_1(e_B)$.
        Then the first claim implies: $a \in \tilde{f}_1(e_B) \ \forall a \in e_A \implies \forall a \in e_A \ \exists\, b_a \in e_B : a \in \supp(f_1(b_a))$.
        We therefore construct the map
        \begin{align*}
            \varphi \colon e_A &\longrightarrow \{ b_i \}_i \\
            a &\longmapsto b_a.
        \end{align*}
        By construction, $\varphi$ is an element of $\Phi(e_A)$ and $\varphi(e_A) \subseteq e_B$.
        Hence, $e_B$ is an element of the right-hand side:
        \begin{equation*}
            e_B \in \bigcup_{\varphi \in \Phi(e_A)} \{ e_B' \in \calP(B_1) \mid \varphi(e_A) \subseteq e_B' \}.
        \end{equation*}

        \item \textit{Claim:} $|\Phi(e_A)| \leq w_\mathrm{r}^{|e_A|}$.

        \textit{Proof:} A map $\varphi \in \Phi(e_A)$ assigns to each $a \in e_A$ some $b_i$ with $a^T f_1(b_i) = 1$, i.e., a non-zero entry in the row of $f_1$ indexed by $a$.
        Since $\rw(f_1) \leq w_\mathrm{r}$, there are at most $w_\mathrm{r}$ choices for each $a \in e_A$, and hence at most $w_\mathrm{r}^{|e_A|}$ maps $\varphi$.

        \item \textit{Claim:} $|\varphi(e_A)| \geq |e_A| / w_\mathrm{c}$ for all $\varphi \in \Phi(e_A)$.

        \textit{Proof:} For any matrix, the number of non-zero entries is bounded by the number of non-zero rows multiplied by the row weight of the matrix.
        Every $\varphi$ in $\Phi(e_A)$ can be represented by an $\bbF_2$-matrix, and it holds that
        \begin{align*}
            \#\{\text{non-zero entries in } \varphi\} &= |e_A|, \\
            \#\{\text{non-zero rows in } \varphi\} &= |\varphi(e_A)|, \\
            \text{row weight of } \varphi \leq \cw(f_1) &\leq w_\mathrm{c}.
        \end{align*}
        Hence, $|e_A| \leq |\varphi(e_A)| \cdot w_\mathrm{c}$ and the claim follows.
    \end{enumerate}
    Finally, we prove the statement.
    Let $e_A$ be an error in $A_1$.
    Then
    \begin{align*}
        &f_*\bbP[e_A \subseteq e_A']
        = \bbP\left[ \tilde{f}_1^{-1}\left( \{ e_A' \in \calP(A_1) \mid e_A \subseteq e_A' \} \right) \right] \\
        &\quad= \bbP\left[ \{ e_B \in \calP(B_1) \mid e_A \subseteq \tilde{f}_1(e_B) \} \right] \\
        &\quad\overset{(2)}{\leq} \bbP\left[ \bigcup_{\varphi \in \Phi(e_A)} \{ e_B \in \calP(B_1) \mid \varphi(e_A) \subseteq e_B \} \right] \\
        &\quad\leq \sum_{\varphi \in \Phi(e_A)} \bbP\left[ \varphi(e_A) \subseteq e_B \right] \\
        &\quad\leq \sum_{\varphi \in \Phi(e_A)} p_B^{|\varphi(e_A)|} \\
        &\quad\overset{(3),(4)}{\leq} w_\mathrm{r}^{|e_A|}\, p_B^{|e_A|/w_\mathrm{c}} = \left( w_\mathrm{r}\, p_B^{1/w_\mathrm{c}} \right)^{|e_A|},
    \end{align*}
    where we used the union bound in the fourth line, local stochasticity of $\bbP$ in the fifth line, and $p_B \leq 1$ in the last line.
    Since any probability is bounded by $1$, it follows that
    \begin{equation*}
        f_*\bbP[e_A \subseteq e_A'] \leq \min\left\{ 1, \left( w_\mathrm{r}\, p_B^{1/w_\mathrm{c}} \right)^{|e_A|} \right\} = p_A^{|e_A|}. \qedhere
    \end{equation*}
\end{proof}

\Cref{prop:noise-model-mapping} maps the noise model from code $B_\bullet$ to code $A_\bullet$ and proves in which sense local stochasticity is preserved.
It remains to understand which properties of the decoder are preserved under the mapping.
\Cref{thm:weakerdecoding} translates a decoder from code $A_\bullet$ to code $B_\bullet$, but it only bounds the error weight up to which successful decoding is guaranteed.
The following proposition proves that the mapping preserves the failure probability upper bound of a decoder.
\begin{prop}[Robust Decoder Mapping]
\label{prop:robust-decoder-mapping}
    Let $A_\bullet$ and $B_\bullet$ be CSS codes.
    Let $f_\bullet \colon B_\bullet \to A_\bullet$ and $g_\bullet \colon A_\bullet \to B_\bullet$ be chain maps that, together with maps $h_0 \colon B_0 \to B_1$ and $h_1 \colon B_1 \to B_2$, satisfy the hypotheses of \Cref{thm:weakerdecoding}.
    Assume that the column and row weights of $f_1$ are bounded, $\cw(f_1) \leq w_\mathrm{c}$ and $\rw(f_1) \leq w_\mathrm{r}$.
    Let $D_A$ be a decoder on $A_\bullet$, and let $D_B \coloneqq g_1 \circ D_A \circ f_0 - h_0$ be the induced homotopy decoder on $B_\bullet$.
    Let $(\calP(B_1), \calP(\calP(B_1)), \bbP)$ be a $p_B$-local stochastic noise model on $B_\bullet$, and let $(\calP(A_1), \calP(\calP(A_1)), f_*\bbP)$ be the induced $p_A$-local stochastic noise model on $A_\bullet$ with $p_A \coloneqq \min\{1, w_\mathrm{r}\, p_B^{1/w_\mathrm{c}}\}$.
    If $D_A$ is $(p_A,\varepsilon)$-robust, then $D_B$ is $(p_B,\varepsilon)$-robust.
\end{prop}
\begin{proof}
    It has to be shown that
    \begin{equation*}
        \bbP[\mathrm{Fail}(D_B)] \leq f_*\bbP[\mathrm{Fail}(D_A)] = \bbP\left[ \tilde{f}_1^{-1}(\mathrm{Fail}(D_A)) \right] \leq \varepsilon.
    \end{equation*}
    By definition of the preimage and by monotonicity of the probability measure, it suffices to show that $\tilde{f}_1(\mathrm{Fail}(D_B)) \subseteq \mathrm{Fail}(D_A)$:
    \begin{align*}
        & \quad \bbP[\mathrm{Fail}(D_B)] \leq \bbP\left[ \tilde{f}_1^{-1}(\mathrm{Fail}(D_A)) \right] \\
        \impliedby & \quad \mathrm{Fail}(D_B) \subseteq \tilde{f}_1^{-1}(\mathrm{Fail}(D_A)) \\
        \iff & \quad \tilde{f}_1(\mathrm{Fail}(D_B)) \subseteq \mathrm{Fail}(D_A).
    \end{align*}
    Let $e_B$ be an error in $B_1$.
    The proof of \Cref{thm:decoder_by_quasiisomorphism} shows that if $D_A$ succeeds, $f_1(e_B) + (D_A \circ \partial_1^A)(f_1(e_B)) \in \im \partial_2^A$, then $D_B$ also succeeds, $e_B + (D_B \circ \partial_1^B)(e_B) \in \im \partial_2^B$.
    By contraposition, if $e_B$ causes a logical error, $e_B \in \mathrm{Fail}(D_B)$, then so does $f_1(e_B)$, i.e., $f_1(e_B) \in \mathrm{Fail}(D_A)$.
    Thus, $\tilde{f}_1(\mathrm{Fail}(D_B)) \subseteq \mathrm{Fail}(D_A)$.
\end{proof}
Propositions~\ref{prop:noise-model-mapping}~and~\ref{prop:robust-decoder-mapping} together with \Cref{thm:gottesman} yield the threshold transfer theorems of this section.
\begin{thm}[Threshold Transfer]
\label{thm:threshold-transfer-cc}
    Let $\{A^{(i)}_\bullet\}_i$ be a family of \nkd{n_i}{k_i}{d_i} CSS codes, and let $\{B^{(i)}_\bullet\}_i$ be a family of CSS codes.
    Assume that the row and column weights of the parity-check matrices of $A^{(i)}_\bullet$ are bounded independently of $i$, $\rw(\partial_1^{A^{(i)}}) \leq w^A_\mathrm{r}$ and $\cw(\partial_1^{A^{(i)}}) \leq w^A_\mathrm{c}$, and that their distances grow faster than logarithmically in the number of qubits, i.e., $d_i / \log n_i \to \infty$ as $i \to \infty$ (e.g., $d_i \propto \sqrt{n_i}$).
    Let $f^{(i)}_\bullet \colon B^{(i)}_\bullet \to A^{(i)}_\bullet$ and $g^{(i)}_\bullet \colon A^{(i)}_\bullet \to B^{(i)}_\bullet$ be chain maps that, together with maps $h^{(i)}_0$ and $h^{(i)}_1$, satisfy the hypotheses of \Cref{thm:weakerdecoding}.
    Assume that the column and row weights of $f^{(i)}_1$ and $f^{(i)}_0$ are bounded independently of $i$, $\cw(f^{(i)}_1), \cw(f^{(i)}_0) \leq w^f_\mathrm{c}$ and $\rw(f^{(i)}_1), \rw(f^{(i)}_0) \leq w^f_\mathrm{r}$.
    Let $D^{(i)}_A$ be minimum-weight decoding functions on $A^{(i)}_\bullet$, and let $D^{(i)}_B$ be the induced homotopy decoders on $B^{(i)}_\bullet$.
    Let $(\calP(B^{(i)}_1), \calP(\calP(B^{(i)}_1)), \bbP^{(i)})$ be $p_B$-local stochastic noise models on $B^{(i)}_\bullet$.
    If $p_B < p_\mathrm{t} \coloneqq \left( (2\mathrm{e}\Delta_A)^2 w^f_\mathrm{r} \right)^{-w^f_\mathrm{c}}$, then $\bbP^{(i)}[\mathrm{Fail}(D^{(i)}_B)] \to 0$ as $i \to \infty$, i.e., $p_\mathrm{t}$ is a threshold.
\end{thm}
\begin{proof}
    Let $p_A \coloneqq \min\{1, w^f_\mathrm{r}\, p_B^{1/w^f_\mathrm{c}}\}$.
    If $p_B < \left( (2\mathrm{e}\Delta_A)^2 w^f_\mathrm{r} \right)^{-w^f_\mathrm{c}}$, then $w^f_\mathrm{r}\, p_B^{1/w^f_\mathrm{c}} < (2\mathrm{e}\Delta_A)^{-2} < 1$.
    Hence, $p_A = w^f_\mathrm{r}\, p_B^{1/w^f_\mathrm{c}}$ and $\lambda \coloneqq 2\mathrm{e}\Delta_{A}\, p_A^{1/2} < 1$.
    Therefore, let
    \begin{equation*}
        \varepsilon_i \coloneqq \frac{n_i}{\mathrm{e}\Delta_{A}} \sum_{j \geq d_i} \lambda^j = \frac{n_i}{\mathrm{e}\Delta_{A}} \frac{\lambda^{d_i}}{1 - \lambda},
    \end{equation*}
    which converges to $0$ as $i \to \infty$ since $d_i / \log n_i \to \infty$, as in the proof of \Cref{cor:threshold_gottesman}.
    \Cref{prop:noise-model-mapping} implies that $(\calP(A^{(i)}_1), \calP(\calP(A^{(i)}_1)), f^{(i)}_*\bbP^{(i)})$ is a $p_A$-local stochastic noise model.
    By \Cref{thm:gottesman}, $D^{(i)}_A$ is a $(p_A,\varepsilon_i)$-robust decoder, and by \Cref{prop:robust-decoder-mapping}, $D^{(i)}_B$ is a $(p_B,\varepsilon_i)$-robust decoder, i.e., $\bbP^{(i)}[\mathrm{Fail}(D^{(i)}_B)] \leq \varepsilon_i$.
    Since $\varepsilon_i \to 0$, the claim follows.
\end{proof}
\begin{cor}[Threshold Transfer for Fault Complexes]
    \label{cor:threshold_transfer_fault_complex}
    Let $\{A^{(i)}_\bullet\}_i$ be a family of \nkd{n^A_i}{k^A_i}{d^A_i} CSS codes, let $\{B^{(i)}_\bullet\}_i$ be a family of CSS codes, let $\{C^{(i)}_\bullet\}_i$ be a family of $[n^C_i, k^C_i, d^C_i]$ classical codes, and let $\{F^{(i)}_\bullet \coloneqq A^{(i)}_\bullet \otimes C^{(i)}_\bullet\}_i$ and $\{G^{(i)}_\bullet \coloneqq B^{(i)}_\bullet \otimes C^{(i)}_\bullet\}_i$ be the families of their fault complexes.
    Assume that $A^{(i)}_\bullet$ and $C^{(i)}_\bullet$ satisfy the assumptions of \Cref{cor:threshold_faultcomplex} on $Q^{(i)}_\bullet$ and $C^{(i)}_\bullet$.
    Let $f^{(i)}_\bullet \colon B^{(i)}_\bullet \to A^{(i)}_\bullet$ and $g^{(i)}_\bullet \colon A^{(i)}_\bullet \to B^{(i)}_\bullet$ be chain maps that, together with maps $h^{(i)}_0$ and $h^{(i)}_1$, satisfy the hypotheses of \Cref{thm:weakerdecoding}.
    Assume that the column and row weights of $f^{(i)}_1$ and $f^{(i)}_0$ are bounded independently of $i$, $\cw(f^{(i)}_1), \cw(f^{(i)}_0) \leq w^f_\mathrm{c}$ and $\rw(f^{(i)}_1), \rw(f^{(i)}_0) \leq w^f_\mathrm{r}$.
    Let $D^{(i)}_F$ be minimum-weight decoding functions on the primal decoding problem of $F^{(i)}_\bullet$, and let $D^{(i)}_G$ be the induced homotopy decoders on $G^{(i)}_\bullet$.
    Let $(\calP(G^{(i)}_1), \calP(\calP(G^{(i)}_1)), \bbP^{(i)})$ be $p_G$-local stochastic noise models on $G^{(i)}_\bullet$.
    If $p_G < p_\mathrm{t} \coloneqq \left( (2\mathrm{e}\Delta_F)^2 w^f_\mathrm{r} \right)^{-w^f_\mathrm{c}}$, then $\bbP^{(i)}[\mathrm{Fail}(D^{(i)}_G)] \to 0$ as $i \to \infty$, i.e., $p_\mathrm{t}$ is a threshold.
\end{cor}
\begin{proof}
    According to \Cref{prop:induced_homotopy_tensor_product}, $f^{(i)}_\bullet \otimes \id^{C^{(i)}}_\bullet$ and $g^{(i)}_\bullet \otimes \id^{C^{(i)}}_\bullet$ form a homotopy equivalence satisfying the hypotheses of \Cref{thm:decoder_by_quasiisomorphism}.
    Their row and column weights are bounded,
    \begin{align*}
        \cw(f^{(i)}_1 \otimes \id^{C^{(i)}}_0 \oplus f^{(i)}_0 \otimes \id^{C^{(i)}}_1) \leq w^f_\mathrm{c} \\
        \rw(f^{(i)}_1 \otimes \id^{C^{(i)}}_0 \oplus f^{(i)}_0 \otimes \id^{C^{(i)}}_1) \leq w^f_\mathrm{r}
    \end{align*}
    and
    \begin{align*}
        \cw(f^{(i)}_0 \otimes \id^{C^{(i)}}_0) \leq w^f_\mathrm{c} \\
        \rw(f^{(i)}_0 \otimes \id^{C^{(i)}}_0 ) \leq w^f_\mathrm{r}.
    \end{align*}
    The scaling assumptions then yield $d^F_i/\log n^F_i \to \infty$ as $i \to \infty$.
    Therefore, the assumptions of \Cref{thm:threshold-transfer-cc} are fulfilled and the statement follows.
\end{proof}

Following the same arguments as after \Cref{cor:threshold_faultcomplex}, for $C_\bullet = \mathrm{Rep}^*(t)_\bullet$, \Cref{cor:threshold_transfer_fault_complex} establishes threshold transfer for CSS codes under phenomenological noise.

\section{Deformation Retracts from the Homological Perturbation Lemma}
\label{sec:HPLdecomps}

In order to apply the theorems we have proved for lifting decoders between homotopy equivalent codes, we will need to construct several such homotopy equivalences for the applications we wish to consider.
One systematic procedure for constructing them when dealing with chain complexes of vector spaces is given by the HPL.

The HPL roughly states that given a deformation retract (see \Cref{dfn:defretract}) between two chain complexes satisfying some additional conditions and a suitable perturbation of the boundary maps of one complex, we can endow the other complex with a perturbed boundary map so that there is again a (generally different) deformation retract between the perturbed chain complexes.
All the decoding applications we discuss fall into this setting.

Before we formally state the HPL, we need a standard result: for every complex of vector spaces, its (co)homology is a deformation retract.

\begin{thm}
\label{thm:retractComplexofVS}
    Let $C_\bullet$ be a complex of vector spaces.
    Then it is homotopy equivalent to $H_\bullet(C_{\bullet})$, a complex with objects $H_i(C_{\bullet})$ and zero boundary maps.
\end{thm}

\begin{proof}
    Since we are working with vector spaces, we have the following split exact sequences for every $i$:
    \begin{equation*}
        \begin{tikzcd}
            0 \arrow[r] & \im \partial_{i+1} \arrow[r] & \ker \partial_i \arrow[r] & H_i \arrow[r] & 0
        \end{tikzcd}
    \end{equation*}
    \begin{equation*}
        \begin{tikzcd}
            0 \arrow[r] & \ker \partial_i \arrow[r] & C_i \arrow[r] & \im \partial_i \arrow[r] & 0 \mathrlap{.}
        \end{tikzcd}
    \end{equation*}
    Upon choosing subspaces $\tilde{H}_i, \tilde{B}_{i-1}, \tilde{B}_i$ of $C_i$ such that $\tilde{H}_i \cong H_i$, $\tilde{B}_i \cong \im \partial_{i+1}$, and $\tilde{B}_{i-1} \cong \im \partial_i$, we can write $C_i \cong \tilde{B}_i \oplus \tilde{H}_i \oplus \tilde{B}_{i-1}$.
    With respect to this decomposition of $C_i$, the boundary map $\partial_i$ acts as $\partial_i(x,y,z) = (z,0,0)$.
    Now define
    \begin{align*}
        \pi_i \colon C_i &\longrightarrow \tilde{H}_i \\
        (x,y,z) &\longmapsto y
    \end{align*}
    and
    \begin{align*}
        \iota_i \colon \tilde{H}_i &\longrightarrow C_i \\
        y &\longmapsto (0,y,0).
    \end{align*}
     These form chain maps since $(\pi_{i-1} \circ \partial_i)(x,y,z) = \pi_{i-1}(z,0,0) = 0$ and $(\partial_i \circ \iota_i)(y) = \partial_i(0,y,0) = 0$.
     Note that $(\pi_i \circ \iota_i)(y) = \pi_i(0,y,0) = y$ but $(\iota_i \circ \pi_i)(x,y,z) = \iota_i(y) = (0,y,0) \neq (x,y,z)$.
     We claim, however, that $\iota_i \circ \pi_i \sim \id^C_i$.
     To show this, we define the maps
     \begin{align*}
        h_i \colon C_i &\longrightarrow C_{i+1} \\
        (x,y,z) &\longmapsto (0,0,-x).
    \end{align*}
    Then
    \[
        (- \id^C_i + \iota_i \circ \pi_i)(x,y,z) = (-x,-y,-z) + (0,y,0) = (-x,0,-z)
    \]
    and
    \[
        (h_{i-1} \circ \partial_i + \partial_{i+1} \circ h_i)(x,y,z) = h_{i-1}(z,0,0) + \partial_{i+1}(0,0,-x) = (-x,0,-z),
    \]
    which shows that the maps $h_i$ form a chain homotopy between $\iota_i \circ \pi_i$ and $\id^C_i$.
\end{proof}

We will use the notation $H_\bullet(C_\bullet)$ to denote the homology complex of a complex $C_\bullet$.

\begin{dfn}[Special Deformation Retract]
    Let $\pi_\bullet \colon C_\bullet \to H_\bullet$ and $\iota_\bullet \colon H_\bullet \to C_\bullet$ be chain maps such that
    \begin{itemize}
		\item $\pi_\bullet \circ \iota_\bullet = \id^H_\bullet$
        \item $\iota_\bullet \circ \pi_\bullet \sim \id^C_\bullet$ with homotopies $h \colon C_\bullet \to C[1]_\bullet$
		\item $h \circ \iota_\bullet = 0$
		\item $\pi[1]_\bullet \circ h = 0$
		\item $h \circ h = 0$
	\end{itemize}
	Then $H_\bullet$ is said to be a \textit{special deformation retract} of $C_\bullet$.
\end{dfn}

It can be verified that the homotopy in the proof of \Cref{thm:retractComplexofVS} satisfies the additional conditions needed for a special deformation retract.
Moreover, given a deformation retract, i.e., a situation where the first two conditions in the definition above are satisfied (\Cref{dfn:defretract}), the homotopy $h$ can always be modified to yield a special deformation retract.

We restate the following from Ref.~\cite{crainic2004perturbationlemmadeformations}:

\begin{thm}[Homological Perturbation Lemma]
\label{thm:HPL}
    Let $H_\bullet$ be a special deformation retract of $C_\bullet$.
    Suppose we perturb the boundary maps $\partial^C_\bullet$ by some maps $\theta \colon C_\bullet \to C[-1]_\bullet$ such that
    \[
        \partial'^C_\bullet \coloneqq \partial^C_\bullet + \theta, \hspace{1em} (\partial'^C_\bullet )^2 = 0
    \]
    and $(\id^C_\bullet - \theta \circ h)$ is invertible, in which case we say $\theta$ is a small perturbation and formally denote its inverse as
    \[
        (\id^C_\bullet - \theta \circ h)^{-1} =  \sum_{n=0}^{\infty} (\theta \circ h)^n.
    \]
    Define
    \[
        \Sigma \coloneqq (\id^C_\bullet - \theta \circ h)^{-1} \circ \theta.
    \]
    Then the following data
    \begin{enumerate}
		\item $\iota'_\bullet \coloneqq \iota_\bullet + h \circ \Sigma \circ \iota_\bullet$
		\item $\pi\p_\bullet \coloneqq \pi_\bullet + \pi_\bullet \circ \Sigma \circ h$
		\item $h\p \coloneqq h + h \circ \Sigma \circ h$
		\item $\partial'^H_\bullet \coloneqq \partial^H_\bullet + \pi_\bullet \circ \Sigma \circ \iota_\bullet$
    \end{enumerate}
    makes $(H_\bullet,\partial'^H_\bullet)$ a special deformation retract of $(C_\bullet, \partial'^C_\bullet)$.
\end{thm}

In all the applications we consider, the infinite series above terminates after finitely many terms, so the series is well-defined and $\theta$ is therefore a small perturbation.
Whenever convenient, we may use the notation $(H_\bullet,\partial'^H_\bullet, \pi'_\bullet, \iota'_\bullet,h')$ to make explicit the data needed for our (special) deformation retract.

Our strategy in the subsequent sections follows that outlined in Ref.~\cite{balasubramanian2026passiveselfcorrectingquantummemory}: given a page $E^0_{p,q}$ of a spectral sequence of vector spaces (see \Cref{sec:doubcomps&SS} for the relevant notation), we apply the HPL to
\[
    (C_\bullet, \partial^C_\bullet) \coloneqq (\mathrm{Tot}(E^0),d^{0,0})
\]
and
\[
    (H_\bullet, \partial^H_\bullet) \coloneqq (\mathrm{Tot}(E^1),0) = (\mathrm{Tot}(H(E^0)),0).
\]

By \Cref{thm:retractComplexofVS}, $\mathrm{Tot}(E^1)$ is a special deformation retract of $C_\bullet$.
We then perturb the boundary map of $\mathrm{Tot}(E^0)$ by
\[
    \theta = \partial^{\mathrm{Tot},0} - d^{0,0}
\]
to get the perturbed complex
\[
    (\mathrm{Tot}(E^0),d^{0,0} + \theta) = (\mathrm{Tot}(E^0),\partial^{\mathrm{Tot},0}).
\]
The HPL gives an explicit procedure to compute a boundary map $\partial'^H_\bullet$ so that $(\mathrm{Tot}(E^1),\partial'^H_\bullet)$ is a special deformation retract of $(\mathrm{Tot}(E^0),\partial^{\mathrm{Tot},0})$.

\subsection{Tensor Product of a Length-2 and a Length-1 Complex}

\label{sec:tens-Len2-with-Len1}

Throughout the section, we let $C_\bullet \colon C_1 \xrightarrow{\partial_1^C} C_0$ be a length-1 chain complex of $\bbF_2$-vector spaces and
\begin{equation*}
    \def\diagcolsep{3.0em}
    \def\diagrowsep{2.5em}
    \def\labellift{0.0em}
    Q_\bullet \colon
    \begin{tikzcd}[column sep=\diagcolsep, row sep=\diagrowsep]
        Q_2 \arrow[r, "\partial_2^Q"{yshift=\labellift}]
        & Q_1 \arrow[r, "\partial_1^Q"{yshift=\labellift}]
        & Q_0
    \end{tikzcd}
\end{equation*}
a length-2 chain complex of $\bbF_2$-vector spaces.
Recall that $H_\bullet(C_\bullet)$ is a complex where the spaces are the homology groups of $C_\bullet$ and the boundary maps are all $0$.

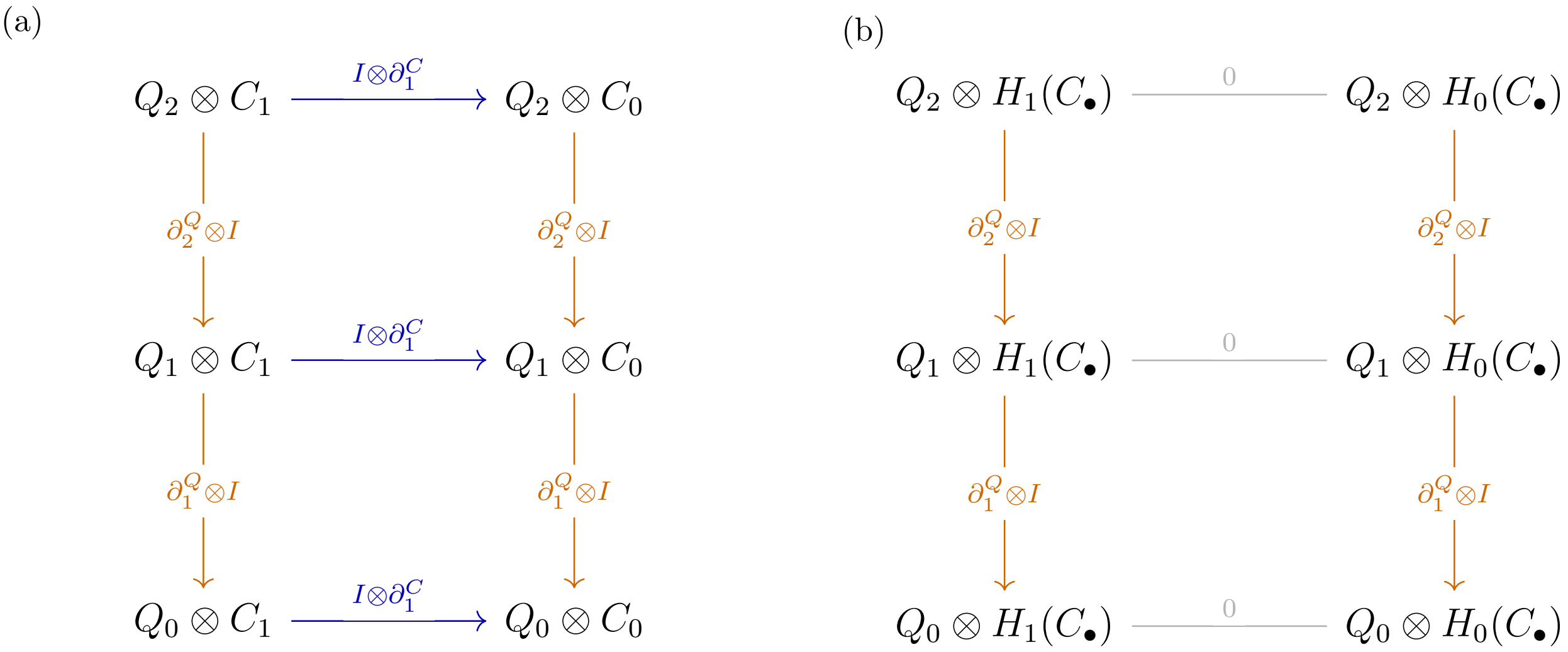
\begin{figure}[!htb]
    \centering
    \captionsetup[subfigure]{position=top, justification=raggedright,
                         singlelinecheck=off,
                         labelsep=none, skip=2pt}
    \begin{subfigure}[b]{0.48\linewidth}
        \caption{}
        \centering
        \def\diagcolsep{5.00em}
        \def\diagrowsep{5.00em}
        \def\labellift{0.00em}
        \begin{tikzcd}[column sep=\diagcolsep, row sep=\diagrowsep]
            Q_2 \otimes C_1
                \arrow[r, cdiff, "\id \otimes \partial^C_1"{yshift=\labellift}]
                \arrow[d, cpertA, "\partial^Q_2 \otimes \id" description]
            &
            Q_2 \otimes C_0
                \arrow[d, cpertA, "\partial^Q_2 \otimes \id" description]
            \\
            Q_1 \otimes C_1
                \arrow[r, cdiff, "\id \otimes \partial^C_1"{yshift=\labellift}]
                \arrow[d, cpertA, "\partial^Q_1 \otimes \id" description]
            &
            Q_1 \otimes C_0
                \arrow[d, cpertA, "\partial^Q_1 \otimes \id" description]
            \\
            Q_0 \otimes C_1
                \arrow[r, cdiff, "\id \otimes \partial^C_1"{yshift=\labellift}]
            &
            Q_0 \otimes C_0
        \end{tikzcd}
    \end{subfigure}
    \hfill
    \begin{subfigure}[b]{0.48\linewidth}
        \caption{}
        \centering
        \def\diagcolsep{5.00em}
        \def\diagrowsep{5.00em}
        \def\labellift{0.00em}
        \begin{tikzcd}[column sep=\diagcolsep, row sep=\diagrowsep]
            Q_2 \otimes H_1(C_\bullet)
                \arrow[r, zeromap, "0"{yshift=\labellift}]
                \arrow[d, cpertA, "\partial^Q_2 \otimes \id" description]
            &
            Q_2 \otimes H_0(C_\bullet)
                \arrow[d, cpertA, "\partial^Q_2 \otimes \id" description]
            \\
            Q_1 \otimes H_1(C_\bullet)
                \arrow[r, zeromap, "0"{yshift=\labellift}]
                \arrow[d, cpertA, "\partial^Q_1 \otimes \id" description]
            &
            Q_1 \otimes H_0(C_\bullet)
                \arrow[d, cpertA, "\partial^Q_1 \otimes \id" description]
            \\
            Q_0 \otimes H_1(C_\bullet)
                \arrow[r, zeromap, "0"{yshift=\labellift}]
            &
            Q_0 \otimes H_0(C_\bullet)
        \end{tikzcd}
    \end{subfigure}
    \caption{Double complex of $Q_\bullet \otimes C_\bullet$ for the HPL.
        (a) Double complex of $Q_\bullet \otimes C_\bullet$, whose total complex is the tensor product chain complex.
        The horizontal boundary maps of $C_\bullet$ (navy) form the unperturbed complex, and the vertical boundary maps of $Q_\bullet$ (orange) form the perturbation.
        (b) Double complex obtained by taking homology with respect to the horizontal boundary maps.}
    \label{fig:HPLQtensCquantpert}
\end{figure}

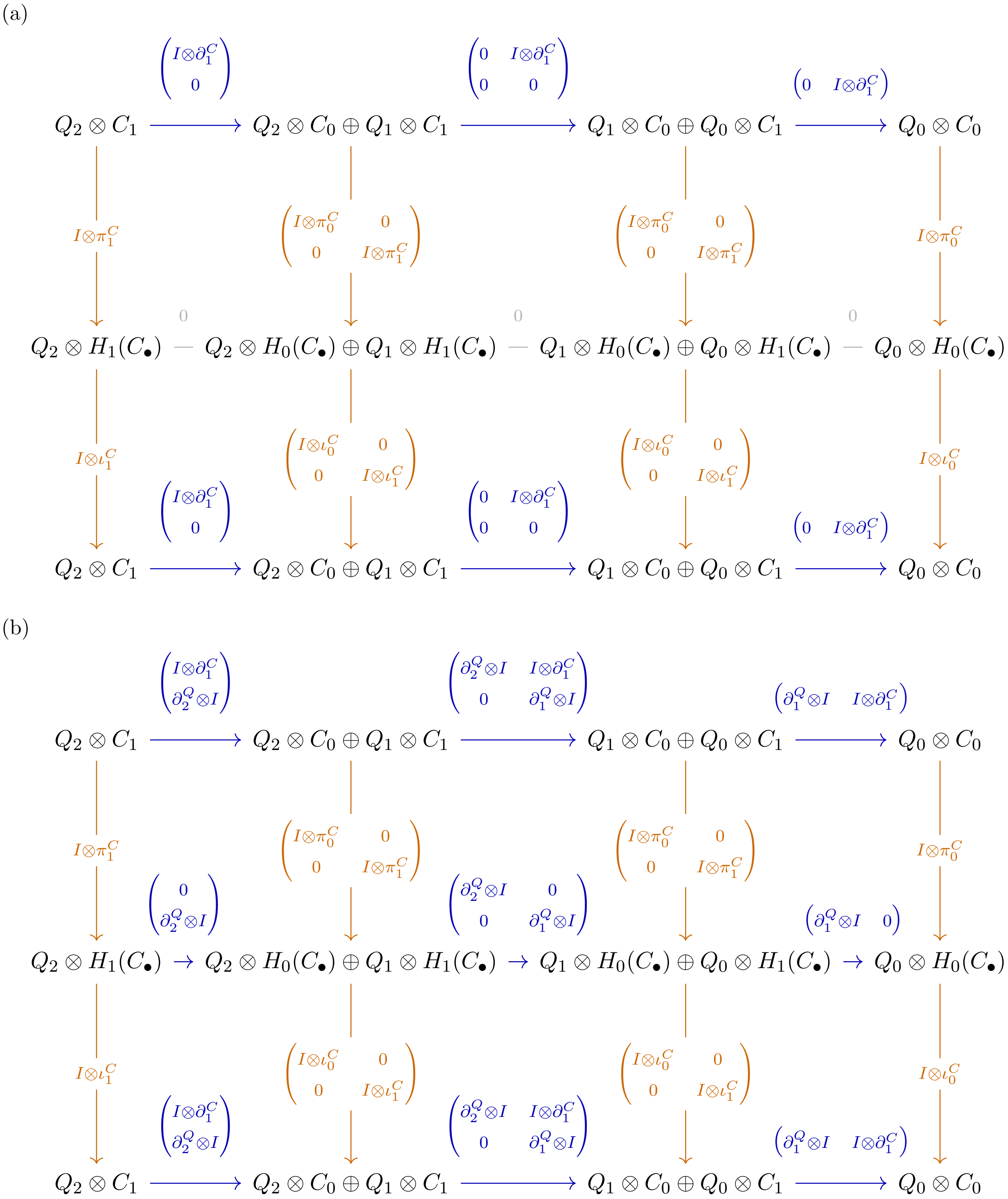
\begin{figure}[!htb]
    \centering
    \captionsetup[subfigure]{position=top, justification=raggedright,
                         singlelinecheck=off,
                         labelsep=none, skip=2pt}
    \begin{subfigure}{\linewidth}
        \caption{}
        \label{fig:Tot-QxC-quantpert-unpert}
        \centering
        \def\diagcolsep{0.8em}
        \def\diagrowsep{7.2em}
        \def\labellift{0.8em}
        \begin{tikzcd}[ampersand replacement=\&, column sep=\diagcolsep, row sep=\diagrowsep, cells={font=\small}]
        		Q_2 \otimes C_1
        			\arrow[d, "\id \otimes \pi^C_{1}"{description}, cpertA]
        			\arrow[r, "{
        				\begin{pmatrix}
        					\id \otimes \partial^{C}_{1} \\
        					0
        				\end{pmatrix}}"{yshift=\labellift}
        			, cdiff]
        		\& Q_2 \otimes C_0 \oplus Q_1 \otimes C_1
        			\arrow[d, "{
        				\begin{pmatrix}
        					\id \otimes \pi^C_{0} & 0 \\
        					0 & \id \otimes \pi^C_{1}
        				\end{pmatrix}}"{description}
        			, cpertA]
        			\arrow[r, "{
        				\begin{pmatrix}
        					0 & \id \otimes \partial^{C}_{1} \\
        					0 & 0
        				\end{pmatrix}}"{yshift=\labellift}
        			, cdiff]
        		\& Q_1 \otimes C_0 \oplus Q_0 \otimes C_1
        			\arrow[d, "{
        				\begin{pmatrix}
        					\id \otimes \pi^C_{0} & 0 \\
        					0 & \id \otimes \pi^C_{1}
        				\end{pmatrix}}"{description}
        			, cpertA]
            		\arrow[r, "{\begin{pmatrix} 0 & \id \otimes \partial^{C}_{1}
                        \end{pmatrix}}"{yshift=\labellift}
                    , cdiff]
        		\& Q_0 \otimes C_0
        			\arrow[d, "{\id \otimes \pi^C_{0}}"{description}, cpertA] \\
        		Q_{2} \otimes H_1(C_\bullet)
        			\arrow[d, "{\id \otimes \iota^C_{1}}"{description}, cpertA]
        			\arrow[r, zeromap, "0"{yshift=\labellift}]
        		\& Q_{2} \otimes H_{0}(C_\bullet) \oplus Q_1 \otimes H_{1}(C_\bullet)
        			\arrow[d, "{
        				\begin{pmatrix}
        					\id \otimes \iota^C_{0} & 0 \\
        					0 & \id \otimes \iota^C_{1}
        				\end{pmatrix}}"{description}
        			, cpertA]
        			\arrow[r, zeromap, "0"{yshift=\labellift}]
        		\& Q_1 \otimes H_0(C_\bullet) \oplus Q_0 \otimes H_{1}(C_\bullet)
        			\arrow[d, "{
        				\begin{pmatrix}
        					\id \otimes \iota^C_{0} & 0 \\
        					0 & \id \otimes \iota^C_{1}
        				\end{pmatrix}}"{description}
        			, cpertA]
        			\arrow[r, zeromap, "0"{yshift=\labellift}]
        		\& Q_0 \otimes H_{0}(C_\bullet)
        			\arrow[d, "{\id \otimes \iota^C_{0}}"{description}, cpertA] \\
        		Q_2 \otimes C_1
        			\arrow[r, "{
        				\begin{pmatrix}
        					\id \otimes \partial^{C}_{1} \\
        					0
        				\end{pmatrix}}"{yshift=\labellift}
        			, cdiff]
        		\& Q_2 \otimes C_0 \oplus Q_{1} \otimes C_{1}
        			\arrow[r, "{
        				\begin{pmatrix}
        					0 & \id \otimes \partial^{C}_{1} \\
        					0 & 0
        				\end{pmatrix}}"{yshift=\labellift}
        			, cdiff]
        		\& Q_1 \otimes C_0 \oplus Q_0 \otimes C_{1}
        			\arrow[r, "{
                        \begin{pmatrix}
                            0 & \id \otimes \partial^{C}_{1}
                        \end{pmatrix}}"{yshift=\labellift}
                    , cdiff]
        		\& Q_0 \otimes C_0
        \end{tikzcd}
    \end{subfigure}

    \vspace{1em}

    \begin{subfigure}{\linewidth}
        \caption{}
        \label{fig:Tot-QxC-quantpert-pert}
        \centering
        \def\diagcolsep{0.8em}
        \def\diagrowsep{7.2em}
        \def\labellift{0.8em}
                    \begin{tikzcd}[ampersand replacement=\&, column sep=\diagcolsep, row sep=\diagrowsep, cells={font=\small}]
        		Q_2 \otimes C_1
        			\arrow[d, "\id \otimes \pi^C_{1}"{description}, cpertA]
        			\arrow[r, "{
        				\begin{pmatrix}
        					\id \otimes \partial^{C}_{1} \\
        					\partial_2^Q \otimes \id
        				\end{pmatrix}}"{yshift=\labellift}
        			, cdiff]
        		\& Q_2 \otimes C_0 \oplus Q_1 \otimes C_1
        			\arrow[d, "{
        				\begin{pmatrix}
        					\id \otimes \pi^C_{0} & 0 \\
        					0 & \id \otimes \pi^C_{1}
        				\end{pmatrix}}"{description}
        			, cpertA]
        			\arrow[r, "{
        				\begin{pmatrix}
        					\partial^Q_2 \otimes \id & \id \otimes \partial^{C}_{1} \\
        					0 & \partial^Q_1 \otimes \id
        				\end{pmatrix}}"{yshift=\labellift}
        			, cdiff]
        		\& Q_1 \otimes C_0 \oplus Q_0 \otimes C_1
        			\arrow[d, "{
        				\begin{pmatrix}
        					\id \otimes \pi^C_{0} & 0 \\
        					0 & \id \otimes \pi^C_{1}
        				\end{pmatrix}}"{description}
        			, cpertA]
            		\arrow[r, "{\begin{pmatrix} \partial^Q_1 \otimes \id & \id \otimes \partial^{C}_{1}
                        \end{pmatrix}}"{yshift=\labellift}
                    , cdiff]
        		\& Q_0 \otimes C_0
        			\arrow[d, "{\id \otimes \pi^C_{0}}"{description}, cpertA] \\
        		Q_{2} \otimes H_1(C_\bullet)
        			\arrow[d, "{\id \otimes \iota^C_{1}}"{description}, cpertA]
        			\arrow[r, "{
        				\begin{pmatrix}
        					0 \\
        					\partial_2^Q \otimes \id
        				\end{pmatrix}}"{yshift=\labellift}
        			, cdiff]
        		\& Q_{2} \otimes H_{0}(C_\bullet) \oplus Q_1 \otimes H_{1}(C_\bullet)
        			\arrow[d, "{
        				\begin{pmatrix}
        					\id \otimes \iota^C_{0} & 0 \\
        					0 & \id \otimes \iota^C_{1}
        				\end{pmatrix}}"{description}
        			, cpertA]
        			\arrow[r, "{
        				\begin{pmatrix}
        					\partial_2^Q \otimes \id & 0 \\
        					0 & \partial_1^Q \otimes \id
        				\end{pmatrix}}"{yshift=\labellift}
        			, cdiff]
        		\& Q_1 \otimes H_0(C_\bullet) \oplus Q_0 \otimes H_{1}(C_\bullet)
        			\arrow[d, "{
        				\begin{pmatrix}
        					\id \otimes \iota^C_{0} & 0 \\
        					0 & \id \otimes \iota^C_{1}
        				\end{pmatrix}}"{description}
        			, cpertA]
        			\arrow[r, "{\begin{pmatrix}
                        \partial^Q_1 \otimes \id & 0
                        \end{pmatrix}}"{yshift=\labellift}
                    , cdiff]
        		\& Q_0 \otimes H_{0}(C_\bullet)
        			\arrow[d, "{\id \otimes \iota^C_{0}}"{description}, cpertA] \\
        		Q_2 \otimes C_1
        			\arrow[r, "{
        				\begin{pmatrix}
        					\id \otimes \partial^{C}_{1} \\
        					\partial_2^Q \otimes \id
        				\end{pmatrix}}"{yshift=\labellift}
        			, cdiff]
        		\& Q_2 \otimes C_0 \oplus Q_{1} \otimes C_{1}
        			\arrow[r, "{
        				\begin{pmatrix}
        					\partial^Q_2 \otimes \id & \id \otimes \partial^{C}_{1} \\
        					0 & \partial^Q_1 \otimes \id
        				\end{pmatrix}}"{yshift=\labellift}
        			, cdiff]
        		\& Q_1 \otimes C_0 \oplus Q_0 \otimes C_{1}
        			\arrow[r, "{
                        \begin{pmatrix}
                        \partial^Q_1 \otimes \id & \id \otimes \partial^{C}_{1}
                        \end{pmatrix}}"{yshift=\labellift}
                    , cdiff]
        		\& Q_0 \otimes C_0
        \end{tikzcd}
    \end{subfigure}
    \caption{HPL data for the deformation retract of $Q_\bullet \otimes C_\bullet$ onto $Q_\bullet \otimes H_\bullet(C_\bullet)$.
        (a) Chain maps and boundary maps of the unperturbed total complexes of the double complexes in \Cref{fig:HPLQtensCquantpert}, which are the input of the HPL.
        (b) Chain maps and boundary maps of the perturbed total complexes obtained from the HPL, with the perturbation given by the boundary maps of $Q_\bullet$.}
    \label{fig:Tot-QxC-quantpert}
\end{figure}

\begin{prop}
    \label{prop:tens-len2-with-len1-classical}
    Let $\pi_i^C, \iota_i^C, h_i^C$ denote the maps given by applying \Cref{thm:retractComplexofVS} to $C_\bullet$.
    Then the complex $Q_\bullet \otimes H_\bullet(C_\bullet)$ is a special deformation retract of $Q_\bullet \otimes C_\bullet$ with the following data:
    \begin{itemize}
        \item $\pi'_\bullet \colon Q_\bullet \otimes C_\bullet \to Q_\bullet \otimes H_\bullet(C_\bullet)$, where
            \begin{align*}
                \pi'_3 &=  \id \otimes \pi_1^C\\
                \pi'_2 &=  \begin{pmatrix}
                           \id \otimes \pi_0^C & 0 \\
                            0 & \id \otimes \pi_1^C
                        \end{pmatrix} \\
                \pi'_1 &=  \begin{pmatrix}
                           \id \otimes \pi_0^C & 0 \\
                            0 & \id \otimes \pi_1^C
                        \end{pmatrix} \\
                \pi'_0 &= \id \otimes \pi_0^C
            \end{align*}
        \item $\iota'_\bullet \colon Q_\bullet \otimes H_\bullet(C_\bullet) \to Q_\bullet \otimes C_\bullet$, where
            \begin{align*}
                \iota'_3 &=  \id \otimes \iota_1^C\\
                \iota'_2 &=  \begin{pmatrix}
                           \id \otimes \iota_0^C & 0 \\
                            0 & \id \otimes \iota_1^C
                        \end{pmatrix} \\
                \iota'_1 &=  \begin{pmatrix}
                           \id \otimes \iota_0^C & 0 \\
                            0 & \id \otimes \iota_1^C
                        \end{pmatrix} \\
                \iota'_0 &= \id \otimes \iota_0^C
            \end{align*}
        \item The homotopy maps $h'_i \colon (Q_\bullet \otimes C_\bullet)_i \to (Q_\bullet \otimes C_\bullet)_{i+1}$, where
            \begin{align*}
                h'_2 &=  \begin{pmatrix}
                            \id \otimes h_0^C & 0
                        \end{pmatrix} \\
                h'_1 &=
                \begin{pmatrix}
                    0 & 0 \\
                    \id \otimes h_0^C & 0
                \end{pmatrix} \\
                h'_0 &=  \begin{pmatrix}
                            0 \\
                            \id \otimes h_0^C
                        \end{pmatrix}.
            \end{align*}
    \end{itemize}
\end{prop}

\begin{proof}
    Consider the unperturbed complexes $(Q_\bullet \otimes C_\bullet, \id \otimes \partial^C_1)$ and $(Q_\bullet \otimes H_\bullet(C_\bullet),0)$.
    Note that the boundary maps of these complexes are induced by the horizontal ones shown in \Cref{fig:HPLQtensCquantpert}.
    The complex $(Q_\bullet \otimes H_\bullet(C_\bullet), 0, \pi_\bullet, \iota_\bullet, h)$ is a special deformation retract of $(Q_\bullet \otimes C_\bullet, \id \otimes \partial^C_1)$ under the data shown in \Cref{fig:Tot-QxC-quantpert-unpert}.

    Adding the perturbation $\theta_i =  \partial^Q_i \otimes \id$ to $(Q_\bullet \otimes C_\bullet, \id \otimes \partial^C_1)$ gives
    \[
        (Q_\bullet \otimes C_\bullet, \id \otimes \partial^C_1 + \theta_i) = (Q_\bullet \otimes C_\bullet, \partial^{Q \otimes C}_\bullet).
    \]
    We then obtain the following form for the maps:
    \begin{align*}
        \Sigma_i &\colon (Q_\bullet \otimes C_\bullet)_i \to  (Q_\bullet \otimes C_\bullet)_{i-1} \\
        \Sigma_3 &= \begin{pmatrix}
                        0 \\
                        \partial_2^Q \otimes \id
                    \end{pmatrix} \\
        \Sigma_2 &= \begin{pmatrix}
                        \partial_2^Q \otimes \id & 0 \\
                        0 & \partial^Q_1 \otimes \id
                    \end{pmatrix} \\
        \Sigma_1 &= \begin{pmatrix}
                        \partial^Q_1 \otimes \id & 0
                    \end{pmatrix}
    \end{align*}
        in \Cref{thm:HPL}.
        Explicit computation then shows that
        \[
            (Q_\bullet \otimes H_\bullet(C_\bullet), \partial^{Q \otimes H(C)}_\bullet,\pi'_\bullet=\pi_\bullet,\iota'_\bullet=\iota_\bullet,h'=h)
        \]
        as given in the proposition statement is a special deformation retract of  $(Q_\bullet \otimes C_\bullet, \partial^{Q \otimes C}_\bullet)$.
\end{proof}

Considering the boundary maps of the classical code as the perturbation gives another valid deformation retract:

\begin{figure}[!htb]
    \centering
    \captionsetup[subfigure]{position=top, justification=raggedright,
                         singlelinecheck=off,
                         labelsep=none, skip=2pt}
    \begin{subfigure}{\linewidth}
        \caption{}
        \centering
        \def\diagcolsep{6.66em}
        \def\diagrowsep{5.00em}
        \def\labellift{0.40em}
        \begin{tikzcd}[column sep=\diagcolsep, row sep=\diagrowsep]
            Q_2 \otimes C_1
                \arrow[r, cdiff, "\partial_2^Q \otimes \id"{yshift=\labellift}]
                \arrow[d, cpertA, "\id \otimes \partial^C_1" description]
            &
            Q_1 \otimes C_1
                \arrow[r, cdiff, "\partial^Q_1 \otimes \id"{yshift=\labellift}]
                \arrow[d, cpertA, "\id \otimes \partial^C_1" description]
            &
            Q_0 \otimes C_1
                \arrow[d, cpertA, "\id \otimes \partial^C_1" description]
            \\
            Q_2 \otimes C_0
                \arrow[r, cdiff, "\partial_2^Q \otimes \id"{yshift=\labellift}]
            &
            Q_1 \otimes C_0
                \arrow[r, cdiff, "\partial^Q_1 \otimes \id"{yshift=\labellift}]
            &
            Q_0 \otimes C_0
        \end{tikzcd}
    \end{subfigure}

    \vspace{1em}

    \begin{subfigure}{\linewidth}
        \caption{}
        \centering
        \def\diagcolsep{4.25em}
        \def\diagrowsep{5.00em}
        \def\labellift{0.40em}
        \begin{tikzcd}[column sep=\diagcolsep, row sep=\diagrowsep]
            H_2(Q_\bullet) \otimes C_1
                \arrow[r, zeromap, "0"{yshift=\labellift}]
                \arrow[d, cpertA, "\id \otimes \partial^C_1" description]
            &
            H_1(Q_\bullet) \otimes C_1
                \arrow[r, zeromap, "0"{yshift=\labellift}]
                \arrow[d, cpertA, "\id \otimes \partial^C_1" description]
            &
            H_0(Q_\bullet) \otimes C_1
                \arrow[d, cpertA, "\id \otimes \partial^C_1" description]
            \\
            H_2(Q_\bullet) \otimes C_0
                \arrow[r, zeromap, "0"{yshift=\labellift}]
            &
            H_1(Q_\bullet) \otimes C_0
                \arrow[r, zeromap, "0"{yshift=\labellift}]
            &
            H_0(Q_\bullet) \otimes C_0
        \end{tikzcd}
    \end{subfigure}
    \caption{Double complex of $Q_\bullet \otimes C_\bullet$ with the roles of the two factors exchanged.
        (a) Double complex of \Cref{fig:HPLQtensCquantpert}, rotated so that the horizontal boundary maps of $Q_\bullet$ (navy) form the unperturbed complex and the vertical boundary maps of $C_\bullet$ (orange) form the perturbation.
        (b) Double complex obtained by taking homology with respect to the horizontal boundary maps.}
    \label{fig:HPLQtensCclasspert}
\end{figure}
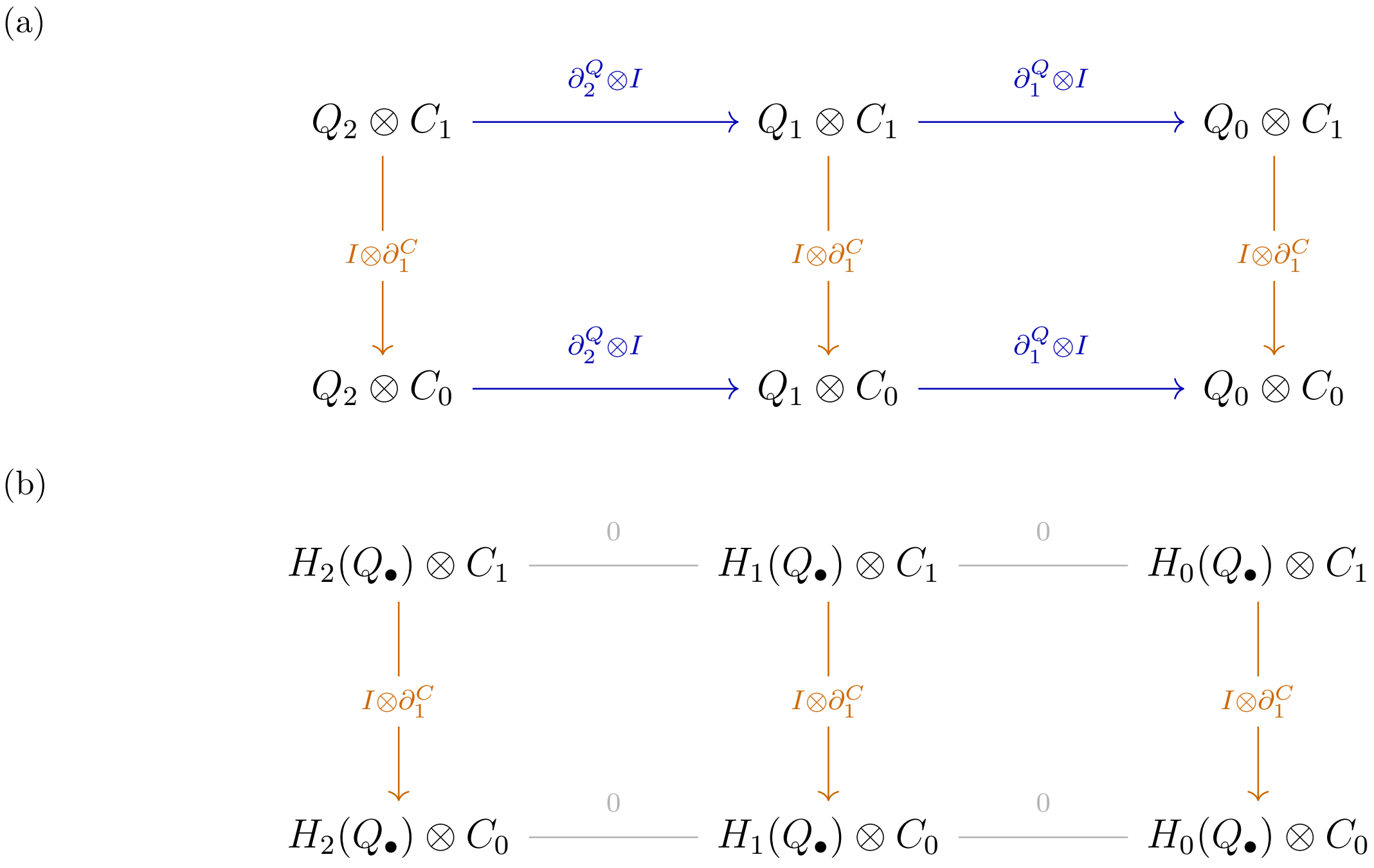

\begin{figure}[p]
    \centering
    \captionsetup[subfigure]{position=top, justification=raggedright,
                         singlelinecheck=off,
                         labelsep=none, skip=2pt}
    \begin{subfigure}{\linewidth}
        \caption{}
        \label{fig:Tot-QxC-classpert-unpert}
        \centering
        \def\diagcolsep{0.8em}
        \def\diagrowsep{7.2em}
        \def\labellift{0.8em}
        \begin{tikzcd}[ampersand replacement=\&, column sep=\diagcolsep, row sep=\diagrowsep, cells={font=\small}]
        		Q_2 \otimes C_1
        			\arrow[d, "{\begin{pmatrix} \pi^Q_{2} \otimes \id \end{pmatrix}}"{description}, cpertA]
        			\arrow[r, "{
        				\begin{pmatrix}
        					0 \\
        					\partial^{Q}_{2} \otimes \id
        				\end{pmatrix}}"{yshift=\labellift}
        			, cdiff]
        		\& Q_2 \otimes C_0 \oplus Q_1 \otimes C_1
        			\arrow[d, "{
        				\begin{pmatrix}
        					\pi^Q_{2} \otimes \id & 0 \\
        					0 & \pi^Q_{1} \otimes \id
        				\end{pmatrix}}"{description}
        			, cpertA]
        			\arrow[r, "{
        				\begin{pmatrix}
        					\partial^{Q}_{2} \otimes \id & 0 \\
        					0 & \partial^{Q}_{1} \otimes \id
        				\end{pmatrix}}"{yshift=\labellift}
        			, cdiff]
        		\& Q_1 \otimes C_0 \oplus Q_0 \otimes C_1
        			\arrow[d, "{
        				\begin{pmatrix}
        					\pi^Q_{1} \otimes \id & 0 \\
        					0 & \pi^Q_{0} \otimes \id
        				\end{pmatrix}}"{description}
        			, cpertA]
        			\arrow[r, "{\begin{pmatrix} \partial^{Q}_{1} \otimes \id & 0 \end{pmatrix}}"{yshift=\labellift}
        			, cdiff]
        		\& Q_0 \otimes C_0
        			\arrow[d, "{\begin{pmatrix} \pi^Q_{0} \otimes \id \end{pmatrix}}"{description}, cpertA] \\
        		H_2(Q_\bullet) \otimes C_1
        			\arrow[d, "{\begin{pmatrix} \iota^Q_{2} \otimes \id \end{pmatrix}}"{description}, cpertA]
        			\arrow[r, zeromap, "0"{yshift=\labellift}]
        		\& H_2(Q_\bullet) \otimes C_0 \oplus H_1(Q_\bullet) \otimes C_1
        			\arrow[d, "{
        				\begin{pmatrix}
        					\iota^Q_{2} \otimes \id & 0 \\
        					0 & \iota^Q_{1} \otimes \id
        				\end{pmatrix}}"{description}
        			, cpertA]
        			\arrow[r, zeromap, "0"{yshift=\labellift}]
        		\& H_1(Q_\bullet) \otimes C_0 \oplus H_0(Q_\bullet) \otimes C_1
        			\arrow[d, "{
        				\begin{pmatrix}
        					\iota^Q_{1} \otimes \id & 0 \\
        					0 & \iota^Q_{0} \otimes \id
        				\end{pmatrix}}"{description}
        			, cpertA]
        			\arrow[r, zeromap, "0"{yshift=\labellift}]
        		\& H_0(Q_\bullet) \otimes C_0
        			\arrow[d, "{\begin{pmatrix} \iota^Q_{0} \otimes \id \end{pmatrix}}"{description}, cpertA] \\
        		Q_2 \otimes C_1
        			\arrow[r, "{
        				\begin{pmatrix}
        					0 \\
        					\partial^{Q}_{2} \otimes \id
        				\end{pmatrix}}"{yshift=\labellift}
        			, cdiff]
        		\& Q_2 \otimes C_0 \oplus Q_1 \otimes C_1
        			\arrow[r, "{
        				\begin{pmatrix}
        					\partial^{Q}_{2} \otimes \id & 0 \\
        					0 & \partial^{Q}_{1} \otimes \id
        				\end{pmatrix}}"{yshift=\labellift}
        			, cdiff]
        		\& Q_1 \otimes C_0 \oplus Q_0 \otimes C_1
        			\arrow[r, "{\begin{pmatrix} \partial^{Q}_{1} \otimes \id & 0 \end{pmatrix}}"{yshift=\labellift}
        			, cdiff]
        		\& Q_0 \otimes C_0
        \end{tikzcd}
    \end{subfigure}

    \vspace{1em}

    \begin{subfigure}{\linewidth}
        \caption{}
        \label{fig:Tot-QxC-classpert-pert}
        \centering
        \def\diagcolsep{0.8em}
        \def\diagrowsep{7.2em}
        \def\labellift{0.8em}
        \begin{tikzcd}[ampersand replacement=\&, column sep=\diagcolsep, row sep=\diagrowsep, cells={font=\small}]
        		Q_2 \otimes C_1
        			\arrow[d, "{\begin{pmatrix} \pi^Q_{2} \otimes \id \end{pmatrix}}"{description}, cpertA]
        			\arrow[r, "{
        				\begin{pmatrix}
        					\id \otimes \partial^{C}_{1} \\
        					\partial^{Q}_{2} \otimes \id
        				\end{pmatrix}}"{yshift=\labellift}
        			, cdiff]
        		\& Q_2 \otimes C_0 \oplus Q_1 \otimes C_1
        			\arrow[d, "{
        				\begin{pmatrix}
        					\pi^Q_{2} \otimes \id & 0 \\
        					0 & \pi^Q_{1} \otimes \id
        				\end{pmatrix}}"{description}
        			, cpertA]
        			\arrow[r, "{
        				\begin{pmatrix}
        					\partial^{Q}_{2} \otimes \id & \id \otimes \partial^{C}_{1} \\
        					0 & \partial^{Q}_{1} \otimes \id
        				\end{pmatrix}}"{yshift=\labellift}
        			, cdiff]
        		\& Q_1 \otimes C_0 \oplus Q_0 \otimes C_1
        			\arrow[d, "{
        				\begin{pmatrix}
        					\pi^Q_{1} \otimes \id & 0 \\
        					0 & \pi^Q_{0} \otimes \id
        				\end{pmatrix}}"{description}
        			, cpertA]
        			\arrow[r, "{\begin{pmatrix} \partial^{Q}_{1} \otimes \id & \id \otimes \partial^{C}_{1} \end{pmatrix}}"{yshift=\labellift}
        			, cdiff]
        		\& Q_0 \otimes C_0
        			\arrow[d, "{\begin{pmatrix} \pi^Q_{0} \otimes \id \end{pmatrix}}"{description}, cpertA] \\
        		H_2(Q_\bullet) \otimes C_1
        			\arrow[d, "{\begin{pmatrix} \iota^Q_{2} \otimes \id \end{pmatrix}}"{description}, cpertA]
        			\arrow[r, "{
        				\begin{pmatrix}
        					\id \otimes \partial^{C}_{1} \\
        					0
        				\end{pmatrix}}"{yshift=\labellift}
        			, cdiff]
        		\& H_2(Q_\bullet) \otimes C_0 \oplus H_1(Q_\bullet) \otimes C_1
        			\arrow[d, "{
        				\begin{pmatrix}
        					\iota^Q_{2} \otimes \id & 0 \\
        					0 & \iota^Q_{1} \otimes \id
        				\end{pmatrix}}"{description}
        			, cpertA]
        			\arrow[r, "{
        				\begin{pmatrix}
        					0 & \id \otimes \partial^{C}_{1} \\
        					0 & 0
        				\end{pmatrix}}"{yshift=\labellift}
        			, cdiff]
        		\& H_1(Q_\bullet) \otimes C_0 \oplus H_0(Q_\bullet) \otimes C_1
        			\arrow[d, "{
        				\begin{pmatrix}
        					\iota^Q_{1} \otimes \id & 0 \\
        					0 & \iota^Q_{0} \otimes \id
        				\end{pmatrix}}"{description}
        			, cpertA]
        			\arrow[r, "{\begin{pmatrix} 0 & \id \otimes \partial^{C}_{1} \end{pmatrix}}"{yshift=\labellift}
        			, cdiff]
        		\& H_0(Q_\bullet) \otimes C_0
        			\arrow[d, "{\begin{pmatrix} \iota^Q_{0} \otimes \id \end{pmatrix}}"{description}, cpertA] \\
        		Q_2 \otimes C_1
        			\arrow[r, "{
        				\begin{pmatrix}
        					\id \otimes \partial^{C}_{1} \\
        					\partial^{Q}_{2} \otimes \id
        				\end{pmatrix}}"{yshift=\labellift}
        			, cdiff]
        		\& Q_2 \otimes C_0 \oplus Q_1 \otimes C_1
        			\arrow[r, "{
        				\begin{pmatrix}
        					\partial^{Q}_{2} \otimes \id & \id \otimes \partial^{C}_{1} \\
        					0 & \partial^{Q}_{1} \otimes \id
        				\end{pmatrix}}"{yshift=\labellift}
        			, cdiff]
        		\& Q_1 \otimes C_0 \oplus Q_0 \otimes C_1
        			\arrow[r, "{\begin{pmatrix} \partial^{Q}_{1} \otimes \id & \id \otimes \partial^{C}_{1} \end{pmatrix}}"{yshift=\labellift}
        			, cdiff]
        		\& Q_0 \otimes C_0
        \end{tikzcd}
    \end{subfigure}
    \caption{HPL data for the deformation retract of $Q_\bullet \otimes C_\bullet$ onto $H_\bullet(Q_\bullet) \otimes C_\bullet$.
        (a) Chain maps and boundary maps of the unperturbed total complexes of the double complexes in \Cref{fig:HPLQtensCclasspert}, which are the input of the HPL.
        (b) Chain maps and boundary maps of the perturbed total complexes obtained from the HPL, with the perturbation given by the boundary maps of $C_\bullet$.}
    \label{fig:Tot-QxC-classpert}
\end{figure}
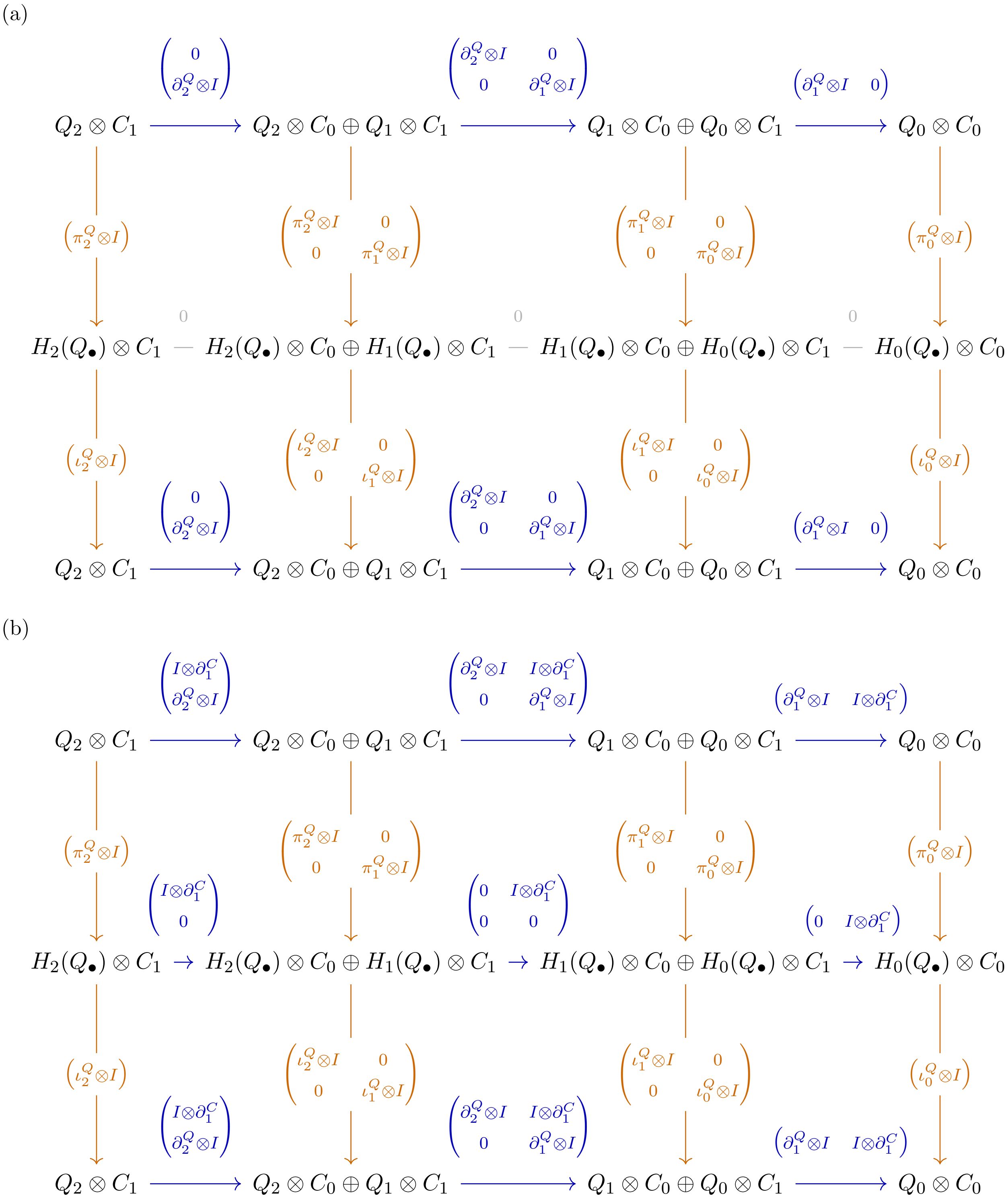

\begin{prop}
    \label{prop:tens-len2-with-len1-quantum}
     Let $\pi_i^Q, \iota_i^Q, h_i^Q$ be the maps given by applying \Cref{thm:retractComplexofVS} to $Q_\bullet$.
     The complex $H_\bullet(Q_\bullet) \otimes C_\bullet$ is a special deformation retract of $Q_\bullet \otimes C_\bullet$ with the following data:
    \begin{itemize}
        \item $\pi'_\bullet \colon Q_\bullet \otimes C_\bullet \to H_\bullet(Q_\bullet) \otimes C_\bullet$, where
            \begin{align*}
                \pi'_3 &=  \pi_2^Q \otimes \id\\
                \pi'_2 &=  \begin{pmatrix}
                           \pi_2^Q \otimes \id & 0 \\
                            0 & \pi_1^Q \otimes \id
                        \end{pmatrix} \\
                \pi'_1 &=  \begin{pmatrix}
                           \pi^Q_1 \otimes \id & 0 \\
                            0 & \pi^Q_0 \otimes \id
                        \end{pmatrix} \\
                \pi'_0 &= \pi^Q_0 \otimes \id
            \end{align*}
        \item $\iota'_\bullet \colon H_\bullet(Q_\bullet) \otimes C_\bullet \to Q_\bullet \otimes C_\bullet$, where
            \begin{align*}
                \iota'_3 &=  \iota^Q_2 \otimes \id \\
                \iota'_2 &=  \begin{pmatrix}
                           \iota^Q_2 \otimes \id & 0 \\
                            0 & \iota^Q_1 \otimes \id
                        \end{pmatrix} \\
                \iota'_1 &=  \begin{pmatrix}
                           \iota^Q_1 \otimes \id & 0 \\
                            0 & \iota_0^Q \otimes \id
                        \end{pmatrix} \\
                \iota'_0 &= \iota_0^Q \otimes \id
            \end{align*}
        \item The homotopy maps $h'_i \colon (Q_\bullet \otimes C_\bullet)_i \to (Q_\bullet \otimes C_\bullet)_{i+1}$, where
            \begin{align*}
                h'_2 &=  \begin{pmatrix}
                            0 & h_1^Q \otimes \id
                        \end{pmatrix} \\
                h'_1 &=
                \begin{pmatrix}
                    h_1^Q \otimes \id & 0 \\
                    0 & h^Q_0 \otimes \id
                \end{pmatrix} \\
                h'_0 &=  \begin{pmatrix}
                            h^Q_0 \otimes \id \\
                            0
                        \end{pmatrix}.
            \end{align*}
    \end{itemize}
\end{prop}

\begin{proof}
    As before, we consider the unperturbed complexes $(Q_\bullet \otimes C_\bullet, \partial^Q_i \otimes \id)$ and $(H_\bullet(Q_\bullet) \otimes C_\bullet,0)$, where the boundary maps are induced by the horizontal ones shown in \Cref{fig:HPLQtensCclasspert}.
    It can then be shown that $(H_\bullet(Q_\bullet) \otimes C_\bullet, 0, \pi_\bullet\coloneqq \pi'_\bullet, \iota_\bullet\coloneqq \iota'_\bullet, h\coloneqq h')$ is a special deformation retract of $(Q_\bullet \otimes C_\bullet, \partial^Q_i \otimes \id)$ under the same data as in the proposition statement.

    Adding the perturbation $\theta = \id \otimes \partial^C_1$ to $(Q_\bullet \otimes C_\bullet, \partial^Q_i \otimes \id)$ gives
    \[
        (Q_\bullet \otimes C_\bullet, \partial^Q_i \otimes \id + \theta) = (Q_\bullet \otimes C_\bullet, \partial^{Q \otimes C}_\bullet).
    \]
    We then obtain the following form for the maps:
    \begin{align*}
        \Sigma_i &\colon (Q_\bullet \otimes C_\bullet)_i \to  (Q_\bullet \otimes C_\bullet)_{i-1} \\
        \Sigma_3 &= \begin{pmatrix}
                    	\id \otimes \partial^{C}_{1} \\
                    	0
                    \end{pmatrix} \\
        \Sigma_2 &= \begin{pmatrix}
                    	0 & \id \otimes \partial^{C}_{1} \\
                    	0 & 0
                    \end{pmatrix} \\
        \Sigma_1 &= \begin{pmatrix}
                        0 & \id \otimes \partial^{C}_{1}
                    \end{pmatrix}
    \end{align*}
    in \Cref{thm:HPL}.
    Explicit computation then shows that
    \[
        (H_\bullet(Q_\bullet) \otimes C_\bullet, \partial^{H(Q) \otimes C}_\bullet,\pi'_\bullet,\iota'_\bullet,h')
    \]
    as given in the proposition statement is a special deformation retract of $(Q_\bullet \otimes C_\bullet, \partial^{Q \otimes C}_\bullet)$.
\end{proof}

\subsection{Tensor Product of Two Length-2 Complexes}

We present here the data given by the HPL for a deformation retract between the tensor product of two length-2 complexes $A_\bullet, B_\bullet$ and $H_\bullet(A_\bullet) \otimes B_\bullet$.
We do not apply this decomposition directly, but it can be viewed as a generalization of the tensor product cases considered previously from which they can be reproduced.
Since the boundary maps on $H_\bullet(A_\bullet) \otimes B_\bullet$ given by the HPL are precisely the boundary maps of a tensor product complex, we omit them here.
\vspace{0.2cm}
\begin{figure}[!htb]
    \centering
    \captionsetup[subfigure]{position=top, justification=raggedright,
                         singlelinecheck=off,
                         labelsep=none, skip=2pt}
    \begin{subfigure}{\linewidth}
        \caption{}
        \centering
        \def\diagcolsep{7.37em}
        \def\diagrowsep{4.28em}
        \def\labellift{0.00em}
        \begin{tikzcd}[column sep=\diagcolsep, row sep=\diagrowsep]
            A_2 \otimes B_2
                \arrow[r, cdiff, "\partial_2^A \otimes \id"{yshift=\labellift}]
                \arrow[d, cpertA, "\id \otimes \partial_2^B" description]
            &
            A_1 \otimes B_2
                \arrow[r, cdiff, "\partial_1^A \otimes \id"{yshift=\labellift}]
                \arrow[d, cpertA, "\id \otimes \partial_2^B" description]
            &
            A_0 \otimes B_2
                \arrow[d, cpertA, "\id \otimes \partial_2^B" description]
            \\
            A_2 \otimes B_1
                \arrow[r, cdiff, "\partial_2^A \otimes \id"{yshift=\labellift}]
                \arrow[d, cpertA, "\id \otimes \partial_1^B" description]
            &
            A_1 \otimes B_1
                \arrow[r, cdiff, "\partial_1^A \otimes \id"{yshift=\labellift}]
                \arrow[d, cpertA, "\id \otimes \partial_1^B" description]
            &
            A_0 \otimes B_1
                \arrow[d, cpertA, "\id \otimes \partial_1^B" description]
            \\
            A_2 \otimes B_0
                \arrow[r, cdiff, "\partial_2^A \otimes \id"{yshift=\labellift}]
            &
            A_1 \otimes B_0
                \arrow[r, cdiff, "\partial_1^A \otimes \id"{yshift=\labellift}]
            &
            A_0 \otimes B_0
        \end{tikzcd}
    \end{subfigure}

    \vspace{1em}

    \begin{subfigure}{\linewidth}
        \caption{}
        \centering
        \def\diagcolsep{4.35em}
        \def\diagrowsep{4.28em}
        \def\labellift{0.00em}
        \begin{tikzcd}[column sep=\diagcolsep, row sep=\diagrowsep]
            H_2(A_\bullet) \otimes B_2
                \arrow[r, zeromap, "0"{yshift=\labellift}]
                \arrow[d, cpertA, "\id \otimes \partial_2^B" description]
            &
            H_1(A_\bullet) \otimes B_2
                \arrow[r, zeromap, "0"{yshift=\labellift}]
                \arrow[d, cpertA, "\id \otimes \partial_2^B" description]
            &
            H_0(A_\bullet) \otimes B_2
                \arrow[d, cpertA, "\id \otimes \partial_2^B" description]
            \\
            H_2(A_\bullet) \otimes B_1
                \arrow[r, zeromap, "0"{yshift=\labellift}]
                \arrow[d, cpertA, "\id \otimes \partial_1^B" description]
            &
            H_1(A_\bullet) \otimes B_1
                \arrow[r, zeromap, "0"{yshift=\labellift}]
                \arrow[d, cpertA, "\id \otimes \partial_1^B" description]
            &
            H_0(A_\bullet) \otimes B_1
                \arrow[d, cpertA, "\id \otimes \partial_1^B" description]
            \\
            H_2(A_\bullet) \otimes B_0
                \arrow[r, zeromap, "0"{yshift=\labellift}]
            &
            H_1(A_\bullet) \otimes B_0
                \arrow[r, zeromap, "0"{yshift=\labellift}]
            &
            H_0(A_\bullet) \otimes B_0
        \end{tikzcd}
    \end{subfigure}
    \caption{Double complex of the tensor product $A_\bullet \otimes B_\bullet$ of two length-2 chain complexes for the HPL.
        (a) Double complex of $A_\bullet \otimes B_\bullet$.
        The horizontal boundary maps of $A_\bullet$ (navy) form the unperturbed complex, and the vertical boundary maps of $B_\bullet$ (orange) form the perturbation.
        (b) Double complex obtained by taking homology with respect to the horizontal boundary maps.}
    \label{fig:HPLtwoLength2}
\end{figure}
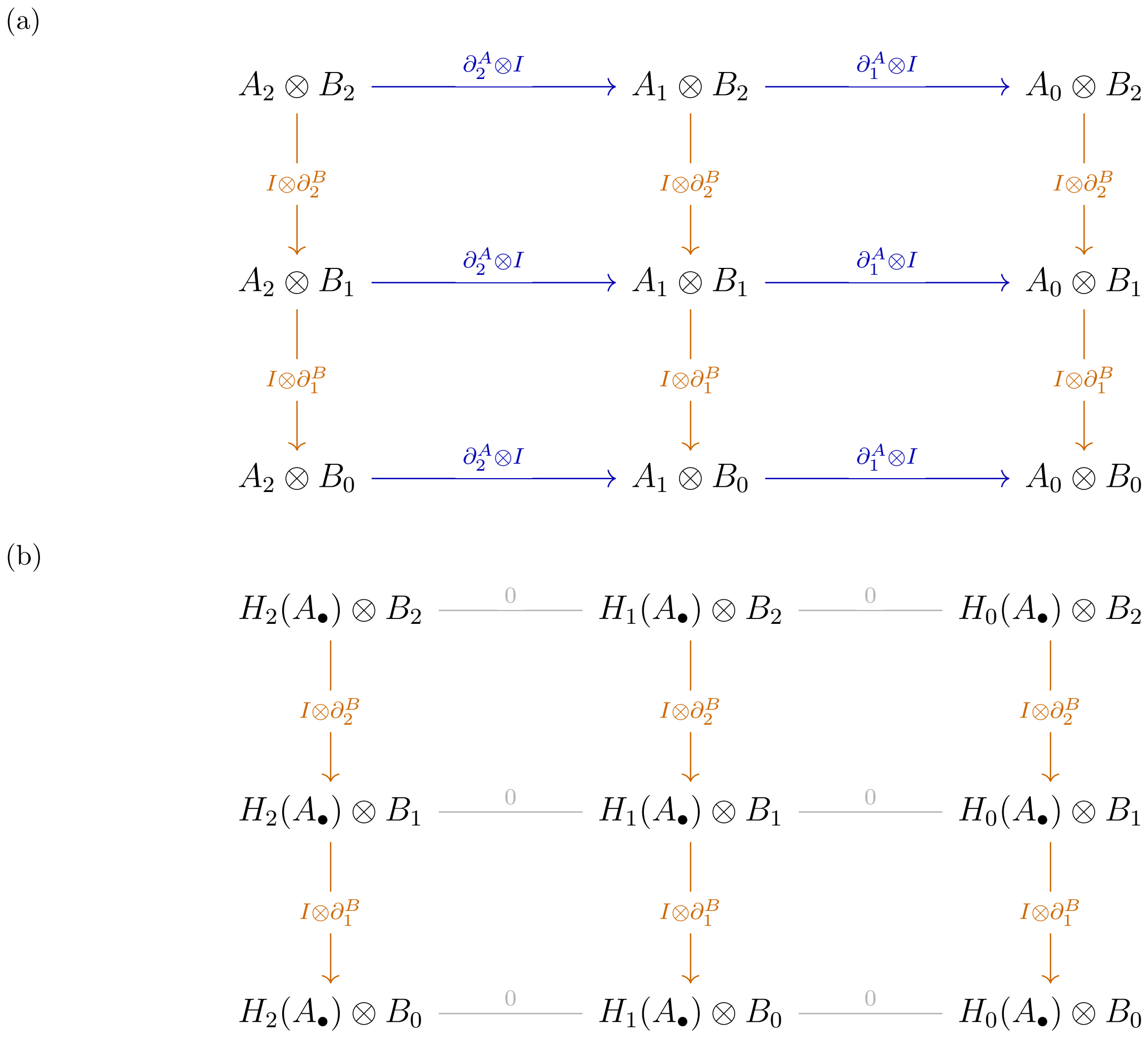

\textbf{Data from the Homological Perturbation Lemma}:
\begin{itemize}
    \item $\Sigma_i \colon (A_\bullet \otimes B_\bullet)_i \to  (A_\bullet \otimes B_\bullet)_{i-1}$
        \begin{align*}
            \Sigma_4 &=\begin{pmatrix}
                        	\id \otimes \partial^{B}_{2} \\
                        	0
                        \end{pmatrix}\\
            \Sigma_3 &= \begin{pmatrix}
                        	\id \otimes \partial^{B}_{1} & 0 \\
                        	0 & \id \otimes \partial^{B}_{2} \\
                        	0 & 0
                        \end{pmatrix}\\
            \Sigma_2 &= \begin{pmatrix}
                        	0 & \id \otimes \partial^{B}_{1} & 0 \\
                        	0 & 0 & \id \otimes \partial^{B}_{2}
                        \end{pmatrix} \\
            \Sigma_1 &= \begin{pmatrix}
                            0 & \id \otimes \partial^{B}_{1}
                        \end{pmatrix}
        \end{align*}
    \item $\pi'_\bullet \colon A_\bullet \otimes B_\bullet \to H_\bullet(A_\bullet) \otimes B_\bullet$
        \begin{align*}
            \pi'_4 &= \pi_2^A \otimes \id \\
            \pi'_3 &= \begin{pmatrix}
                        \pi_2^A \otimes \id & 0 \\
                        0 & \pi_1^A \otimes \id
                    \end{pmatrix} \\
            \pi'_2 &= \begin{pmatrix}
                        \pi_2^A \otimes \id & 0 & 0 \\
                        0 & \pi_1^A \otimes \id & 0 \\
                        0 & 0 & \pi_0^A \otimes \id
                    \end{pmatrix} \\
            \pi'_1 &= \begin{pmatrix}
                        \pi_1^A \otimes \id & 0 \\
                        0 & \pi_0^A \otimes \id
                    \end{pmatrix} \\
            \pi'_0 &= \pi_0^A \otimes \id
        \end{align*}
    \item $\iota'_\bullet \colon H_\bullet(A_\bullet) \otimes B_\bullet \to A_\bullet \otimes B_\bullet$
        \begin{align*}
            \iota'_4 &= \iota_2^A \otimes \id \\
            \iota'_3 &= \begin{pmatrix}
                        \iota_2^A \otimes \id & 0 \\
                        0 & \iota_1^A \otimes \id
                    \end{pmatrix} \\
            \iota'_2 &= \begin{pmatrix}
                        \iota_2^A \otimes \id & 0 & 0 \\
                        0 & \iota_1^A \otimes \id & 0 \\
                        0 & 0 & \iota_0^A \otimes \id
                    \end{pmatrix} \\
            \iota'_1 &= \begin{pmatrix}
                        \iota_1^A \otimes \id & 0 \\
                        0 & \iota_0^A \otimes \id
                    \end{pmatrix} \\
            \iota'_0 &= \iota_0^A \otimes \id
        \end{align*}
    \item $h'_i \colon (A_\bullet \otimes B_\bullet)_i \to (A_\bullet \otimes B_\bullet)_{i+1}$
        \begin{align*}
            h'_3 &= \begin{pmatrix}
                        0 & h_1^A \otimes \id
                    \end{pmatrix} \\
            h'_2 &= \begin{pmatrix}
                        0 & h_1^A \otimes \id & 0 \\
                        0 & 0 & h_0^A \otimes \id
                    \end{pmatrix} \\
            h'_1 &= \begin{pmatrix}
                        h_1^A \otimes \id & 0 \\
                        0 & h_0^A \otimes \id \\
                        0 & 0
                    \end{pmatrix} \\
            h'_0 &= \begin{pmatrix}
                        h_0^A \otimes \id \\
                        0
                    \end{pmatrix}
        \end{align*}
\end{itemize}

\subsection{Mapping Cone}
\label{sec:mappingcone-HPL}

    In this section, we let $A_\bullet \colon A_2 \xrightarrow{ \partial^A_2} A_1 \xrightarrow{\partial^A_1} A_0$ and $Q_\bullet \colon Q_3 \xrightarrow{ \partial^Q_3} Q_2 \xrightarrow{ \partial^Q_2} Q_1$ be length-2 chain complexes of $\bbF_2$-vector spaces.

\begin{figure}[!htb]
    \centering
    \captionsetup[subfigure]{position=top, justification=raggedright,
                         singlelinecheck=off,
                         labelsep=none, skip=2pt}
    \begin{subfigure}[b]{0.48\linewidth}
        \caption{}
        \centering
        \def\diagcolsep{4.00em}
        \def\diagrowsep{4.00em}
        \def\labellift{0.00em}
        \begin{tikzcd}[row sep=\diagrowsep, column sep=\diagcolsep]
            0
                \arrow[r, zeromap, "0"{yshift=\labellift}]
                \arrow[d, zeromap, "0" description]
            &
            Q_3
                \arrow[d, cpertA, "\partial^Q_3" description]
            \\
            A_2
                \arrow[r, cdiff, "f_2"{yshift=\labellift}]
                \arrow[d, cpertA, "\partial^A_2" description]
            &
            Q_2
                \arrow[d, cpertA, "\partial^Q_2" description]
            \\
            A_1
                \arrow[r, cdiff, "f_1"{yshift=\labellift}]
                \arrow[d, cpertA, "\partial^A_1" description]
            &
            Q_1
                \arrow[d, zeromap, "0" description]
            \\
            A_0
                \arrow[r, zeromap, "0"{yshift=\labellift}]
            &
            0
        \end{tikzcd}
    \end{subfigure}
    \hfill
    \begin{subfigure}[b]{0.48\linewidth}
        \caption{}
        \centering
        \def\diagcolsep{4.00em}
        \def\diagrowsep{4.00em}
        \def\labellift{0.00em}
        \begin{tikzcd}[row sep=\diagrowsep, column sep=\diagcolsep]
            0
                \arrow[r, zeromap, "0"{yshift=\labellift}]
                \arrow[d, zeromap, "0" description]
            &
            Q_3
                \arrow[d, cpertA, "\hat{\partial}^Q_3" description]
            \\
            \ker(f_2)
                \arrow[r, zeromap, "0"{yshift=\labellift}]
                \arrow[d, cpertA, "\partial^A_2|_{\ker(f)}" description]
            &
            \coker(f_2)
                \arrow[d, cpertA, "\hat{\partial}^Q_2" description]
            \\
            \ker(f_1)
                \arrow[r, zeromap, "0"{yshift=\labellift}]
                \arrow[d, cpertA, "\partial^A_1|_{\ker(f)}" description]
            &
            \coker(f_1)
                \arrow[d, zeromap, "0" description]
            \\
            A_0
                \arrow[r, zeromap, "0"{yshift=\labellift}]
            &
            0
        \end{tikzcd}
    \end{subfigure}
    \caption{Double complex of the mapping cone $MC(f)_\bullet$ for the HPL.
        (a) Double complex of $MC(f)_\bullet$.
        The horizontal maps given by $f_\bullet$ (navy) form the unperturbed complex, and the boundary maps of the two quantum codes (orange) form the perturbation.
        (b) Double complex obtained by taking homology with respect to the horizontal maps.
        Here, $\hat{\partial}^Q_i$ denotes the boundary map induced by $\partial^Q_i$ on the cokernel quotient complex.}
    \label{fig:HPLMappingCone}
\end{figure}
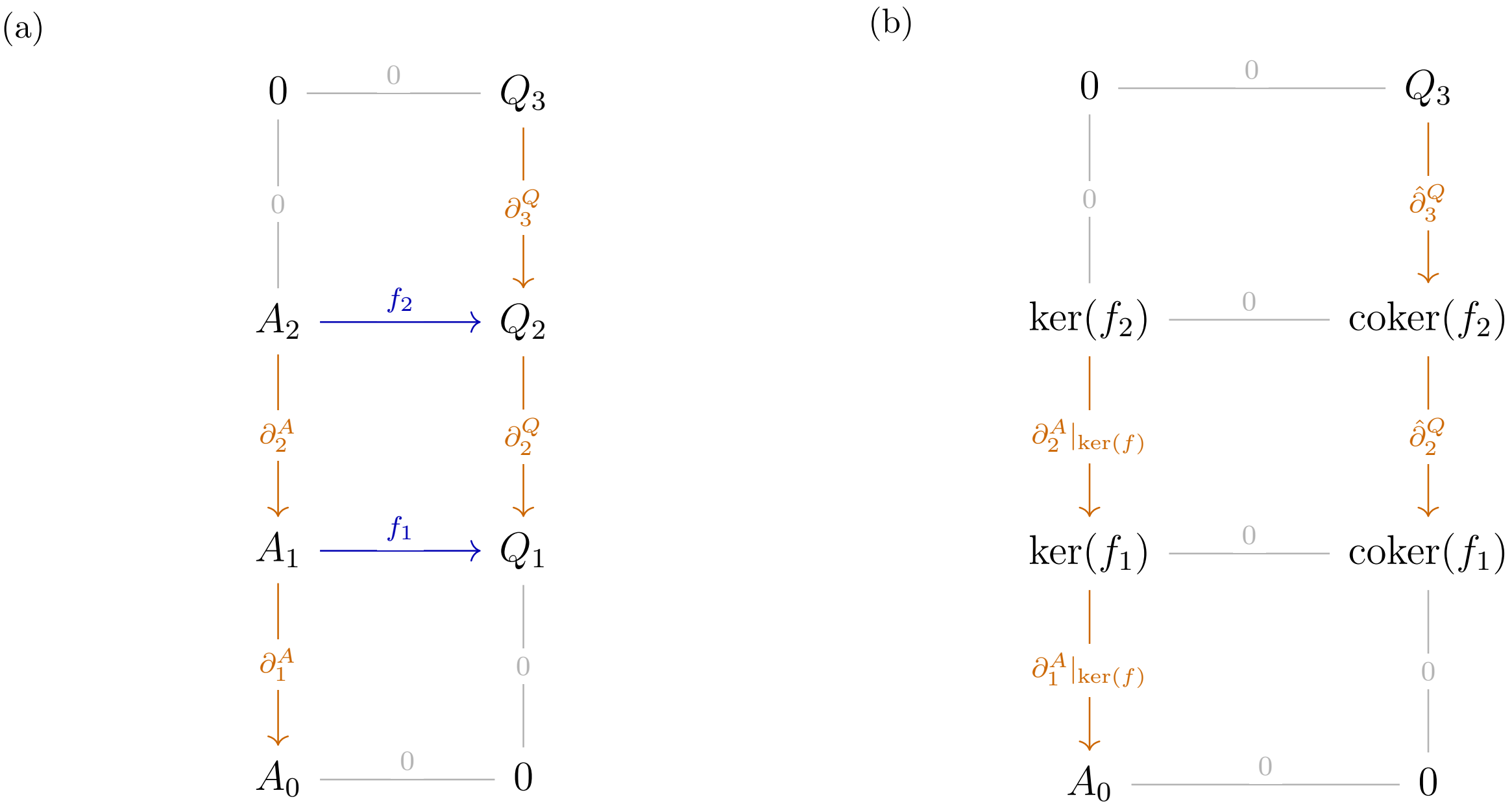

\begin{figure}[p]
    \centering
    \captionsetup[subfigure]{position=top, justification=raggedright,
                         singlelinecheck=off,
                         labelsep=none, skip=2pt}
    \begin{subfigure}{\linewidth}
        \caption{}
        \label{fig:HPLMappingConeUnpert}
        \centering
                \def\diagcolsep{8.5em}
                \def\diagrowsep{5.70em}
                \def\labellift{0em}
                \begin{tikzcd}[ampersand replacement=\&, column sep=\diagcolsep, row sep=\diagrowsep]
        		A_2 \oplus Q_3
        			\arrow[d, "{
        				\begin{pmatrix}
        					\pi^{\ker(f)}_2 & 0 \\
        					0 & \id
        				\end{pmatrix}}" description
        			, cpertA]
        			\arrow[r, "{
        				\begin{pmatrix}
        					0 & 0 \\
        					f_2 & 0
        				\end{pmatrix}}"
        			, cdiff]
        		\& A_1 \oplus Q_2
        			\arrow[d, "{
        				\begin{pmatrix}
        					\pi^{\ker(f)}_1 & 0 \\
        					0 & \pi^{\coker(f)}_2
        				\end{pmatrix}}"{description}
        			, cpertA]
        			\arrow[r, "{
        				\begin{pmatrix}
        					0 & 0 \\
        					f_1 & 0
        				\end{pmatrix}}"
        			, cdiff]
        		\& A_0 \oplus Q_1
        			\arrow[d, "{
        				\begin{pmatrix}
        					\id & 0 \\
        					0 & \pi^{\coker(f)}_1
        				\end{pmatrix}}"{description}
        			, cpertA]
        		\\
        		\ker(f_2) \oplus Q_3
        			\arrow[d, "{
        				\begin{pmatrix}
        					\iota^{\ker(f)}_2 & 0 \\
        					0 & \id
        				\end{pmatrix}}" description
        			, cpertA]
        			\arrow[r, zeromap, "0"{yshift=\labellift}]
        		\& \ker(f_1) \oplus \coker(f_2)
        			\arrow[d, "{
        				\begin{pmatrix}
        					\iota^{\ker(f)}_1 & 0 \\
        					0 & \iota^{\coker(f)}_2
        				\end{pmatrix}}"{description}
        			, cpertA]
        			\arrow[r, zeromap, "0"{yshift=\labellift}]
        		\& A_0 \oplus \coker(f_1)
        			\arrow[d, "{
        				\begin{pmatrix}
        					\id & 0 \\
        					0 & \iota^{\coker(f)}_1
        				\end{pmatrix}}"{description}
        			, cpertA]
        		\\
        		A_2 \oplus Q_3
        			\arrow[r, "{
        				\begin{pmatrix}
        					0 & 0 \\
        					f_2 & 0
        				\end{pmatrix}}"
        			, cdiff]
        		\& A_1 \oplus Q_2
        			\arrow[r, "{
        				\begin{pmatrix}
        					0 & 0 \\
        					f_1 & 0
        				\end{pmatrix}}"
        			, cdiff]
        		\& A_0 \oplus Q_1
        \end{tikzcd}
    \end{subfigure}

    \vspace{1em}

    \begin{subfigure}{\linewidth}
        \caption{}
        \label{fig:HPLMappingConePert}
        \centering
        \def\diagcolsep{8.55em}
        \def\diagrowsep{7.12em}
        \def\labellift{0.80em}
                \begin{tikzcd}[ampersand replacement=\&, column sep=\diagcolsep, row sep=\diagrowsep]
        		A_2 \oplus Q_3
        			\arrow[d, "{
        				\begin{pmatrix}
        					\pi^{\ker(f)}_2 & 0 \\
        					0 & \id
        				\end{pmatrix}}"{description, pos=0.25}
        			, cpertA]
        			\arrow[r, "{
        				\begin{pmatrix}
        					\partial^A_2 & 0 \\
        					f_2 & \partial^Q_3
        				\end{pmatrix}}"
        			, cdiff]
        		\& A_1 \oplus Q_2
        			\arrow[d, "{
        				\begin{pmatrix}
        					\pi^{\ker(f)}_1 & \pi^{\ker(f)}_1\,\partial^A_2\,h^f_2 \\
        					0 & \pi^{\coker(f)}_2
        				\end{pmatrix}}"{description, pos=0.25}
        			, cpertA]
        			\arrow[r, "{
        				\begin{pmatrix}
        					\partial^A_1 & 0 \\
        					f_1 & \partial^Q_2
        				\end{pmatrix}}"
        			, cdiff]
        		\& A_0 \oplus Q_1
        			\arrow[d, "{
        				\begin{pmatrix}
        					\id & \partial^A_1\,h^f_1 \\
        					0 & \pi^{\coker(f)}_1
        				\end{pmatrix}}"{description, pos=0.25}
        			, cpertA]
        		\\
        		\ker(f_2) \oplus Q_3
        			\arrow[d, "{
        				\begin{pmatrix}
        					\iota^{\ker(f)}_2 & h^f_2\,\partial^Q_3 \\
        					0 & \id
        				\end{pmatrix}}" description
        			, cpertA]
        			\arrow[r, "{
        				\begin{pmatrix}
        					\pi^{\ker(f)}_1\,\partial^A_2\,\iota^{\ker(f)}_2 & \pi^{\ker(f)}_1\,\partial^A_2\, h^f_2\,\partial^Q_3 \\
        					0 & \pi^{\coker(f)}_2\,\partial^Q_3
        				\end{pmatrix}}"{yshift=\labellift}
        			, cdiff]
        		\& \ker(f_1) \oplus \coker(f_2)
        			\arrow[d, "{
        				\begin{pmatrix}
        					\iota^{\ker(f)}_1 & h^f_1\,\partial^Q_2 \,\iota^{\coker(f)}_2 \\
        					0 & \iota^{\coker(f)}_2
        				\end{pmatrix}}"{description}
        			, cpertA]
        			\arrow[r, "{
        				\begin{pmatrix}
        					\partial^A_1\,\iota^{\ker(f)}_1 & \partial^A_1\,h^f_1\,\partial^Q_2\,\iota^{\coker(f)}_2 \\
        					0 & \pi^{\coker(f)}_1\,\partial^Q_2\,\iota^{\coker(f)}_2
        				\end{pmatrix}}"{yshift=\labellift}
        			, cdiff]
        		\& A_0 \oplus \coker(f_1)
        			\arrow[d, "{
        				\begin{pmatrix}
        					\id & 0 \\
        					0 & \iota^{\coker(f)}_1
        				\end{pmatrix}}"{description}
        			, cpertA]
        		\\
        		A_2 \oplus Q_3
        			\arrow[r, "{
        				\begin{pmatrix}
        					\partial^A_2 & 0 \\
        					f_2 & \partial^Q_3
        				\end{pmatrix}}"
        			, cdiff]
        		\& A_1 \oplus Q_2
        			\arrow[r, "{
        				\begin{pmatrix}
        					\partial^A_1 & 0 \\
        					f_1 & \partial^Q_2
        				\end{pmatrix}}"
        			, cdiff]
        		\& A_0 \oplus Q_1
        \end{tikzcd}
    \end{subfigure}
    \caption{HPL data for the homotopy equivalence between $MC(f)_\bullet$ and $\ker(f)[-1]_\bullet \oplus \coker(f)_\bullet$.
        (a) Chain maps and boundary maps of the unperturbed total complexes of the double complexes in \Cref{fig:HPLMappingCone}, which are the input of the HPL.
        (b) Chain maps and boundary maps of the perturbed total complexes obtained from the HPL.
        Compositions in the matrix entries are written without $\circ$.}
    \label{fig:HPLMappingConeTotal}
\end{figure}
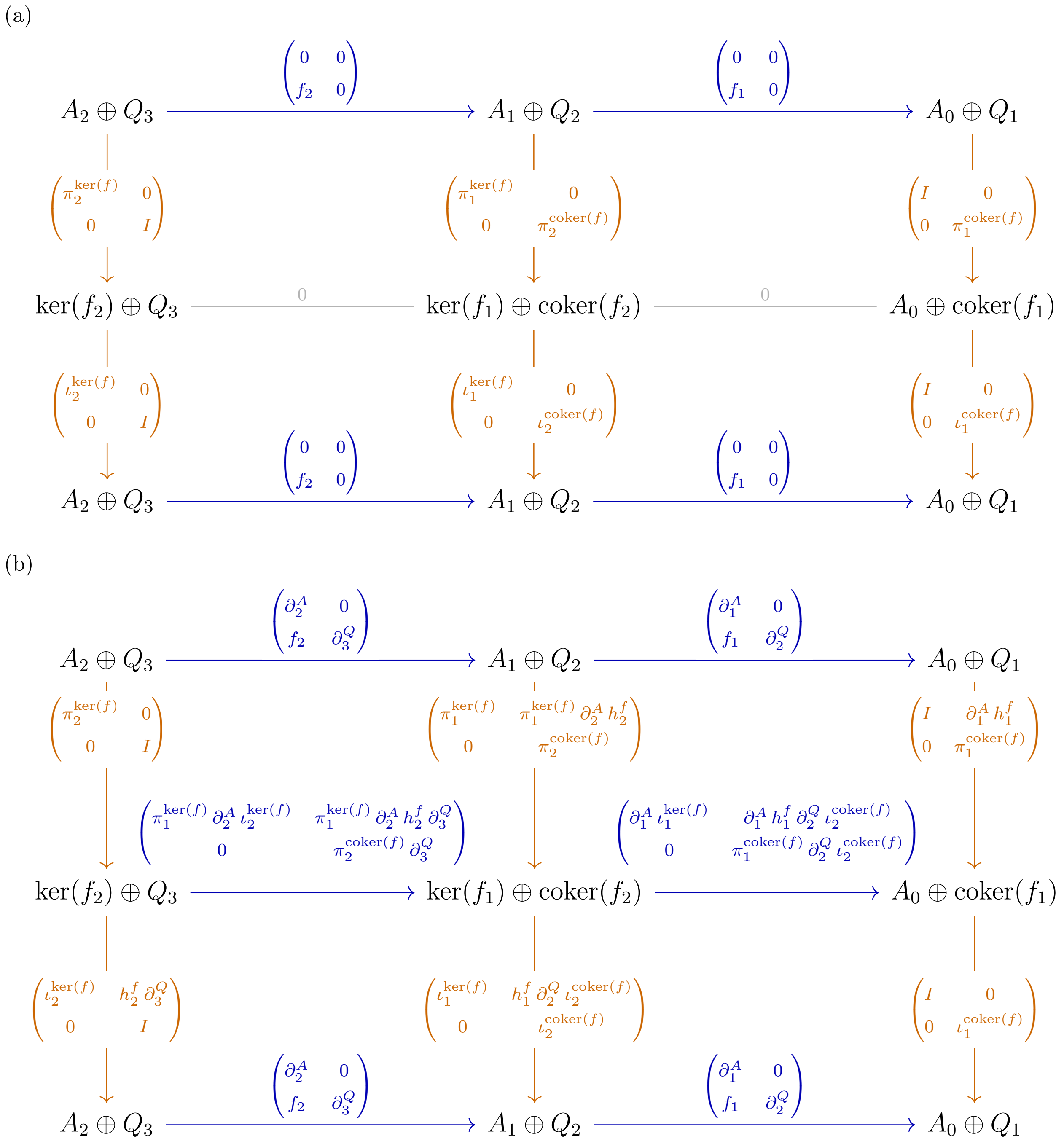

\begin{prop}
    \label{prop:MCkercoker}
    Suppose the maps $f_j \colon A_j \to Q_j$ form a chain map $f_\bullet \colon A_\bullet \to Q_\bullet$ for $j=1,2$ (see \Cref{fig:HPLMappingCone}) and let
    \begin{align*}
        \pi^{\ker(f)}_j &\colon A_j \to \ker(f_j) \\
        \iota^{\ker(f)}_j &\colon \ker(f_j) \to A_j \\
        \pi^{\coker(f)}_j &\colon Q_j \to \coker(f_j) \\
        \iota^{\coker(f)}_j &\colon \coker(f_j) \to Q_j \\
        h^f_j &\colon Q_j \to A_j
    \end{align*}
    denote the maps obtained from applying \Cref{thm:retractComplexofVS} to each $f_j$ when viewed as a complex.
    Consider the complex $\ker(f)[-1]_\bullet \oplus \coker(f)_\bullet$ with boundary maps
    \begin{align*}
        \partial'_i &\colon (\ker(f)[-1]_\bullet \oplus \coker(f)_\bullet)_i \to (\ker(f)[-1]_\bullet \oplus \coker(f)_\bullet)_{i-1} \\
            \partial'_3 &=  \begin{pmatrix}
            					\pi^{\ker(f)}_1 \circ \partial^A_2 \circ \iota^{\ker(f)}_2 & \pi^{\ker(f)}_1 \circ \partial^A_2 \circ h^f_2 \circ \partial^Q_3 \\
            					0 & \pi^{\coker(f)}_2 \circ \partial^Q_3
        				    \end{pmatrix}\\
            \partial'_2 &=  \begin{pmatrix}
            					\partial^A_1 \circ \iota^{\ker(f)}_1 & \partial^A_1 \circ h^f_1 \circ \partial^Q_2 \circ \iota^{\coker(f)}_2 \\
            					0 & \pi^{\coker(f)}_1 \circ \partial^Q_2 \circ \iota^{\coker(f)}_2
        				    \end{pmatrix}.
        \end{align*}
    Then it is a special deformation retract of $MC(f)_\bullet$ with the following data (see \Cref{fig:HPLMappingConeTotal}):
        \begin{itemize}
        \item $\pi'_\bullet \colon MC(f)_\bullet \to \ker(f)[-1]_\bullet \oplus \coker(f)_\bullet$, where
            \begin{align*}
                \pi'_3 &=  \begin{pmatrix}
                           \pi^{\ker(f)}_2 & 0 \\
                            0 & \id
                        \end{pmatrix} \\
                \pi'_2 &=  \begin{pmatrix}
                            \pi^{\ker(f)}_1 & \pi^{\ker(f)}_1 \circ \partial^A_{2} \circ h^f_2 \\ 0 & \pi^{\coker(f)}_2
                        \end{pmatrix} \\
                \pi'_1 &=  \begin{pmatrix}
                           \id & \partial^A_1 \circ h^f_1 \\
                            0 & \pi^{\coker(f)}_1
                        \end{pmatrix}
            \end{align*}
        \item $\iota'_\bullet \colon \ker(f)[-1]_\bullet \oplus \coker(f)_\bullet \to MC(f)_\bullet$, where
            \begin{align*}
                \iota'_3 &=  \begin{pmatrix}
                           \iota^{\ker(f)}_2 & h^f_2 \circ \partial^Q_3 \\
                            0 & \id
                        \end{pmatrix} \\
                \iota'_2 &=  \begin{pmatrix}
                           \iota^{\ker(f)}_1 & h^f_1 \circ \partial_2^Q \circ \iota^{\coker(f)}_2 \\
                            0 & \iota^{\coker(f)}_2
                        \end{pmatrix} \\
                \iota'_1 &=  \begin{pmatrix}
                           \id & 0 \\
                            0 & \iota^{\coker(f)}_1
                        \end{pmatrix}
            \end{align*}
        \item The homotopy maps $h'_i \colon MC(f)_i \to MC(f)_{i+1}$, where
            \begin{align*}
                h'_2 &=  \begin{pmatrix}
                            0 & h^f_2 \\
                            0 & 0
                        \end{pmatrix} \\
                h'_1 &=
                \begin{pmatrix}
                    0 & h^f_1 \\
                    0 & 0
                \end{pmatrix}
            \end{align*}
    \end{itemize}
\end{prop}

\begin{proof}
    We start with the unperturbed complexes $(MC(f)_\bullet,f_i)$ and
    \[
        (\ker(f)[-1]_\bullet \oplus \coker(f)_\bullet, 0),
    \]
    where their boundary maps are induced by the horizontal ones shown in \Cref{fig:HPLMappingCone}.
    It can be shown that
    \[
        (\ker(f)[-1]_\bullet \oplus \coker(f)_\bullet, 0, \pi_\bullet, \iota_\bullet, h)
    \]
    is a special deformation retract of $(MC(f)_\bullet,f_i)$ under the data shown in \Cref{fig:HPLMappingConeUnpert}.

    We then add the perturbation given by the boundary maps shown in orange in \Cref{fig:HPLMappingCone} to $(MC(f)_\bullet,f_i)$ to get $(MC(f)_\bullet, \partial^{MC(f)}_\bullet)$ (see \Cref{dfn:mappingcone}).
    To determine the boundary map on $\ker(f)[-1]_\bullet \oplus \coker(f)_\bullet$ so that it is a deformation retract of $MC(f)_\bullet$, we directly compute from \Cref{thm:HPL} the maps
    \begin{align*}
        \Sigma_i &\colon MC(f)_i \to MC(f)_{i-1} \\
        \Sigma_3 &=
            \begin{pmatrix}
            	\partial^A_{2} & \partial^A_{2} \circ h^f_2 \circ \partial^Q_3 \\
            	0 & \partial^Q_3
            \end{pmatrix} \\
        \Sigma_2 &=
        \begin{pmatrix}
        	\partial^A_{1} & \partial^A_{1}\circ h^f_1 \circ \partial^Q_2 \\
        	0 & \partial^Q_2
        \end{pmatrix}.
    \end{align*}
   Direct computation then gives that
   \[
       (\ker(f)[-1]_\bullet \oplus \coker(f)_\bullet, \partial'_i, \pi'_\bullet, \iota'_\bullet, h')
   \]
   as given in the proposition statement and shown in \Cref{fig:HPLMappingConePert} is a special deformation retract of $(MC(f)_\bullet, \partial^{MC(f)}_\bullet)$.
\end{proof}

A simple corollary of \Cref{prop:MCkercoker} is as follows:

\begin{cor}
    With notation as in \Cref{prop:MCkercoker}, suppose $f_\bullet$ is injective.
    Then $MC(f)_\bullet \sim \coker(f)_\bullet$.
\end{cor}

\begin{proof}
    The complex $\ker(f)[-1]_\bullet$ is the zero complex if $f_\bullet$ is injective.
    The required homotopy equivalence can be obtained from \Cref{prop:MCkercoker} by setting $\pi^{\ker(f)}_i = \iota^{\ker(f)}_i = 0$.
\end{proof}

\subsection{Height-2 Mapping Cone}
\label{sec:height2cone}

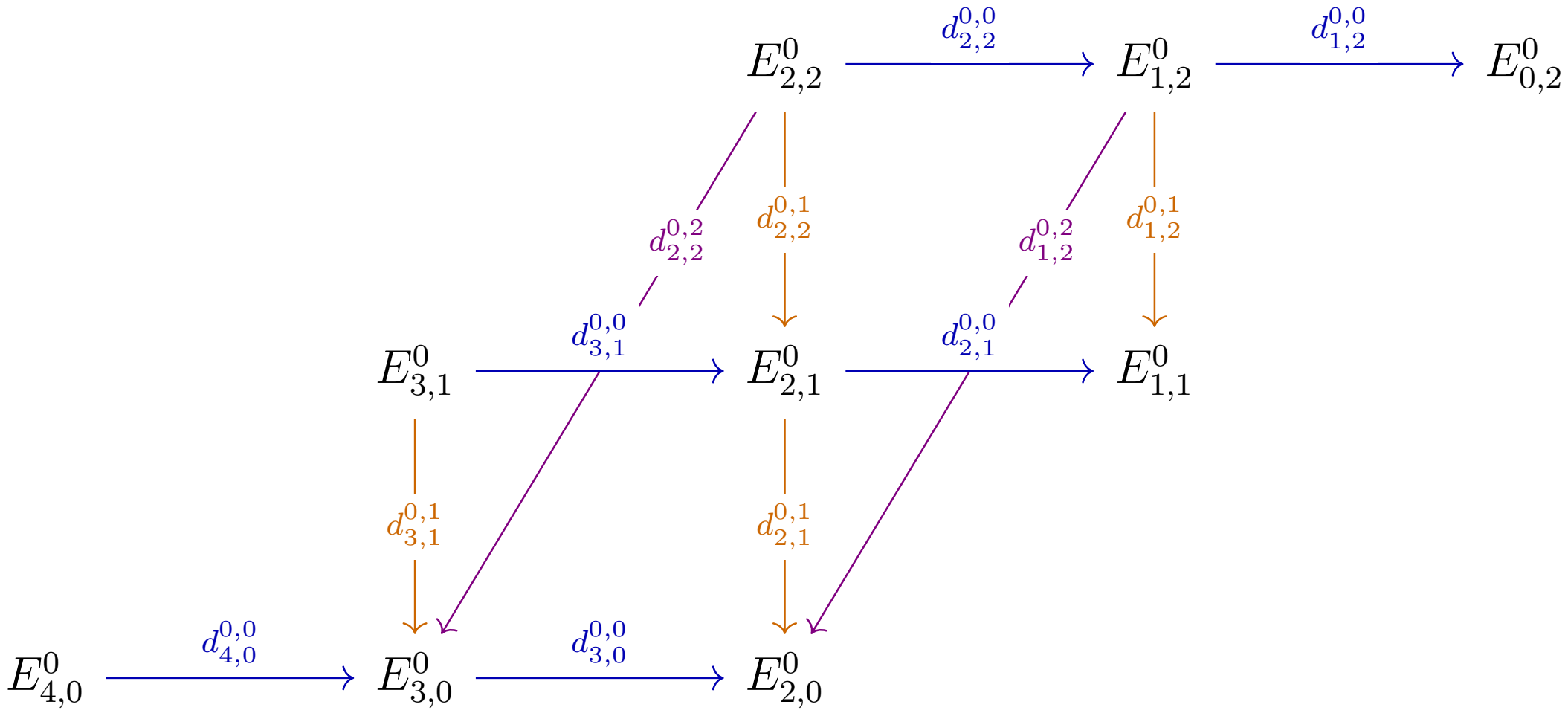
\begin{figure}[!htb]
    \centering
    \def\diagcolsep{5.38em}
    \def\diagrowsep{4.67em}
    \def\labellift{0.00em}
    \begin{tikzcd}[column sep=\diagcolsep, row sep=\diagrowsep]
        &
        &
        E^0_{2,2}
            \arrow[from=1-3, to=3-2, cpertB, "d^{0,2}_{2,2}" {description, pos=0.25}]
            \arrow[from=1-4, to=3-3, cpertB, "d^{0,2}_{1,2}" {description, pos=0.25}]
            \arrow[from=1-3, to=1-4, cdiff, "d^{0,0}_{2,2}"{yshift=\labellift}]
            \arrow[from=1-4, to=1-5, cdiff, "d^{0,0}_{1,2}"{yshift=\labellift}]
            \arrow[from=2-2, to=2-3, cdiff, "d^{0,0}_{3,1}"{yshift=\labellift}]
            \arrow[from=2-3, to=2-4, cdiff, "d^{0,0}_{2,1}"{yshift=\labellift}]
            \arrow[from=3-1, to=3-2, cdiff, "d^{0,0}_{4,0}"{yshift=\labellift}]
            \arrow[from=3-2, to=3-3, cdiff, "d^{0,0}_{3,0}"{yshift=\labellift}]
            \arrow[from=1-3, to=2-3, cpertA, "d^{0,1}_{2,2}" description]
            \arrow[from=1-4, to=2-4, cpertA, "d^{0,1}_{1,2}" description]
            \arrow[from=2-2, to=3-2, cpertA, "d^{0,1}_{3,1}" description]
            \arrow[from=2-3, to=3-3, cpertA, "d^{0,1}_{2,1}" description]
        &
        E^0_{1,2}
        &
        E^0_{0,2}
        \\
        &
        E^0_{3,1}
        &
        E^0_{2,1}
        &
        E^0_{1,1}
        &
        \\
        E^0_{4,0}
        &
        E^0_{3,0}
        &
        E^0_{2,0}
        &
        &
    \end{tikzcd}
    \caption{$E^0$ page of the height-2 mapping cone.
        The unperturbed boundary maps are shown in navy, and the perturbation in orange (first order) and violet (second order).
        The perturbation maps are not necessarily boundary maps but satisfy the conditions of \Cref{sec:doubcomps&SS}.}
    \label{fig:height2coneOriginal}
\end{figure}

We now examine the case of the height-2 mapping cone, whose $E^0$ page is shown in \Cref{fig:height2coneOriginal}, considered in Ref.~\cite{yuan2025unified}.
Note that unlike in the previous situations, we do not assume here that the non-horizontal maps depicted there form boundary maps.
Instead, we require that the three conditions outlined in \Cref{sec:doubcomps&SS} hold.

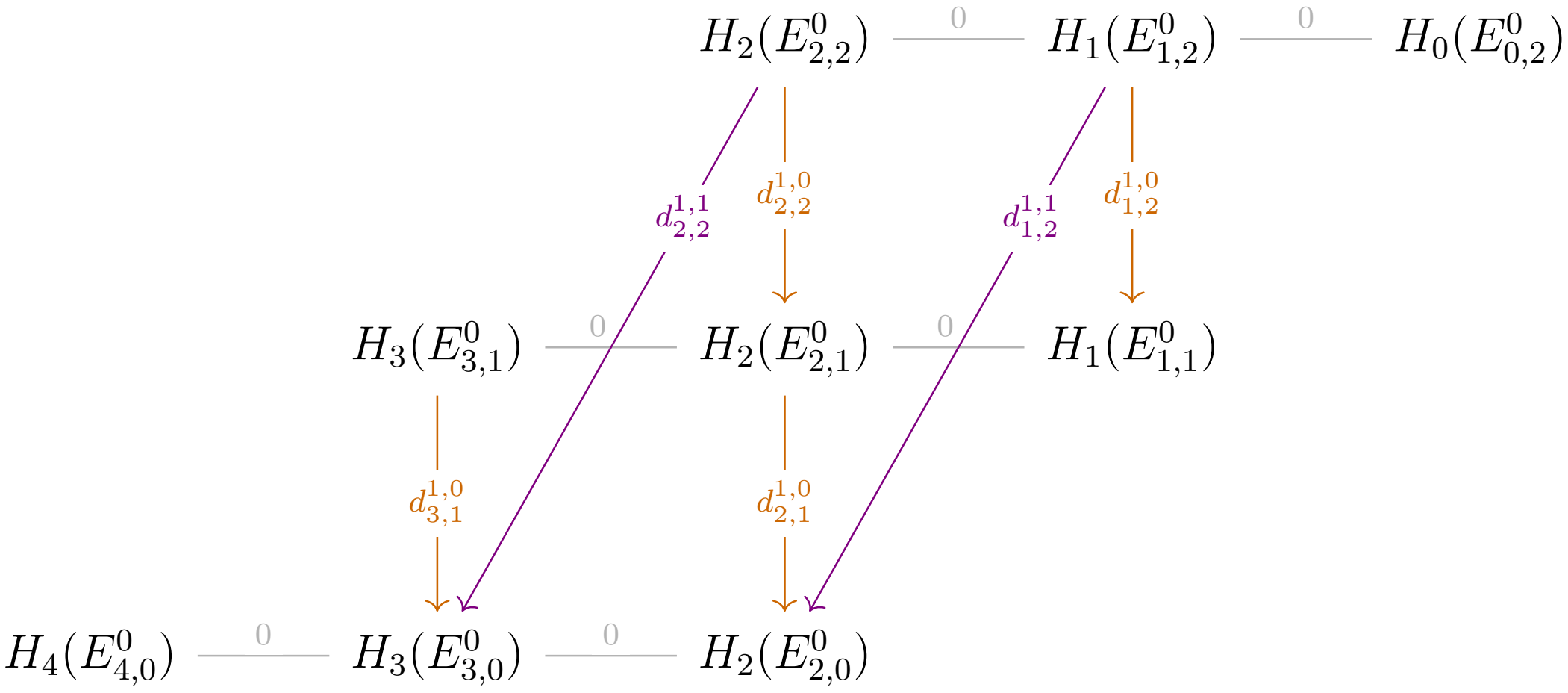
\begin{figure}[!htb]
    \centering
    \def\diagcolsep{2.86em}
    \def\diagrowsep{4.67em}
    \def\labellift{0.00em}
    \begin{tikzcd}[column sep=\diagcolsep, row sep=\diagrowsep]
        &
        &
        H_{2}(E^0_{2,2})
            \arrow[from=1-3, to=1-4, zeromap, "0"{yshift=\labellift}]
            \arrow[from=1-4, to=1-5, zeromap, "0"{yshift=\labellift}]
            \arrow[from=2-2, to=2-3, zeromap, "0"{pos=0.4,yshift=\labellift}]
            \arrow[from=2-3, to=2-4, zeromap, "0"{pos=0.4,yshift=\labellift}]
            \arrow[from=3-1, to=3-2, zeromap, "0"{yshift=\labellift}]
            \arrow[from=3-2, to=3-3, zeromap, "0"{yshift=\labellift}]
            \arrow[from=1-3, to=3-2, cpertB, "d^{1,1}_{2,2}" {description, pos=0.25}]
            \arrow[from=1-4, to=3-3, cpertB, "d^{1,1}_{1,2}" {description, pos=0.25}]
            \arrow[from=1-3, to=2-3, cpertA, "d^{1,0}_{2,2}" description]
            \arrow[from=1-4, to=2-4, cpertA, "d^{1,0}_{1,2}" description]
            \arrow[from=2-2, to=3-2, cpertA, "d^{1,0}_{3,1}" description]
            \arrow[from=2-3, to=3-3, cpertA, "d^{1,0}_{2,1}" description]
        &
        H_{1}(E^0_{1,2})
        &
        H_{0}(E^0_{0,2})
        \\
        &
        H_{3}(E^0_{3,1})
        &
        H_{2}(E^0_{2,1})
        &
        H_{1}(E^0_{1,1})
        &
        \\
        H_{4}(E^0_{4,0})
        &
        H_{3}(E^0_{3,0})
        &
        H_{2}(E^0_{2,0})
        &
        &
    \end{tikzcd}
    \caption{$E^1$ page of the height-2 mapping cone, obtained from \Cref{fig:height2coneOriginal} by taking homology with respect to the horizontal (navy) boundary maps.
        The remaining perturbation maps are shown in orange (first order) and violet (second order).}
    \label{fig:height2coneHomology}
\end{figure}

As the procedure for applying the HPL follows the same logic as the preceding cases, we directly state the relevant data from \Cref{thm:HPL}.
We also use the following notation for the maps given by applying \Cref{thm:retractComplexofVS} to the rows of \Cref{fig:height2coneOriginal}:
\begin{align*}
    \iota_{j,k} &\colon H_j(E^0_{j,k}) \to E^0_{j,k} \\
    \pi_{j,k} &\colon E^0_{j,k} \to H_j(E^0_{j,k}) \\
    h_{j,k} &\colon E^0_{j,k} \to E^0_{j+1,k}.
\end{align*}

\textbf{Data from the Homological Perturbation Lemma}:
\begin{itemize}
    \item $\Sigma_j \colon \mathrm{Tot}(E^0)_j \to \mathrm{Tot}(E^0)_{j-1}$
        \begin{align*}
            \Sigma_4 &=
                    \begin{pmatrix}
                    	0 & 0 & 0 \\
                    	d^{0,1}_{2, 2} & 0 & 0 \\
                    	d^{0,2}_{2, 2} + d^{0,1}_{3, 1}\,h_{2, 1}\,d^{0,1}_{2, 2} & d^{0,1}_{3, 1} & 0
                    \end{pmatrix} \\[1em]
            \Sigma_3 &=
                    \begin{pmatrix}
                    	0 & 0 & 0 \\
                    	d^{0,1}_{1, 2} & 0 & 0 \\
                    	d^{0,2}_{1, 2} + d^{0,1}_{2, 1}\,h_{1, 1}\,d^{0,1}_{1, 2} & d^{0,1}_{2, 1} & 0
                    \end{pmatrix}
        \end{align*}
    \item $\partial^\prime_j \colon \mathrm{Tot}(H(E^0))_j \to \mathrm{Tot}(H(E^0))_{j-1}$
        \begin{align*}
            \partial^\prime_4 &=
                 \begin{pmatrix}
					0 & 0 & 0 \\
					\pi_{2, 1}\,d^{0,1}_{2, 2}\,\iota_{2, 2} & 0 & 0 \\
					\pi_{3, 0}\,(d^{0,2}_{2, 2} + d^{0,1}_{3, 1}\,h_{2, 1}\,d^{0,1}_{2, 2})\,\iota_{2, 2} & \pi_{3, 0}\,d^{0,1}_{3, 1}\,\iota_{3, 1} & 0
				\end{pmatrix} \\[1em]
            \partial^\prime_3 &=
                 \begin{pmatrix}
					0 & 0 & 0 \\
					\pi_{1, 1}\,d^{0,1}_{1, 2}\,\iota_{1, 2} & 0 & 0 \\
					\pi_{2, 0}\,(d^{0,2}_{1, 2} + d^{0,1}_{2, 1}\,h_{1, 1}\,d^{0,1}_{1, 2})\,\iota_{1, 2} & \pi_{2, 0}\,d^{0,1}_{2, 1}\,\iota_{2, 1} & 0
				\end{pmatrix}
        \end{align*}
	\item $\pi'_j \colon \mathrm{Tot}(E^0)_j \to \mathrm{Tot}(H(E^0))_j$
        \begin{align*}
            \pi^\prime_4 &=
                    \begin{pmatrix}
                        \pi_{2, 2} & 0 & 0 \\
                        0 & \pi_{3, 1} & 0 \\
                        0 & 0 & \pi_{4, 0}
                    \end{pmatrix} 
        \end{align*}
        \begin{align*}
            \pi^\prime_3 &=
              \begin{pmatrix}
                \pi_{1, 2} & 0 & 0 \\
                \pi_{2, 1} \circ d^{0,1}_{2, 2} \circ h_{1, 2} & \pi_{2, 1} & 0 \\
                \pi_{3, 0} \circ (d^{0,2}_{2, 2} + d^{0,1}_{3, 1} \circ h_{2, 1} \circ d^{0,1}_{2, 2}) \circ h_{1, 2} & \pi_{3, 0} \circ d^{0,1}_{3, 1} \circ h_{2, 1} & \pi_{3, 0}
            \end{pmatrix} 
        \end{align*}
        \begin{align*}
            \pi^\prime_2 &=
              \begin{pmatrix}
                \pi_{0, 2} & 0 & 0 \\
                \pi_{1, 1} \circ d^{0,1}_{1, 2} \circ h_{0, 2} & \pi_{1, 1} & 0 \\
                \pi_{2, 0} \circ (d^{0,2}_{1, 2} + d^{0,1}_{2, 1} \circ h_{1, 1} \circ d^{0,1}_{1, 2}) \circ h_{0, 2} & \pi_{2, 0} \circ d^{0,1}_{2, 1} \circ h_{1, 1} & \pi_{2, 0}
            \end{pmatrix}
        \end{align*}
	\item $\iota^\prime_j \colon \mathrm{Tot}(H(E^0))_j \to \mathrm{Tot}(E^0)_j$
        \begin{align*}
            \iota^\prime_4 &=
              \begin{pmatrix}
                \iota_{2, 2} & 0 & 0 \\
                h_{2, 1} \circ d^{0,1}_{2, 2} \circ \iota_{2, 2} & \iota_{3, 1} & 0 \\
                h_{3, 0} \circ (d^{0,2}_{2, 2} + d^{0,1}_{3, 1} \circ h_{2, 1} \circ d^{0,1}_{2, 2}) \circ \iota_{2, 2} & h_{3, 0} \circ d^{0,1}_{3, 1} \circ \iota_{3, 1} & \iota_{4, 0} \end{pmatrix} \\[1em]
            \iota^\prime_3 &=
              \begin{pmatrix}
                    \iota_{1, 2} & 0 & 0 \\
                    h_{1, 1} \circ d^{0,1}_{1, 2} \circ \iota_{1, 2} & \iota_{2, 1} & 0 \\
                    h_{2, 0} \circ (d^{0,2}_{1, 2} + d^{0,1}_{2, 1} \circ h_{1, 1} \circ d^{0,1}_{1, 2}) \circ \iota_{1, 2} & h_{2, 0} \circ d^{0,1}_{2, 1} \circ \iota_{2, 1} & \iota_{3, 0}
                \end{pmatrix} \\[1em]
            \iota^\prime_2 &=
              \begin{pmatrix}
                    \iota_{0, 2} & 0 & 0 \\
                    0 & \iota_{1, 1} & 0 \\
                    0 & 0 & \iota_{2, 0}
                \end{pmatrix}
        \end{align*}
	\item $h^\prime_j \colon \mathrm{Tot}(E^0)_j \to \mathrm{Tot}(E^0)_{j+1}$
        \begin{align*}
            h^\prime_3 &=
              \begin{pmatrix}
                h_{1, 2} & 0 & 0 \\
                h_{2, 1} \circ d^{0,1}_{2, 2} \circ h_{1, 2} & h_{2, 1} & 0 \\
                h_{3, 0} \circ (d^{0,2}_{2, 2} + d^{0,1}_{3, 1} \circ h_{2, 1} \circ d^{0,1}_{2, 2}) \circ h_{1, 2} & h_{3, 0} \circ d^{0,1}_{3, 1} \circ h_{2, 1} & h_{3, 0}
            \end{pmatrix} \\[1em]
            h^\prime_2 &=
                \begin{pmatrix}
                    h_{0, 2} & 0 & 0 \\
                    h_{1, 1} \circ d^{0,1}_{1, 2} \circ h_{0, 2} & h_{1, 1} & 0 \\
                    h_{2, 0} \circ (d^{0,2}_{1, 2} + d^{0,1}_{2, 1} \circ h_{1, 1} \circ d^{0,1}_{1, 2}) \circ h_{0, 2} & h_{2, 0} \circ d^{0,1}_{2, 1} \circ h_{1, 1} & h_{2, 0}
                \end{pmatrix}
        \end{align*}
\end{itemize}

The framework in Ref.~\cite{yuan2025unified} mainly deals with the case of a regular height-2 mapping cone, i.e., one where the only non-zero homology groups are the $H_2$ ones in \Cref{fig:height2coneHomology}.
This case can be easily recovered from the equations above by setting the appropriate maps $\iota_{j,k},\pi_{j,k},h_{j,k}$ to zero.
While we were also able to obtain an explicit deformation retract for the height-3 cone, we omit it here because we do not directly apply it.
We leave for future investigation the question of whether there are concrete QEC applications for deformation retracts of the height-$n$ cone when $n > 2$.

\section{Toric Code Lattices as Height-2 Mapping Cones}
\label{sec:CellTCH2cone}

In \Cref{subsec:TriangTCandSquareTC}, we show that the toric code defined on a triangular lattice, $\tortri$, forms a regular height-2 mapping cone with the square-lattice toric code, $\torsq$, as its embedded code.
In \Cref{subsec:HoneyTCandSquareTC}, we show that the toric code defined on the honeycomb lattice, $\torhon$, forms a regular height-2 mapping cone with $\torsq$ as its embedded code.

Note that while the complexes here involve $R$-modules for the ring $R$ defined in \Cref{subsec:TriangTCandSquareTC}, we interpret these as complexes of finite-dimensional $\bbF_2$-vector spaces using the isomorphism $R \cong \bbF_2^{\ell_x\ell_y}$ and the identification of $x,y$ in the boundary maps with binary circulant matrices~\cite{Bravyi_2024} before applying our decoding framework.

\subsection{Homotopy Equivalence Between the  Triangular- and Square-Lattice Toric Codes}
\label{subsec:TriangTCandSquareTC}

\begin{figure}[h]
    \captionsetup[subfigure]{position=top, justification=raggedright,
                         singlelinecheck=off,
                         labelsep=none, skip=2pt}
\centering
    \begin{subfigure}[b]{0.48\linewidth}
        \caption{}
        \label{fig:triangularTCunitcell}
        \centering
        \begin{tikzpicture}[scale=2]
        \foreach \y in {0,1}{
            \draw[graybond] (-0.5,\y) -- (1.5,\y);
        }
        \foreach \x in {0,1}{
            \draw[graybond] (\x,-0.5) -- (\x,1.5);
        }
        \fill[fillgray] (0,0) -- (1,0) -- (0,1) -- cycle;
        \node at (3/10,3/10) {1};
        \fill[fillgray] (1,0) -- (0,1) -- (1,1) -- cycle;
        \node at (3/4,3/4) {2};
        \draw[edgelabel, thick] (0,0) -- (0,1) node[midway, blackedgelabel] {2}; 
        \draw[edgelabel, thick] (1,0) -- (0,1) node[midway, blackedgelabel] {3}; 
        \draw[edgelabel, thick] (0,0) -- (1,0) node[midway, blackedgelabel] {1}; 

        \node[blacklabelednode] at (0,0) {1};
    \end{tikzpicture}
    \end{subfigure}
\hfill
%
    \begin{subfigure}[b]{0.48\linewidth}
        \caption{}
        \label{fig:squareTCunitcell}
        \centering
        \begin{tikzpicture}[scale=2]
            \foreach \y in {0,1}{
                \draw[graybond] (-0.5,\y) -- (1.5,\y);
            }
            \foreach \x in {0,1}{
                \draw[graybond] (\x,-0.5) -- (\x,1.5);
            }
            \fill[fillgray] (0,0) -- (1,0) -- (1,1) -- (0,1) --cycle;
            \node at (1/2,1/2) {1};
            \draw[edgelabel, thick] (0,0) -- (0,1) node[midway, blackedgelabel] {2}; 
            \draw[edgelabel, thick] (0,0) -- (1,0) node[midway, blackedgelabel] {1}; 

            \node[blacklabelednode] at (0,0) {1};
        \end{tikzpicture}
    \end{subfigure}
    \caption{Unit cells of the triangular- and square-lattice toric codes.
        (a) Unit cell of $\tortri$: one vertex (black dot, bottom left), three edges (qubits) numbered $1$ to $3$, and two triangular faces numbered $1$ and $2$.
        (b) Unit cell of $\torsq$: one vertex (bottom left), two edges (qubits) numbered $1$ and $2$, and one square face.}
\end{figure}
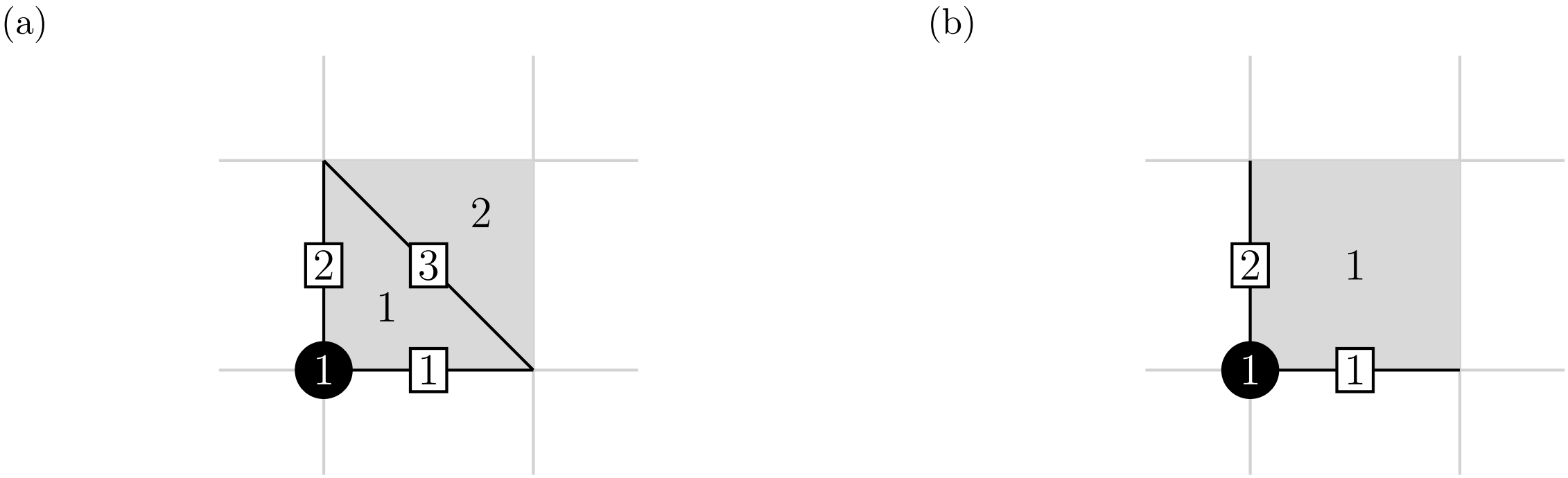

A unit cell of the triangular-lattice toric code contains one vertex, three edges, and two faces.
Qubits correspond to its edges, stabilizers to the boundaries of its faces, and syndromes to the boundaries of its edges.
Edges and faces are numbered according to the convention shown in \Cref{fig:triangularTCunitcell}.
Let $R \coloneqq \frac{\bbF_2 [x^\pm, y^\pm]}{(x^{\ell_x} -1 , y^{\ell_y} -1)}$ be the Laurent polynomial ring modulo the ideal generated by $x^{\ell_x} - 1$ and $y^{\ell_y}  - 1$ for some $\ell_x,\ell_y > 0$.
Following the polynomial formalism~\cite{haah2013commuting}, each unit cell above is labeled by a monomial $x^i y^j$ in $R$, where $(i,j)$ corresponds to the position of the vertex in the bottom left of each unit cell.
Each edge and triangular face in the unit cell is also assigned this monomial label.
The structure of the entire periodic lattice shown in \Cref{fig:triangularTClattice} is determined by translating this unit cell horizontally and vertically through multiplication by $x$ and $y$, respectively.
\begin{figure}[h]
    \centering
	\begin{tikzpicture}[thick]
		\fill[fillgray] (0,0) -- (0,2) -- (2,0) -- cycle;
		\fill[fillgray] (4,2) -- (4,4) -- (2,4) -- cycle;

		\foreach \x in {0,2,4} {
			\foreach \y in {0,2,4}{
				\draw (\x,0) -- (\x,6);
				\draw (0,\y) -- (6,\y);
				\fill[black] (\x,\y) circle (2pt);
			}
		}

		\foreach \i in {0,2,4}{
			\draw (\i,0) -- (0,\i);
			\draw (\i,6) -- (6,\i);
		}

		\draw[dashed] (6,0) -- (6,6);
		\draw[dashed] (0,6) -- (6,6);

		\foreach \x in {0,2,4} {
			\foreach \y in {0,2,4}{
				\fill[white] (\x,6) circle (2pt);
				\draw (\x,6) circle (2pt);
				\fill[white] (6,\y) circle (2pt);
				\draw (6,\y) circle (2pt);
			}
		}

		\node at (1/2,1/2) {$x^iy^j$};
		\draw[edgelabel] (0,0) -- (0,2) node[midway, blackedgelabel] {$1$};
		\draw[edgelabel] (2,0) -- (0,2) node[midway, blackedgelabel] {$1$};
		\draw[edgelabel] (0,0) -- (2,0) node[midway, blackedgelabel] {$1$};

		\node at (3.25,3.55) {$x^{i+1}y^{j+1}$};
		\draw[edgelabel] (2,4) -- (4,2) node[midway, blackedgelabel] {$1$};
		\draw[edgelabel] (2,4) -- (4,4) node[midway, blackedgelabel] {$y$};
		\draw[edgelabel] (4,4) -- (4,2) node[midway, blackedgelabel] {$x$};
	\end{tikzpicture}
    \caption{Triangular lattice of $\tortri$ on the torus.
        Each translated copy of the unit cell is labeled by a monomial $x^iy^j$.
        The monomial in the box on an edge ($1$, $x$, or $y$) is the factor by which $x^iy^j$ is multiplied to obtain the label of that edge.}
	\label{fig:triangularTClattice}
\end{figure}
From this information, we can write down the chain complex in \eqref{eq:TCtriangle} representing the toric code on a triangular lattice.
The first term represents the two triangles in the unit cell, which correspond to the checks.
The second term represents the three edges in each unit cell corresponding to the qubits.
The third term represents the one vertex in each unit cell corresponding to the syndrome.
\begin{equation}
\label{eq:TCtriangle}
    \def\diagcolsep{6.5em}
    \def\diagrowsep{2.5em}
    \def\labellift{0.2em}
    \tortri_\bullet \colon
    \begin{tikzcd}[ampersand replacement=\&, column sep=\diagcolsep, row sep=\diagrowsep]
        R \oplus R
            \arrow[r, "{\begin{pmatrix}
                1 & y \\
                1 & x \\
                1 & 1
            \end{pmatrix}}"{yshift=\labellift}]
        \& R \oplus R \oplus R
            \arrow[r, "{\begin{pmatrix}
                1 + x & 1 + y & x + y
            \end{pmatrix}}"{yshift=\labellift}]
        \& R \mathrlap{.}
    \end{tikzcd}
\end{equation}
\begin{rmk}
    Consider, for example, $(x^i y^j, x^i y^j) \in R \oplus R$.
    Applying the first boundary map shown in the above complex gives the element $(x^i y^j(1+y), x^i y^j (1 +x), 0) \in R \oplus R \oplus R$.
    The first component encodes the first edge of the first triangle and the first edge of the second triangle in the unit cell of \Cref{fig:triangularTCunitcell}; the first edge of the second triangle lies in the unit cell labeled by the monomial $x^i y^{j+1}$, which explains why the first component is $x^i y^j + x^i y^{j+1}$.
    Similar logic applies to the second component.
    The third component is $0$ modulo $2$ since both triangles have edge $3$ in common.
\end{rmk}
Following similar logic, we can write down the chain complex representing the square-lattice toric code:
\begin{equation}
\label{eq:TCsquare}
    \def\diagcolsep{5.0em}
    \def\diagrowsep{2.5em}
    \def\labellift{0.2em}
    \torsq_\bullet \colon
    \begin{tikzcd}[ampersand replacement=\&, column sep=\diagcolsep, row sep=\diagrowsep]
        R
            \arrow[r, "{\begin{pmatrix}
                1 + y \\
                1 + x
            \end{pmatrix}}"{yshift=\labellift}]
        \& R \oplus R
            \arrow[r, "{\begin{pmatrix}
                1 + x & 1 + y
            \end{pmatrix}}"{yshift=\labellift}]
        \& R \mathrlap{.}
    \end{tikzcd}
\end{equation}
    
\begin{thm}
    The complex $\torsq_\bullet$ is a special deformation retract of $\tortri_\bullet$.
\end{thm}
\begin{proof}
    We first express $\tortri_\bullet$ as a height-2 mapping cone as shown in \Cref{fig:TCtriangH2cone}.
    \begin{figure}[!htb]
        \centering
        \captionsetup[subfigure]{position=top, justification=raggedright,
                             singlelinecheck=off,
                             labelsep=none, skip=2pt}
        \begin{subfigure}[b]{0.48\linewidth}
            \caption{}
            \label{fig:TCtriangH2cone}
                \centering
                \def\diagcolsep{2.68em}
                \def\diagrowsep{5.50em}
                \def\labellift{0.00em}
                \begin{tikzcd}[ampersand replacement=\&, column sep=\diagcolsep, row sep=\diagrowsep]
                    \arrow[from=1-4, to=3-3, "{\begin{pmatrix}x+y\end{pmatrix}}" {description, pos=0.3}, color=cpertB]
                    \arrow[from=2-2, to=3-2, zeromap, "0" description]
                    \arrow[from=1-4, to=2-4, zeromap, "0" description]
                    \& \&
                    R^{\oplus 2}
                      \arrow[r, "{\begin{pmatrix} 1 & 1 \end{pmatrix}}"{yshift=\labellift}, color=cdiff]
                      \arrow[d, "{\begin{pmatrix}1 & y\\ 1 & x\end{pmatrix}}" description, color=cpertA]
                    \&
                    R
                      \arrow[r, zeromap, "0"{yshift=\labellift}]
                    \&
                    0
                    \\
                    \&
                    0
                      \arrow[r, zeromap, "0"{yshift=\labellift}]
                    \&
                    R^{\oplus 2}
                      \arrow[r, zeromap, "0"{yshift=\labellift}]
                      \arrow[d, "{\begin{pmatrix}x+1 & y+1\end{pmatrix}}" description, color=cpertA]
                    \&
                    0
                    \\
                    0
                      \arrow[r, zeromap, "0"{yshift=\labellift}]
                    \&
                    0
                      \arrow[r, zeromap, "0"{yshift=\labellift}]
                    \&
                    R
                \end{tikzcd}
            \end{subfigure}
        \hfill
        \begin{subfigure}[b]{0.48\linewidth}
            \caption{}
            \label{fig:TCsquareEmbedTriang}
                \centering
                \def\diagcolsep{2.74em}
                \def\diagrowsep{5.50em}
                \def\labellift{0.00em}
                \begin{tikzcd}[ampersand replacement=\&, column sep=\diagcolsep, row sep=\diagrowsep]
                    \arrow[from=2-2, to=3-2, zeromap, "0" description]
                    \arrow[from=1-4, to=2-4, zeromap, "0" description]
                    \& \&
                    R
                      \arrow[r, zeromap, "0"{yshift=\labellift}]
                      \arrow[d, "{\begin{pmatrix}1 + y\\ 1 + x\end{pmatrix}}" description, color=cpertA]
                    \&
                    0
                      \arrow[r, zeromap, "0"{yshift=\labellift}]
                    \&
                    0
                    \\
                    \&
                    0
                      \arrow[r, zeromap, "0"{yshift=\labellift}]
                    \&
                    R^{\oplus 2}
                      \arrow[r, zeromap, "0"{yshift=\labellift}]
                      \arrow[d, "{\begin{pmatrix}x+1 & y+1\end{pmatrix}}" description, color=cpertA]
                    \&
                    0
                    \\
                    0
                      \arrow[r, zeromap, "0"{yshift=\labellift}]
                    \&
                    0
                      \arrow[r, zeromap, "0"{yshift=\labellift}]
                    \&
                    R
                \end{tikzcd}
            \end{subfigure}
        \caption{Height-2 mapping cone of the triangular-lattice toric code.
        (a) $\tortri_\bullet$ as a height-2 mapping cone.
        (b) Taking homology with respect to the horizontal (navy) boundary maps gives $\torsq_\bullet$.}
    \end{figure}
    When taking homology across the horizontal maps, note that $\ker (1,1) \cong R$.
    The induced map $R \to R^2$ is then obtained by right-multiplying the original map $R^2 \to R^2$ in \Cref{fig:TCtriangH2cone} by the embedding $\ker (1,1) \to R^2$ given by $(1,1)^T$.
    Combining these gives the complex in \Cref{fig:TCsquareEmbedTriang}.
    The required special deformation retract between these two complexes is then given by the data in \Cref{sec:height2cone} and is explicitly shown in \Cref{fig:DR-TCtriang-to-TCsq}.
\end{proof}

\begin{figure}[!htb]
    \centering
    \def\diagcolsep{9.92em}
    \def\diagrowsep{8.18em}
    \def\labellift{0.00em}
    \begin{tikzcd}[row sep=\diagrowsep, column sep=\diagcolsep, ampersand replacement=\&]
        R^{\oplus 2}
          \arrow[from=1-2, to=3-1, "{\begin{pmatrix}0&0&0\\1&0&0\end{pmatrix}}" description, pos=0.7, homot]
          \arrow[from=1-3, to=3-2, "{\begin{pmatrix}0\\0\\0\end{pmatrix}}" description, pos=0.7, homot]
          \arrow[from=1-1, to=1-2, "{\begin{pmatrix}1&1\\1&y\\1&x\end{pmatrix}}"{yshift=\labellift}, cdiff]
          \arrow[from=1-2, to=1-3, "{\begin{pmatrix}x+y&x+1&y+1\end{pmatrix}}"{yshift=\labellift}, cdiff]
          \arrow[from=2-1, to=2-2, "{\begin{pmatrix}y+1\\x+1\end{pmatrix}}"{yshift=\labellift}, cdiff]
          \arrow[from=2-2, to=2-3, "{\begin{pmatrix}x+1&y+1\end{pmatrix}}"{yshift=\labellift}, cdiff]
          \arrow[from=3-1, to=3-2, "{\begin{pmatrix}1&1\\1&y\\1&x\end{pmatrix}}"{yshift=\labellift}, cdiff]
          \arrow[from=3-2, to=3-3, "{\begin{pmatrix}x+y&x+1&y+1\end{pmatrix}}"{yshift=\labellift}, cdiff]
          \arrow[from=1-1, to=2-1, "{\begin{pmatrix}1&0\end{pmatrix}}" description, cpertA]
          \arrow[from=1-2, to=2-2, "{\begin{pmatrix}y&1&0\\x&0&1\end{pmatrix}}" description, cpertA]
          \arrow[from=1-3, to=2-3, "{\begin{pmatrix}1\end{pmatrix}}" description, cpertA]
          \arrow[from=2-1, to=3-1, "{\begin{pmatrix}1\\1\end{pmatrix}}" description, cpertA]
          \arrow[from=2-2, to=3-2, "{\begin{pmatrix}0&0\\1&0\\0&1\end{pmatrix}}" description, cpertA]
          \arrow[from=2-3, to=3-3, "{\begin{pmatrix}1\end{pmatrix}}" description, cpertA]
        \&
        R^{\oplus 3}
        \&
        R
        \\
        R
        \&
        R^{\oplus 2}
        \&
        R
        \\
        R^{\oplus 2}
        \&
        R^{\oplus 3}
        \&
        R
    \end{tikzcd}
    \caption{Special deformation retract of $\tortri_\bullet$ onto $\torsq_\bullet$ obtained from the HPL.
        The first and third rows are $\tortri_\bullet$, the second row is $\torsq_\bullet$, and the horizontal arrows are the boundary maps.
        The vertical arrows are the perturbed projection $\pi'$ from the first to the second row and the perturbed inclusion $\iota'$ from the second to the third row.
        The dashed diagonal arrows are the perturbed homotopy $h'$.}
    \label{fig:DR-TCtriang-to-TCsq}
\end{figure}

\subsection{Homotopy Equivalence Between the Honeycomb- and Square-Lattice Toric Codes}

\label{subsec:HoneyTCandSquareTC}

\begin{figure}[!h]
    \centering
	\begin{tikzpicture}

		\foreach \y in {0,2}{
			\draw[gridline] (-1,\y) -- (3,\y);
		}
		\foreach \x in {0,2}{
			\draw[gridline] (\x,-1) -- (\x,3);
		}
		\fill[fillgray] (1,0) -- (2,1) -- (3,2) -- (2,3) -- (1,2) -- (0,1) -- cycle;
		\node at (1.5,1.5) {1};

		\draw[edgelabel] (0,1) -- (1,2) node[midway, blackedgelabel] {2}; 
		\draw[edgelabel] (1,0) -- (0,1) node[midway, blackedgelabel] {3}; 
		\draw[edgelabel] (1,0) -- (2,1) node[midway, blackedgelabel] {1}; 

		\node[blacklabelednode, text=white] at (1,0) {1};   
		\node[blacklabelednode, text=white] at (0,1) {2};   
	\end{tikzpicture}
    \caption{Unit cell of the honeycomb-lattice toric code $\torhon$: two vertices, three edges (qubits), and one hexagonal face.}
	\label{fig:honeycombtoriccodeunitcell}
\end{figure}
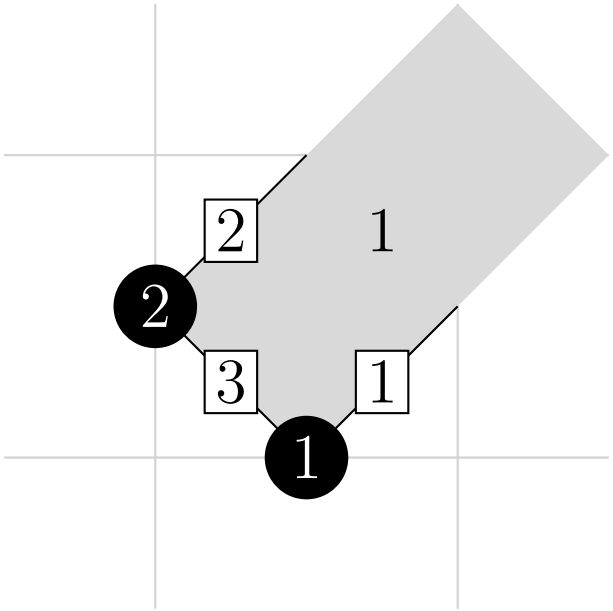

We now give a homotopy equivalence between the square- and honeycomb-lattice toric codes.
Every unit cell as shown in \Cref{fig:honeycombtoriccodeunitcell} contains one hexagonal face, three edges, and two vertices.
The edges correspond to qubits, the boundaries of the hexagonal faces to stabilizers, and the vertices to syndromes.
As in the previous section, translating this unit cell through multiplication by monomials in $R$ gives the entire periodic honeycomb lattice in \Cref{fig:honeycombtoriccodeLattice}.

\begin{figure}[htb]
    \centering
	\begin{tikzpicture}[
		scale=1,
		every node/.style={inner sep=0pt},
		node/.style={circle, fill=black, minimum size=4pt},
		onesite/.style={circle, fill=black, minimum size=4pt},
		twosite/.style={circle, fill=black, minimum size=4pt},
		threeesite/.style={circle, fill=black, minimum size=4pt},
		emptynode/.style={circle, draw=black, thick, fill=white, minimum size=5.5pt},
		onebond/.style={black, thick},
		twobond/.style={black, thick},
		threebond/.style={black, thick},
		gridline/.style={gray!35, thick},
		]

		\foreach \y in {0,2,4}{
			\draw[gridline] (-1,\y) -- (5,\y);
		}
		\foreach \x in {0,2,4}{
			\draw[gridline] (\x,-1) -- (\x,5);
		}

		\fill[fillgray] (1,0) -- (2,1) -- (3,2) -- (2,3) -- (1,2) -- (0,1) -- cycle;

		\foreach \x in {0,2}{
			\foreach \y in {0,2}{

				\draw[onebond] (\x+1,\y) -- (\x+2,\y+1); 
				\draw[twobond] (\x,\y+1) -- (\x+1,\y+2); 
				\draw[threebond] (\x+1,\y) -- (\x,\y+1); 


				\node[node] at (\x+1,\y) {};   
				\node[node] at (\x,\y+1) {};   
			}
		}

		\foreach \x in {0, 2} {
			\fill[white] (\x+1,4) circle (2pt);
			\draw (\x+1,4) circle (2pt);
		}
		\foreach \y in {0, 2} {
			\fill[white] (4,\y+1) circle (2pt);
			\draw (4,\y+1) circle (2pt);
		}

		\node at (3/2,3/2) {$x^iy^j$};
		\draw[edgelabel, thick] (1,0) -- (2,1) node[midway, blackedgelabel] {$1$};
		\draw[edgelabel, thick] (2,1) -- (3,2) node[midway, blackedgelabel] {$x$};
		\draw[edgelabel, thick] (3,2) -- (2,3) node[midway, blackedgelabel] {$xy$};
		\draw[edgelabel, thick] (2,3) -- (1,2) node[midway, blackedgelabel] {$y$};
		\draw[edgelabel, thick] (1,2) -- (0,1) node[midway, blackedgelabel] {$1$};
		\draw[edgelabel, thick] (0,1) -- (1,0) node[midway, blackedgelabel] {$1$};
	\end{tikzpicture}
    \caption{Honeycomb lattice of $\torhon$ on the torus.
        Each translated copy of the unit cell is labeled by a monomial $x^iy^j$.
        The monomial in the box on an edge ($1$, $x$, $y$, or $xy$) is the factor by which $x^iy^j$ is multiplied to obtain the label of that edge.}
	\label{fig:honeycombtoriccodeLattice}
\end{figure}

Using this, we can write the chain complex for the honeycomb-lattice toric code as follows:
\begin{equation}
\label{eq:TChoneycomb}
    \def\diagcolsep{4.5em}
    \def\diagrowsep{2.5em}
    \def\labellift{0.2em}
    \torhon_\bullet \colon
    \begin{tikzcd}[ampersand replacement=\&, column sep=\diagcolsep, row sep=\diagrowsep]
        R
            \arrow[r, "{\begin{pmatrix}
                1 + y \\
                1 + x \\
                1 + xy
            \end{pmatrix}}"{yshift=\labellift}]
        \& R \oplus R \oplus R
            \arrow[r, "{\begin{pmatrix}
                1 & y & 1 \\
                x & 1 & 1
            \end{pmatrix}}"{yshift=\labellift}]
        \& R \oplus R \mathrlap{.}
    \end{tikzcd}
\end{equation}
\begin{thm}
    The complex $\torsq_\bullet$ is a special deformation retract of $\torhon_\bullet$.
\end{thm}
\begin{proof}
    As before, we express \eqref{eq:TChoneycomb} as the height-2 mapping cone shown in \Cref{fig:honeyTCh2cone}.
    \begin{figure}[!htb]
        \centering
        \captionsetup[subfigure]{position=top, justification=raggedright,
                             singlelinecheck=off,
                             labelsep=none, skip=2pt}
        \begin{subfigure}[b]{0.48\linewidth}
            \caption{}
            \label{fig:honeyTCh2cone}
            \centering
            \def\diagcolsep{2.68em}
            \def\diagrowsep{5.50em}
            \def\labellift{0.00em}
            \begin{tikzcd}[ampersand replacement=\&, column sep=\diagcolsep, row sep=\diagrowsep]
                \arrow[from=1-3, to=3-2, start anchor=south west, "{\begin{pmatrix}xy+1\end{pmatrix}}" {description, pos=0.65}, color=cpertB]
                    \arrow[from=2-2, to=3-2, zeromap, "0" description]
                    \arrow[from=1-4, to=2-4, zeromap, "0" description]
                \& \&
                R
                  \arrow[r, zeromap, "0"{yshift=\labellift}]
                  \arrow[d, "{\begin{pmatrix}y+1\\x+1\end{pmatrix}}" description, color=cpertA]
                \&
                0
                  \arrow[r, zeromap, "0"{yshift=\labellift}]
                \&
                0
                \\
                \&
                0
                  \arrow[r, zeromap, "0"{yshift=\labellift}]
                \&
                R^{\oplus 2}
                  \arrow[r, zeromap, "0"{yshift=\labellift}]
                  \arrow[d, "{\begin{pmatrix}1&y\\x&1\end{pmatrix}}" description, color=cpertA]
                \&
                0
                \\
                0
                  \arrow[r, zeromap, "0"{yshift=\labellift}]
                \&
                R
                  \arrow[r, "{\begin{pmatrix}1\\1\end{pmatrix}}"{yshift=\labellift}, color=cdiff]
                \&
                R^{\oplus 2}
            \end{tikzcd}
        \end{subfigure}
        \hfill
        \begin{subfigure}[b]{0.48\linewidth}
            \caption{}
            \label{fig:TCsquareEmbedHC}
            \centering
            \def\diagcolsep{2.74em}
            \def\diagrowsep{5.50em}
            \def\labellift{0.00em}
            \begin{tikzcd}[ampersand replacement=\&, column sep=\diagcolsep, row sep=\diagrowsep]
                    \arrow[from=2-2, to=3-2, zeromap, "0" description]
                    \arrow[from=1-4, to=2-4, zeromap, "0" description]
                \& \&
                R
                  \arrow[r, zeromap, "0"{yshift=\labellift}]
                  \arrow[d, "{\begin{pmatrix}y+1\\x+1\end{pmatrix}}" description, color=cpertA]
                \&
                0
                  \arrow[r, zeromap, "0"{yshift=\labellift}]
                \&
                0
                \\
                \&
                0
                  \arrow[r, zeromap, "0"{yshift=\labellift}]
                \&
                R^{\oplus 2}
                  \arrow[r, zeromap, "0"{yshift=\labellift}]
                  \arrow[d, "{\begin{pmatrix}1 + x & 1+y\end{pmatrix}}" description, color=cpertA]
                \&
                0
                \\
                0
                  \arrow[r, zeromap, "0"{yshift=\labellift}]
                \&
                0
                  \arrow[r, zeromap, "0"{yshift=\labellift}]
                \&
                R
            \end{tikzcd}
        \end{subfigure}
        \caption{Height-2 mapping cone of the honeycomb-lattice toric code.
            (a) $\torhon_\bullet$ as a height-2 mapping cone.
            (b) Taking homology with respect to the horizontal (navy) boundary maps gives $\torsq_\bullet$.}
    \end{figure}
    When taking homology across the horizontal boundary maps, note that every equivalence class $[(a,b)] \in R^2/\im (1,1)$ is equivalent to $[(a+b,0)]$.
    This gives an isomorphism $R^2/\im (1,1) \to R$ given by the matrix $(1,1)$.
    Left-multiplying the original map $R^2 \to R^2$ in  \Cref{fig:honeyTCh2cone} by this matrix gives the complex shown in \Cref{fig:TCsquareEmbedHC}.
    The required special deformation retract is then given by the data in \Cref{sec:height2cone} and is explicitly shown in \Cref{fig:DR-TChoney-to-TCsq}.
\end{proof}

\begin{figure}[!htb]
    \centering
    \def\diagcolsep{10.02em}
    \def\diagrowsep{8.18em}
    \def\labellift{0.00em}
    \begin{tikzcd}[row sep=\diagrowsep, column sep=\diagcolsep, ampersand replacement=\&]
        R
          \arrow[from=1-2, to=3-1, "{\begin{pmatrix}0&0&0\end{pmatrix}}" description, pos=0.7, homot]
          \arrow[from=1-3, to=3-2, "{\begin{pmatrix}0 & 0 \\0 & 0 \\0 & 1\end{pmatrix}}" description, pos=0.7, homot]
          \arrow[from=1-1, to=1-2, "{\begin{pmatrix}1+ y \\1+x\\1+xy\end{pmatrix}}"{yshift=\labellift}, cdiff]
          \arrow[from=1-2, to=1-3, "{\begin{pmatrix}1 & y & 1 \\ x & 1 & 1\end{pmatrix}}"{yshift=\labellift}, cdiff]
          \arrow[from=2-1, to=2-2, "{\begin{pmatrix}y+1\\x+1\end{pmatrix}}"{yshift=\labellift}, cdiff]
          \arrow[from=2-2, to=2-3, "{\begin{pmatrix}x+1&y+1\end{pmatrix}}"{yshift=\labellift}, cdiff]
          \arrow[from=3-1, to=3-2, "{\begin{pmatrix}1+ y \\1+x\\1+xy\end{pmatrix}}"{yshift=\labellift}, cdiff]
          \arrow[from=3-2, to=3-3, "{\begin{pmatrix}1 & y & 1 \\ x & 1 & 1\end{pmatrix}}"{yshift=\labellift}, cdiff]
          \arrow[from=1-1, to=2-1, "{\begin{pmatrix}1 \end{pmatrix}}" description, cpertA]
          \arrow[from=1-2, to=2-2, "{\begin{pmatrix}1&0&0\\0&1&0\end{pmatrix}}" description, cpertA]
          \arrow[from=1-3, to=2-3, "{\begin{pmatrix}1 & 1 \end{pmatrix}}" description, cpertA]
          \arrow[from=2-1, to=3-1, "{\begin{pmatrix}1 \end{pmatrix}}" description, cpertA]
          \arrow[from=2-2, to=3-2, "{\begin{pmatrix}1&0\\0&1\\x&1\end{pmatrix}}" description, cpertA]
          \arrow[from=2-3, to=3-3, "{\begin{pmatrix}1 \\ 0\end{pmatrix}}" description, cpertA]
        \&
        R^{\oplus 3}
        \&
        R^{\oplus 2}
        \\
        R
        \&
        R^{\oplus 2}
        \&
        R
        \\
        R
        \&
        R^{\oplus 3}
        \&
        R^{\oplus 2}
    \end{tikzcd}
    \caption{Special deformation retract of $\torhon_\bullet$ onto $\torsq_\bullet$ obtained from the HPL.
        The first and third rows are $\torhon_\bullet$, the second row is $\torsq_\bullet$, and the horizontal arrows are the boundary maps.
        The vertical arrows are the perturbed projection $\pi'$ from the first to the second row and the perturbed inclusion $\iota'$ from the second to the third row.
        The dashed diagonal arrows are the perturbed homotopy $h'$.}
    \label{fig:DR-TChoney-to-TCsq}
\end{figure}

\subsection{Decoding Results for the Honeycomb-Lattice Toric Code}
\label{sec:honeycomb-numerics}

\begin{figure}[!htb]
    \centering
    \captionsetup[subfigure]{position=top, justification=raggedright,
                         singlelinecheck=off,
                         labelsep=none, skip=2pt}
    \begin{subfigure}[t]{0.49\linewidth}
        \caption{}
        \label{fig:tessellations-hon-sq}
        \includegraphics[trim=0 0 12 0]{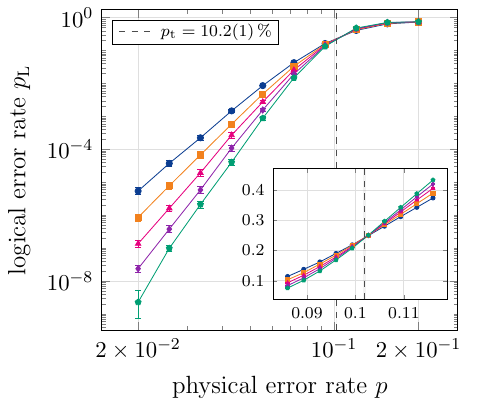}
    \end{subfigure}\hfill
    \begin{subfigure}[t]{0.49\linewidth}
        \caption{}
        \label{fig:tessellations-sq-hon}
        \includegraphics[trim=0 0 12 0]{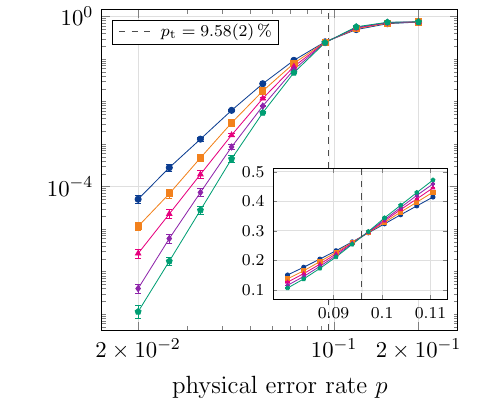}
    \end{subfigure}

    \medskip
    \includegraphics{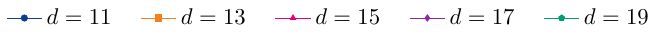}
    \caption{
        Threshold simulations of the honeycomb- and square-lattice toric codes under code-capacity $Z$ noise.
        In both cases, the decoding problem is mapped via the homotopy equivalence of \Cref{subsec:HoneyTCandSquareTC} to the other code and solved with PyMatching.
        (a) Decoding the honeycomb-lattice toric code via the square-lattice toric code.
        We estimate a threshold of $p_\mathrm{t} = 10.2(1)\%$, compared to $p_\mathrm{t} = 15.8(1)\%$ when matching directly on the honeycomb-lattice toric code.
        (b) Decoding the square-lattice toric code via the honeycomb-lattice toric code.
        We estimate a threshold of $p_\mathrm{t} = 9.58(2)\%$, compared to $p_\mathrm{t} = 10.2(1)\%$ when matching directly on the square-lattice toric code.
        Data points show maximum-likelihood logical error rates; error bars span rates with likelihood at least $0.1\%$ of the maximum.
    }
    \label{fig:tessellations-honeycomb}
\end{figure}

\Cref{fig:tessellations-hon-sq} shows the decoding of the honeycomb-lattice toric code ($\torhon$) via PyMatching on the square-lattice toric code ($\torsq$), which yields an error threshold of $p_\mathrm{t} = 10.2(1)\%$.
\Cref{fig:tessellations-sq-hon} shows the reverse setting, i.e., decoding $\torsq$ via PyMatching on $\torhon$, which yields an error threshold of $p_\mathrm{t} = 9.58(2)\%$.

Since both tessellations are matchable, each of these thresholds can be compared to the threshold of direct PyMatching decoding on the respective code, which quantifies the performance lost by lifting the decoder via our homotopy equivalence.
Direct PyMatching decoding yields a threshold of $p_\mathrm{t} = 10.2(1)\%$ on $\torsq$ and $p_\mathrm{t} = 15.8(1)\%$ on $\torhon$.

Hence, decoding $\torsq$ via $\torhon$ incurs only a small performance loss of about half a percentage point, whereas decoding $\torhon$ via $\torsq$ incurs a substantial loss of almost six percentage points.

\section{Morphing the Hexagonal Color Code}
\label{sec:colorcodemorphing}

The two-dimensional color code is defined on a triangulation of a manifold whose vertices are 3-colorable~\cite{Bombin_2006,kubica2015universal}.
The qubits are assigned to the triangular faces and each vertex has an $X$-type and a $Z$-type stabilizer generator, whose support is equal to the set of qubits associated with triangles that contain the vertex.

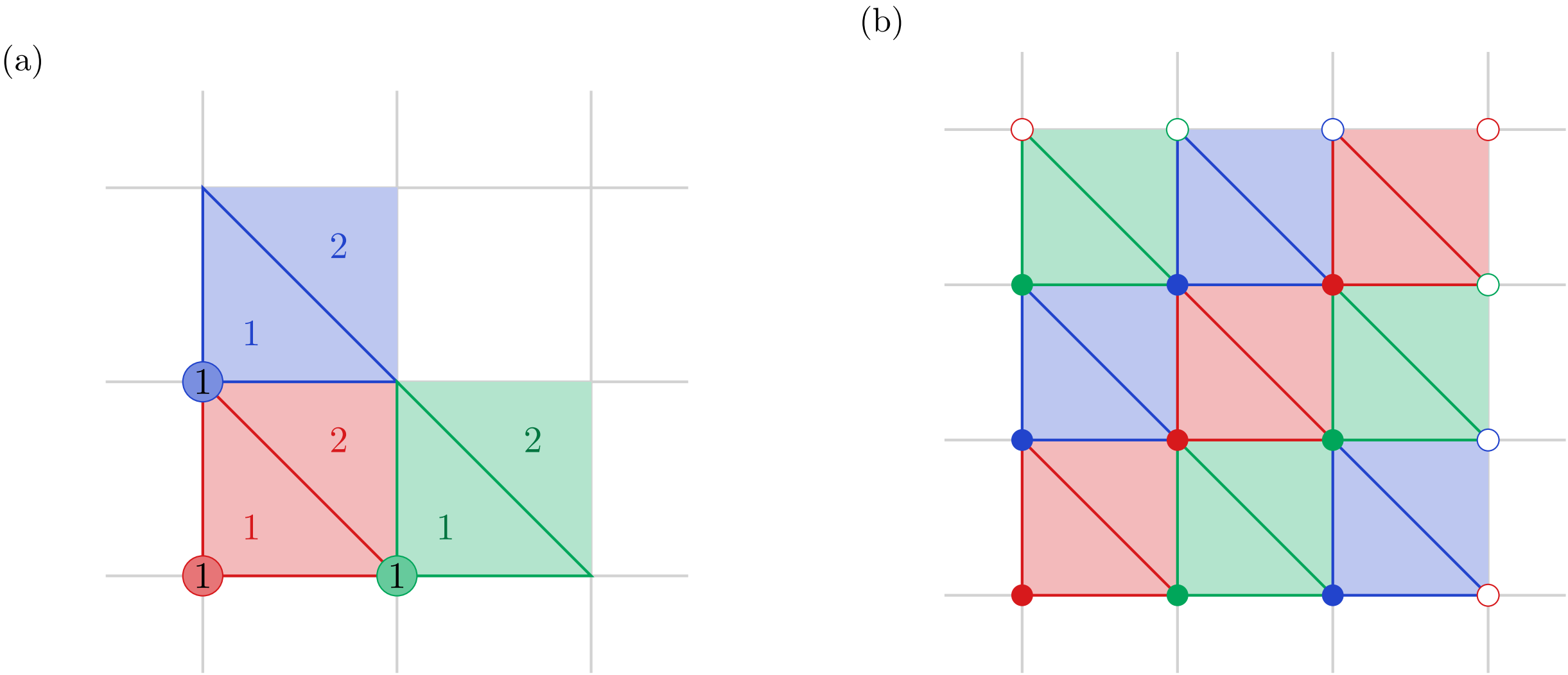
\begin{figure}[ht]
    \captionsetup[subfigure]{position=top, justification=raggedright,
                         singlelinecheck=off,
                         labelsep=none, skip=2pt}
\centering
    \begin{subfigure}[b]{0.48\linewidth}
        \caption{}
        \label{fig:colorcodeunitcell}
        \centering
        \begin{tikzpicture}[scale=2]
          \draw[gridline, thick] (-0.5,-0.5) grid (2.5,2.5);

          \fill[ccred!30]   (0,0) rectangle (1,1);
          \fill[ccblue!30]  (0,1) rectangle (1,2);
          \fill[ccgreen!30] (1,0) rectangle (2,1);

          \draw[ccred, thick]   (0,1) -- (0,0) -- (1,0) -- cycle;
          \draw[ccblue, thick]  (0,2) -- (0,1) -- (1,1) -- cycle;
          \draw[ccgreen, thick] (1,1) -- (1,0) -- (2,0) -- cycle;

          \node[ccred]   at (0.25,0.25) {\small 1};  \node[ccred]   at (0.7,0.7) {\small 2};
          \node[ccblue]  at (0.25,1.25) {\small 1};  \node[ccblue]  at (0.7,1.7) {\small 2};
          \node[ccgreen!70!black] at (1.25,0.25) {\small 1};
          \node[ccgreen!70!black] at (1.7,0.7)   {\small 2};

          \node[circle,draw=ccred,  fill=ccred!60,  inner sep=1pt] at (0,0) {\small 1};
          \node[circle,draw=ccblue, fill=ccblue!60, inner sep=1pt] at (0,1) {\small 1};
          \node[circle,draw=ccgreen, fill=ccgreen!60, inner sep=1pt] at (1,0) {\small 1};
        \end{tikzpicture}
    \end{subfigure}
\hfill
%
    \begin{subfigure}[b]{0.48\linewidth}
        \caption{}
        \label{fig:colorcodesmallestpatch}
        \centering
        \begin{tikzpicture}[scale=1.6]
          \draw[gridline, thick] (-0.5,-0.5) grid (3.5,3.5);

          \foreach \i in {0,1,2} {
            \foreach \j in {0,1,2} {
              \pgfmathtruncatemacro{\c}{mod(\i-\j+3,3)}
              \pgfmathtruncatemacro{\ip}{\i+1}
              \pgfmathtruncatemacro{\jp}{\j+1}
              \edef\cc{\ifcase\c ccred\or ccgreen\or ccblue\fi}
              \def\lw{0.8pt}
              \fill[\cc!30] (\i,\j) rectangle (\ip,\jp);
              \draw[\cc, line width=\lw] (\i,\jp) -- (\ip,\j) (\i,\j) -- (\ip,\j) (\i,\j) -- (\i,\jp);
            }
          }
          \foreach \i in {0,1,2} {
            \foreach \j in {0,1,2} {
              \pgfmathtruncatemacro{\c}{mod(\i-\j+3,3)}
              \edef\cc{\ifcase\c ccred\or ccgreen\or ccblue\fi}
              \fill[\cc] (\i,\j) circle (0.07);
            }
          }
          \foreach \i/\j in {0/3,1/3,2/3,3/3,3/2,3/1,3/0} {
            \pgfmathtruncatemacro{\c}{mod(\i-\j+3,3)}
            \edef\cc{\ifcase\c ccred\or ccgreen\or ccblue\fi}
            \filldraw[fill=white, draw=\cc] (\i,\j) circle (0.07);
          }
        \end{tikzpicture}
    \end{subfigure}
    \caption{Unit cells of the hexagonal color code.
        (a) Patch of unit cells of each color.
        Each square of the lattice splits into two triangular faces, the two qubits per cell, with red, green, and blue vertices.
        (b) Smallest periodic patch, built from three squares with differently colored vertices.
        It repeats every $3$ units in both lattice directions.}
    \label{fig:cc-unit-cell}
\end{figure}

We consider a specific color code known as the hexagonal or 6.6.6 color code, whose name derives from the fact that the dual lattice of the triangulation is the hexagonal lattice.
The triangulation can be drawn as a square lattice in which each square cell is split into two triangles, so the color code has $q = 2$ qubits per cell; see \Cref{fig:cc-unit-cell}.
Because of the color code's 3-colorability property, the smallest patch of the code contains three squares with differently colored vertices.
It is clear from this construction that the color code has translational invariance when translating this patch horizontally and vertically by three units.

Unlike the toric code, the parity-check matrices for the color code are not the boundary maps of the underlying lattice in the topological sense.
The chain complex describing the color code sends vertices to faces and faces to vertices, unlike the toric code's chain complex that sends faces to edges and edges to vertices.
To describe it explicitly in the polynomial formalism, let $R$ be as before, where $\ell_x,\ell_y$ are divisible by $3$.
For simplicity, we set $\ell_x = \ell_y = \ell$ in what follows, so that logical operators wrapping around either direction of the torus have the same minimum weight.
For $\ell$ divisible by $3$, the color code has distance $d = 4\ell/3$.
Then the color code can be described by the following chain complex:
\begin{equation}
\label{eq:CCchaincomplex}
    \def\diagcolsep{7.5em}
    \def\diagrowsep{2.5em}
    \def\labellift{0.2em}
    \cc_\bullet \colon
    \begin{tikzcd}[ampersand replacement=\&, column sep=\diagcolsep, row sep=\diagrowsep]
        R
            \arrow[r, "{\begin{pmatrix}
                1 + x \inv + y \inv \\
                (xy)\inv + x \inv + y \inv
            \end{pmatrix}}"{yshift=\labellift}]
        \& R \oplus R
            \arrow[r, "{\begin{pmatrix}
                1 + x + y & x + y + xy
            \end{pmatrix}}"{yshift=\labellift}]
        \& R \mathrlap{.}
    \end{tikzcd}
\end{equation}

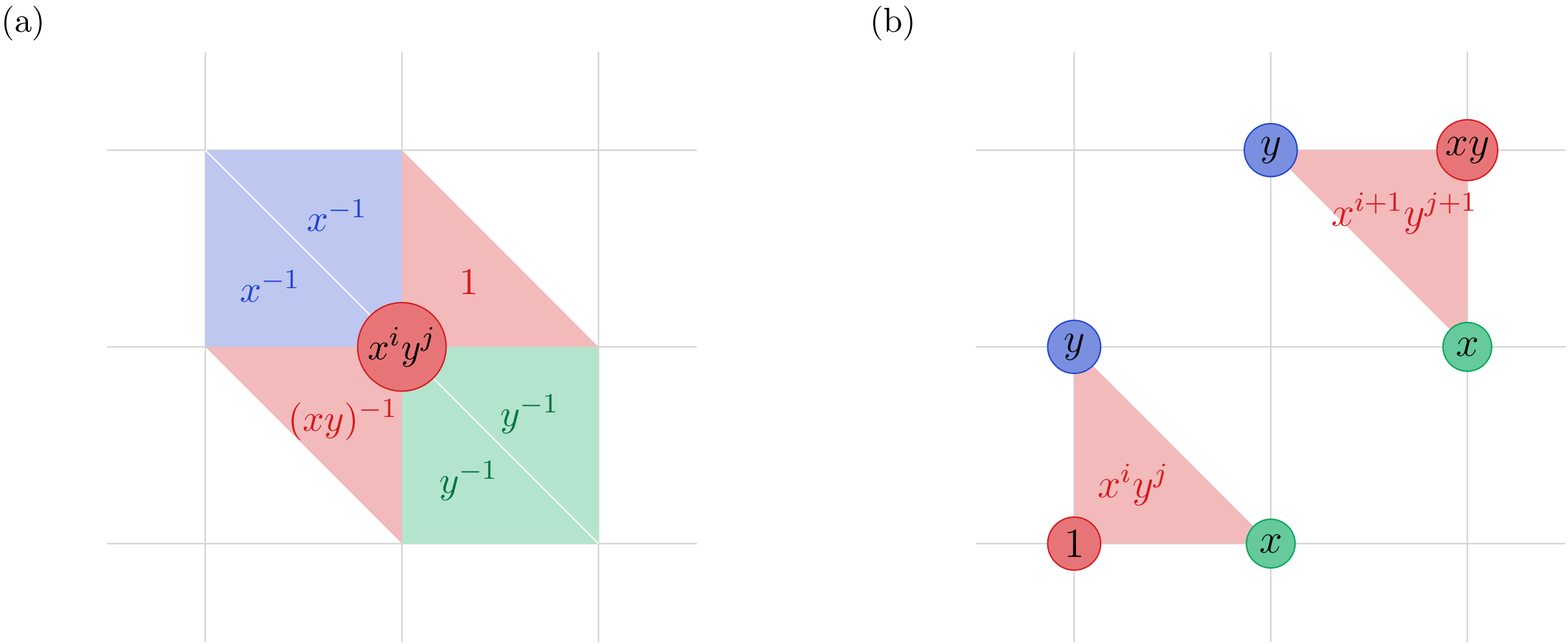
\begin{figure}[ht]
    \captionsetup[subfigure]{position=top, justification=raggedright,
                         singlelinecheck=off,
                         labelsep=none, skip=2pt}
\centering
    \begin{subfigure}[b]{0.48\linewidth}
        \caption{}
        \label{fig:CCstabilizermap}
        \centering
        \begin{tikzpicture}[scale=2, every node/.append style={font=\small}]
          \foreach \t in {-1,0,1} {
            \draw[gridline] (\t,-1.5) -- (\t,1.5);
            \draw[gridline] (-1.5,\t) -- (1.5,\t);
          }

          \fill[ccblue!30] (-1,0) rectangle (0,1);
          \draw[white] (-1,1) -- (0,0);

          \fill[ccgreen!30] (0,-1) rectangle (1,0);
          \draw[white] (0,0) -- (1,-1);

          \fill[ccred!30] (0,1) -- (1,0) -- (0,0) -- cycle;
          \fill[ccred!30] (-1,0) -- (0,-1) -- (0,0) -- cycle;

          \node[ccblue]  at (-0.33,0.67)  {$x^{-1}$};
          \node[ccblue]  at (-0.67,0.31)  {$x^{-1}$};
          \node[ccgreen!70!black] at (0.65,-0.34) {$y^{-1}$};
          \node[ccgreen!70!black] at (0.34,-0.68) {$y^{-1}$};
          \node[ccred]   at (0.34,0.33)   {$1$};
          \node[ccred]   at (-0.3,-0.37) {$(xy)^{-1}$};

          \node[circle,draw=ccred,fill=ccred!60,minimum size=0.9cm,inner sep=0pt] at (0,0) {$x^iy^j$};
        \end{tikzpicture}
    \end{subfigure}
\hfill
%
    \begin{subfigure}[b]{0.48\linewidth}
        \caption{}
        \label{fig:CCsyndromemap}
        \centering
        \begin{tikzpicture}[scale=2]
          \foreach \t in {0,1,2} {
            \draw[gridline] (\t,-0.5) -- (\t,2.5);
            \draw[gridline] (-0.5,\t) -- (2.5,\t);
          }

          \fill[ccred!30] (0,0) -- (1,0) -- (0,1) -- cycle;
          \fill[ccred!30] (1,2) -- (2,2) -- (2,1) -- cycle;

          \node[ccred] at (0.3,0.3) {$x^iy^j$};
          \node[ccred] at (1.68,1.68) {$x^{i+1}y^{j+1}$};

          \node[circle,draw=ccred,  fill=ccred!60,   inner sep=2pt] at (0,0) {$1$};
          \node[circle,draw=ccgreen,fill=ccgreen!60, inner sep=2pt] at (1,0) {$x$};
          \node[circle,draw=ccblue, fill=ccblue!60,  inner sep=2pt] at (0,1) {$y$};

          \node[circle,draw=ccblue, fill=ccblue!60,  inner sep=2pt] at (1,2) {$y$};
          \node[circle,draw=ccred,  fill=ccred!60,   inner sep=1pt] at (2,2) {$xy$};
          \node[circle,draw=ccgreen,fill=ccgreen!60, inner sep=2pt] at (2,1) {$x$};
        \end{tikzpicture}
    \end{subfigure}
    \caption{Boundary maps of the hexagonal color code.
        (a) Stabilizer map: the stabilizer at the vertex labeled by $x^iy^j$ acts on its six adjacent triangles, two of each color.
        The label of each face is $x^iy^j$ multiplied by the monomial on the face.
        (b) Syndrome map: each triangle is mapped to the three vertices on its boundary.
        Relative to the label of its unit cell, these are $1$, $x$, and $y$ for the first triangle and $x$, $y$, and $xy$ for the second triangle.}
\end{figure}

The first summand in $R \oplus R$ corresponds to the first triangle labeled by $1$ in a unit cell in \Cref{fig:colorcodeunitcell} and the second summand to the second triangle.
The first boundary map, i.e., the stabilizer map, encodes the fact that the stabilizers are the six triangles adjacent to one vertex as shown in \Cref{fig:CCstabilizermap}.
The second boundary map, i.e., the syndrome map, says that syndromes of a face are the vertices in the boundary of the triangle as shown in \Cref{fig:CCsyndromemap}.

The underlying idea behind code morphing is to consider the code on a subset of the physical qubits defined by the stabilizers that are supported entirely on that subset.
Morphing then consists of ``unencoding'' this code, i.e., applying the inverse of the (CNOT) encoding circuit.
For the hexagonal color code, if we take the subset to be the support of a stabilizer generator, then we obtain a \nkd{6}{4}{2} code, whose stabilizer group is generated by $X^{\otimes 6}$ and $Z^{\otimes 6}$.
If we pick one of the three colors and morph every \nkd{6}{4}{2} code at each vertex of this color, we obtain two copies of the square-lattice toric code and some auxiliary qubits~\cite{criger2016noise,Vasmer_2022}.
The auxiliary qubits are in a product state, so their corresponding chain complex is null-homotopic and encodes no logical information.
This procedure therefore gives a homotopy equivalence between the color code and two copies of the toric code.

To explicitly describe this process, we first define the following subring of $R$, where we assume that $3$ divides $\ell$:
\begin{equation}
\label{eq:CCsubring}
    R' \coloneqq \frac{\bbF_2[(xy)^{\pm},y^{\pm 3}]}{((xy)^{\ell} -1, (y^3)^{\ell/3} -1)}.
\end{equation}

The ring $R$ can in fact be expressed as a free $R'$-module with the basis $\{1,x,x^2\}$ or $\{1,x,y\}$.
Defining
\begin{align*}
    R^r &\coloneqq R' \\
    R^g &\coloneqq x R' \\
    R^b &\coloneqq x^2 R' = y R',
\end{align*}
we can then write
\begin{equation}
    \label{eq:CCringAsSubmodules}
    R = R^r \oplus R^b \oplus R^g.
\end{equation}
The three summands represent the red, blue, and green sublattices of the color code, respectively.
Every monomial in these summands fulfills the following conditions:
\begin{align*}
    x^iy^j \in R^r &\implies i - j \equiv 0 \mod 3 \\
    x^iy^j \in R^g &\implies i - j \equiv 1 \mod 3 \\
    x^iy^j \in R^b &\implies i - j \equiv 2 \mod 3.
\end{align*}

Multiplication by a monomial in $R$ maps these submodules to each other depending on how it changes the exponents of the monomials.
For instance, multiplication by $x^{-1}$ maps $R^r$ to $R^b$ since $(i-1) - j \equiv 2 \mod 3$.

We also need the following observation:

\begin{lem}
    \label{lem:Redringiso}
    Let $R'$ be as in \eqref{eq:CCsubring}, where $3$ divides $\ell$, and let $a = x^{-2}y$ and $b = x^{-1} y^2$.
    Then
    \[
        R' \cong \frac{\bbF_2[a^\pm,b^\pm]}{(a^{\ell} - 1, (ab)^{\ell/3} - 1)}.
    \]
\end{lem}

\begin{proof}
    For convenience, let $u =  xy$ and $v = y^3$.
    Note that $a = (xy)^{-2} y^3 = u^{-2} v$ and $b = (xy)^{-1} y^3 = u^{-1} v$.
    Similarly, $u = a^{-1} b$ and $v = a^{-1} b^2$.
    We can then define the map $\phi \colon \bbF_2[u^\pm,v^\pm] \to \bbF_2[a^\pm,b^\pm]$ by sending $u \mapsto a^{-1} b$ and $v \mapsto a^{-1} b^2$ and extending it to a ring homomorphism.
    It has as its inverse the ring homomorphism sending $a \mapsto u^{-2} v$ and $b \mapsto u^{-1} v$.
    Thus, these rings are isomorphic and $\phi$ then induces the surjective ring homomorphism
    \[
        \bar{\phi} \colon \bbF_2[u^\pm, v^\pm] \to \frac{\bbF_2[a^\pm, b^\pm]}{(a^{\ell}-1, (ab)^{\ell/3}-1)}.
    \]
    Let $\ell = 3n$, $I = (u^{3n}- 1, v^n -1)$, and $J = (a^{3n}-1, (ab)^n - 1)$.
    Since $\ker \bar{\phi} = \phi^{-1}(J)$ and $\phi$ is an isomorphism, it suffices to show that $\phi(I) = J$ to prove the claim.
    We have that
    \[
        \phi(I) = (a^{-3n}b^{3n} - 1, a^{-n} b^{2n} - 1) = (b^{3n} - a^{3n}, b^{2n} - a^n)
    \]
    since monomials are units in Laurent polynomial rings.
    Modulo this ideal, $b^{6n} = a^{3n} = b^{3n} = 1$, where the last equality follows because $b$ is a unit.
    This implies that $a^{3n} = 1$.
    Similarly, $a^n b^n = b^{2n} b^n = 1$.
    Thus, $J \subseteq \phi(I)$.

    For the reverse containment, note that modulo $J$ we have $a^{3n} b^{3n} = 1$.
    Since $a^{3n} = 1$, we have $b^{3n} = 1 = a^{3n}$.
    Similarly, $b^{2n} a^{2n}  = 1$ so $b^{2n} a^{3n} = a^n = b^{2n}$.
    Thus, $\phi(I) \subseteq J$.
\end{proof}

\begin{thm}
    Define the complexes
    \def\diagcolsep{9.5em}
    \def\diagrowsep{3.3em}
    \def\labellift{0.2em}
    \begin{equation*}
        \begin{tikzcd}[ampersand replacement=\&, column sep=\diagcolsep, row sep=\diagrowsep]
            R'
                \arrow[r, "{\begin{pmatrix}
                    1 + x^{-2} y \\
                    1 + x\inv y^2
            \end{pmatrix}}"{yshift=\labellift}]
            \& R' \oplus R'
                \arrow[r, "{\begin{pmatrix}
                    1 + x\inv y^2 & 1 + x^{-2} y
            \end{pmatrix}}"{yshift=\labellift}]
            \& R'
        \end{tikzcd}
    \end{equation*}
    \begin{equation*}
        \begin{tikzcd}[ampersand replacement=\&, column sep=\diagcolsep, row sep=\diagrowsep]
            R'
                \arrow[r, "{\begin{pmatrix}
                    1 + (x^{-2} y)\inv \\
                    1 + (x\inv y^2)\inv
            \end{pmatrix}}"{yshift=\labellift}]
            \& R' \oplus R'
                \arrow[r, "{\begin{pmatrix}
                    1 + (x\inv y^2)\inv & 1 + (x^{-2} y)\inv
            \end{pmatrix}}"{yshift=\labellift}]
            \& R'
         \end{tikzcd}
    \end{equation*}
    \begin{equation*}
        \begin{tikzcd}[ampersand replacement=\&, column sep=\diagcolsep, row sep=\diagrowsep]
            R'
                \arrow[r, "{\begin{pmatrix}
                    1 \\
                    0
            \end{pmatrix}}"{yshift=\labellift}]
            \& R' \oplus R'
                \arrow[r, "{\begin{pmatrix}
                    0 & 1
            \end{pmatrix}}"{yshift=\labellift}]
            \& R' \mathrlap{,}
        \end{tikzcd}
    \end{equation*}
    where we interpret these as complexes of $\bbF_2$-vector spaces.
    Then $\cc_\bullet$ in \eqref{eq:CCchaincomplex} is isomorphic as a complex of $\bbF_2$-vector spaces to the direct sum of these complexes.
    The first two complexes are equivalent to toric codes with twisted boundary conditions and the third complex represents an auxiliary system.
\end{thm}

\begin{figure}[p]
    \centering
    \def\diagcolsep{6em}
    \def\diagrowsep{12.5em}
    \def\labellift{0em}
    \begin{tikzcd}[ampersand replacement=\&, row sep=\diagrowsep, column sep=\diagcolsep]
        \mathrm{CC}_2 = R
        \arrow[r, "\partial^{\mathrm{CC}}_2 = {
            \begin{pmatrix}
                1 + x\inv+ y\inv \\
                x\inv+ y\inv + x\inv y\inv
            \end{pmatrix}
        }"{yshift=\labellift}]
        \arrow[d]
        \& \mathrm{CC}_1 =  R \oplus R
            \arrow[r, "\partial^{\mathrm{CC}}_1 = {
                \begin{pmatrix}
                    1+x +y & x+y+xy
                \end{pmatrix}
            }"{yshift=\labellift}]
            \arrow[d]
        \& \mathrm{CC}_0 = R
            \arrow[d] \\
        [-4em]
        R^r \oplus R^b \oplus R^g
        \arrow[r, "{
            \begin{pmatrix}
                1 & y\inv & x\inv \\
                x\inv & 1 & y\inv \\
                y\inv & x\inv & 1 \\
                x\inv y\inv & y\inv & x\inv \\
                x\inv & x\inv y\inv & y\inv \\
                y\inv & x\inv & x\inv y\inv
            \end{pmatrix}
        }"{yshift=1em+\labellift, pos=0.85}]
        \arrow[d, "{
            \begin{pmatrix}
                1 & 0 & 0 \\
                0 & x\inv y & 0 \\
                0 & 0 & x y\inv
            \end{pmatrix}
        }"{description}]
        \&  R^r \oplus R^b \oplus R^g \oplus R^r \oplus R^b \oplus R^g
        \arrow[r, "{
            \begin{pmatrix}
                1 & x & y & xy & x & y \\
                y & 1 & x & y & xy & x \\
                x & y & 1 & x & y & xy
            \end{pmatrix}
        }"{yshift=1.5em+\labellift, pos=0.15}]
        \arrow[d, "{
            \begin{pmatrix}
                0 & 0 & 0 & 0 & x & 0 \\
                1 & 0 & 0 & 0 & 0 & 0 \\
                0 & 0 & 0 & 0 & 0 & y \\
                0 & 0 & y & 0 & 0 & 0 \\
                0 & 0 & 0 & xy & 0 & 0 \\
                0 & x & 0 & 0 & 0 & 0
            \end{pmatrix}
        }"{description}]
        \& R^r \oplus R^b \oplus R^g
        \arrow[d, "{
            \begin{pmatrix}
                1 & 0 & 0 \\
                0 & x\inv y & 0 \\
                0 & 0 & x y\inv
            \end{pmatrix}
        }"{description}] \\
        R^r \oplus R^r \oplus R^r
        \arrow[d, "{
            \begin{array}{c}
                {\color{ccblue}
                    \begin{pmatrix}
                        0 & 0 & 1
                    \end{pmatrix}
                } \\
                {\color{ccgreen}
                    \begin{pmatrix}
                        0 & 1 & 0
                    \end{pmatrix}
                } \\
                {\color{ccred}
                    \begin{pmatrix}
                        1 & 1 & 1
                    \end{pmatrix}
                }
            \end{array}
        }"{pos=0.4, description}]
        \& R^r \oplus R^r \oplus R^r \oplus R^r \oplus R^r \oplus R^r
        \arrow[d, "{
            \begin{array}{c}
                {\color{ccblue}
                    \begin{pmatrix}
                        1 & 1 & 0 & 0 &  0 & 0 \\
                        0 & 0 & 0 & 0 & 1 & 1
                    \end{pmatrix}
                } \\
                {\color{ccgreen}
                    \begin{pmatrix}
                        0 & 0 & 0 & 1 & 1 & 0 \\
                        0 & 1 & 1 & 0 & 0 & 0
                    \end{pmatrix}
                } \\
                {\color{ccred}
                    \begin{pmatrix}
                        1 & 1 & 1 & 0 & 0 & 0 \\
                        1 & 1 & 1 & 1 & 1 & 1
                    \end{pmatrix}
                }
            \end{array}
        }"{pos=0.4, description}]
        \& R^r \oplus R^r \oplus R^r
        \arrow[d, "{
            \begin{array}{c}
                {\color{ccblue}
                    \begin{pmatrix}
                        1 & 1 & 0
                    \end{pmatrix}
                } \\
                {\color{ccgreen}
                    \begin{pmatrix}
                        1 & 0 & 1
                    \end{pmatrix}
                } \\
                {\color{ccred}
                    \begin{pmatrix}
                        1 & 0 & 0
                    \end{pmatrix}
                }
            \end{array}
        }"{pos=0.4, description}] \\
        \mathrm{TC}_2 = R^r
        \arrow[r, "{
            \begin{array}{c}
                {\color{ccblue}
                    \partial_2^{\mathrm{TC}} =
                    \begin{pmatrix}
                        1 + x^{-2}y \\
                        1 + x\inv y^2
                    \end{pmatrix}
                } \\
                {\color{ccgreen}
                    \partial_2^{\mathrm{TC}} =
                    \begin{pmatrix}
                        1 + x^2y^{-1} \\
                        1 + xy^{-2}
                    \end{pmatrix}
                } \\
                {\color{ccred}
                    \begin{pmatrix}
                        1 \\
                        0
                    \end{pmatrix}
                }
            \end{array}
        }"{yshift=\labellift}]
        \&  \mathrm{TC}_1 = R^r\oplus R^r
        \arrow[r, "{
            \begin{array}{c}
                {\color{ccblue}
                    \partial_1^{\mathrm{TC}} =
                    \begin{pmatrix}
                        1 + x\inv y^2 & 1 + x^{-2}y
                    \end{pmatrix}
                } \\
                {\color{ccgreen}
                    \partial_1^{\mathrm{TC}} =
                    \begin{pmatrix}
                        1 + x y^{-2} & 1 + x^2 y^{-1}
                    \end{pmatrix}
                } \\
                {\color{ccred}
                    \begin{pmatrix}
                        0 & 1
                    \end{pmatrix}
                }
            \end{array}
        }"{yshift=\labellift, fill=none}]
        \& \mathrm{TC}_0 = R^r
    \end{tikzcd}
    \caption{Chain map from the hexagonal color code to two copies of the toric code and an auxiliary system.
        The rows go from the original lattice to the colored lattice, then to the lattice relative to the red vertices, and finally to the two toric codes and the auxiliary system.}
    \label{fig:morphingcolorcodechainmorphism}
\end{figure}
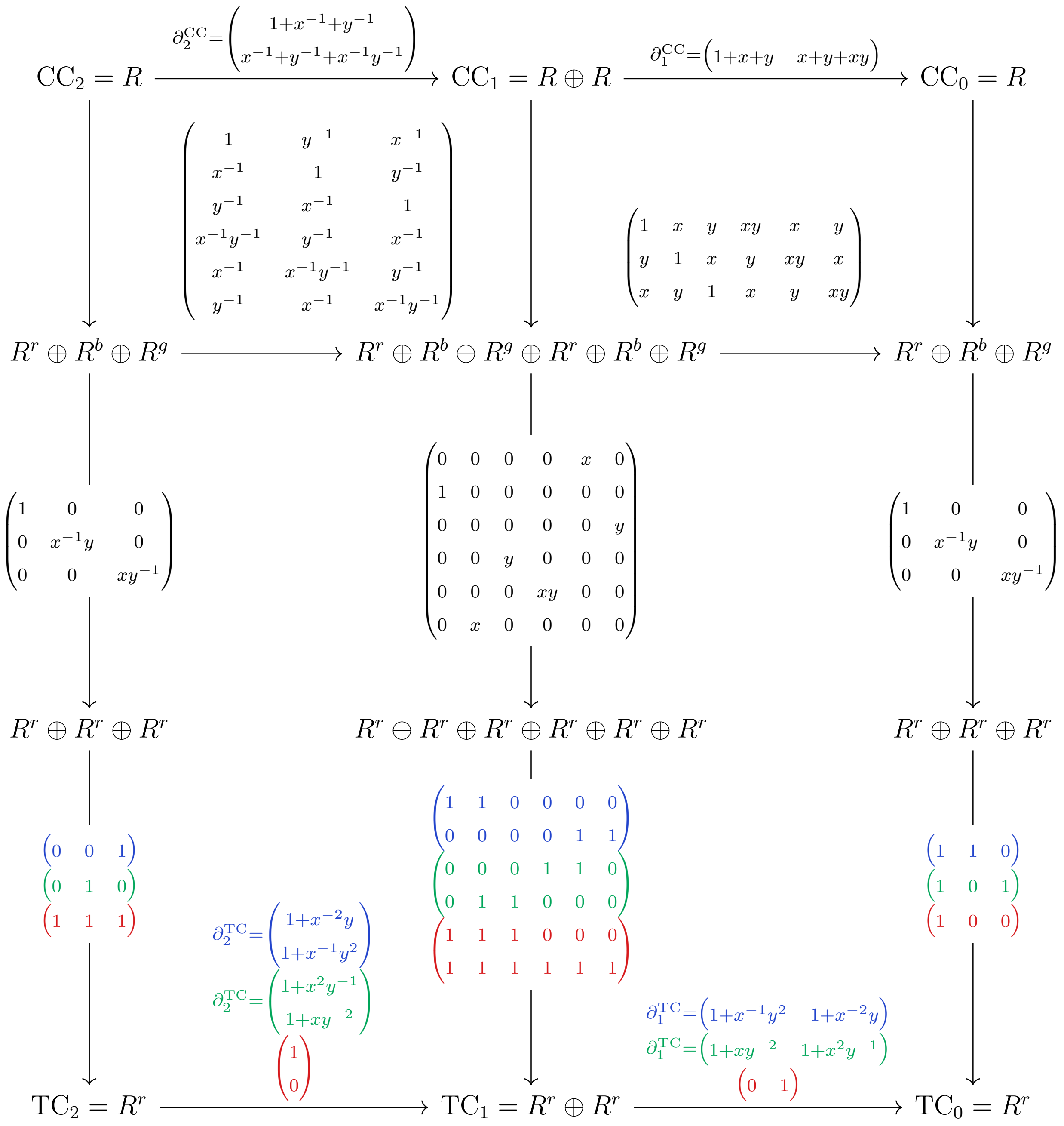

\begin{proof}
    \Cref{fig:morphingcolorcodechainmorphism} gives the explicit chain isomorphism between these complexes.
    Note that as depicted, the vertical arrows between the third and fourth rows of the diagram are projections.
    The full isomorphism can be recovered by taking the direct sum of the projections to the complexes with boundary maps shown in blue, green, and red at the bottom of the diagram.
    These are the same complexes shown in the theorem statement.

    For the other claims, note that the first two complexes in the theorem statement have the same form as the complex in \eqref{eq:TCsquare} up to the change of variables given in \Cref{lem:Redringiso}.
    The twisted boundary conditions follow from the form of the ideal in \Cref{lem:Redringiso}.
\end{proof}

\begin{rmk}
    We explain the rows of \Cref{fig:morphingcolorcodechainmorphism}, which correspond to the steps of the morphing procedure, in more detail:
    \begin{itemize}
        \item The first row repeats the polynomial description of the triangulated color code from \eqref{eq:CCchaincomplex}.
        \item The second row expresses the first row in terms of the decomposition induced by the colors in \eqref{eq:CCringAsSubmodules} (see \Cref{fig:colorcodesmallestpatch}).
        \begin{figure}[!h]
            \captionsetup[subfigure]{position=top, justification=raggedright,
                                 singlelinecheck=off,
                                 labelsep=none, skip=2pt}
        \centering
            \begin{subfigure}[b]{0.48\linewidth}
                \caption{}
                \label{fig:newCChexcell}
                \centering
                 \begin{tikzpicture}[scale=2]
                  \foreach \t in {-1,0,1} {
                    \draw[gridline, thick] (\t,-1.5) -- (\t,1.5);
                    \draw[gridline, thick] (-1.5,\t) -- (1.5,\t);
                  }
        
                  \fill[ccblue!30]  (-1,0) rectangle (0,1);
                  \fill[ccgreen!30] (0,-1) rectangle (1,0);
                  \fill[ccred!30]   (0,1) -- (1,0) -- (0,0) -- cycle;
                  \fill[ccred!30]   (-1,0) -- (0,-1) -- (0,0) -- cycle;
        
                  \draw[white, thick] (-1,1) -- (1,-1);
        
                  \draw[ccred, thick] (-1,1) -- (0,1) -- (1,0) -- (1,-1) -- (0,-1) -- (-1,0) -- cycle;
        
                  \node[font=\small] at (-0.33,0.66)  {1};
                  \node[font=\small] at (0.34,0.32)   {2};
                  \node[font=\small] at (0.67,-0.34)  {3};
                  \node[font=\small] at (0.34,-0.67)  {4};
                  \node[font=\small] at (-0.33,-0.34) {5};
                  \node[font=\small] at (-0.66,0.32)  {6};
        
                  \node[circle,draw=ccred,  fill=ccred!60,   inner sep=2pt] at (0,0)   {1};
                  \node[circle,draw=ccgreen,fill=ccgreen!60, inner sep=2pt] at (-1,1)  {3};
                  \node[circle,draw=ccblue, fill=ccblue!60,  inner sep=2pt] at (1,-1)  {2};
                \end{tikzpicture}
            \end{subfigure}
        \hfill
        %
            \begin{subfigure}[b]{0.48\linewidth}
                \caption{}
                \label{fig:newCCtessellation}
                \centering
                  \begin{tikzpicture}[scale=1]
                      \foreach \t in {0,...,6} {
                        \draw[gridline, thick] (\t,-0.5) -- (\t,6.5);
                        \draw[gridline, thick] (-0.5,\t) -- (6.5,\t);
                      }
        
                      \begin{scope}
                      \clip (-0.015,-0.015) rectangle (6.015,6.015);
                      \foreach \c in {-1,...,7} {
                        \foreach \y in {-1,...,7} {
                          \pgfmathtruncatemacro{\m}{mod(\c-\y+6,3)}
                          \ifnum\m=0
                            \draw[ccred, thick] (\c-1,\y+1) -- (\c,\y+1) -- (\c+1,\y) -- (\c+1,\y-1)
                                       -- (\c,\y-1) -- (\c-1,\y) -- cycle;
                          \fi
                        }
                      }
                      \end{scope}
        
                      \foreach \c in {0,...,6} {
                        \foreach \y in {0,...,6} {
                          \pgfmathtruncatemacro{\m}{mod(\c-\y+6,3)}
                          \ifcase\m \def\dotcol{ccred}\or\def\dotcol{ccgreen}\or\def\dotcol{ccblue}\fi
                          \pgfmathtruncatemacro{\edge}{(\c==6) || (\y==6)}
                          \ifnum\edge=1
                            \draw[\dotcol, fill=white, line width=0.6pt] (\c,\y) circle (0.08);
                          \else
                            \fill[\dotcol] (\c,\y) circle (0.08);
                          \fi
                        }
                      }
                \end{tikzpicture}
            \end{subfigure}
            \caption{New unit cell of the hexagonal color code relative to the red vertices.
                (a) Unit cell with one vertex of each color, numbered $1$, $2$, and $3$ by their position in the direct sums of \Cref{fig:morphingcolorcodechainmorphism}.
                Every vertex and face is described by the lattice position of its red vertex and its position in the direct sum.
                (b) Hexagonal tessellation of the torus obtained by repeating this unit cell.}
        \end{figure}
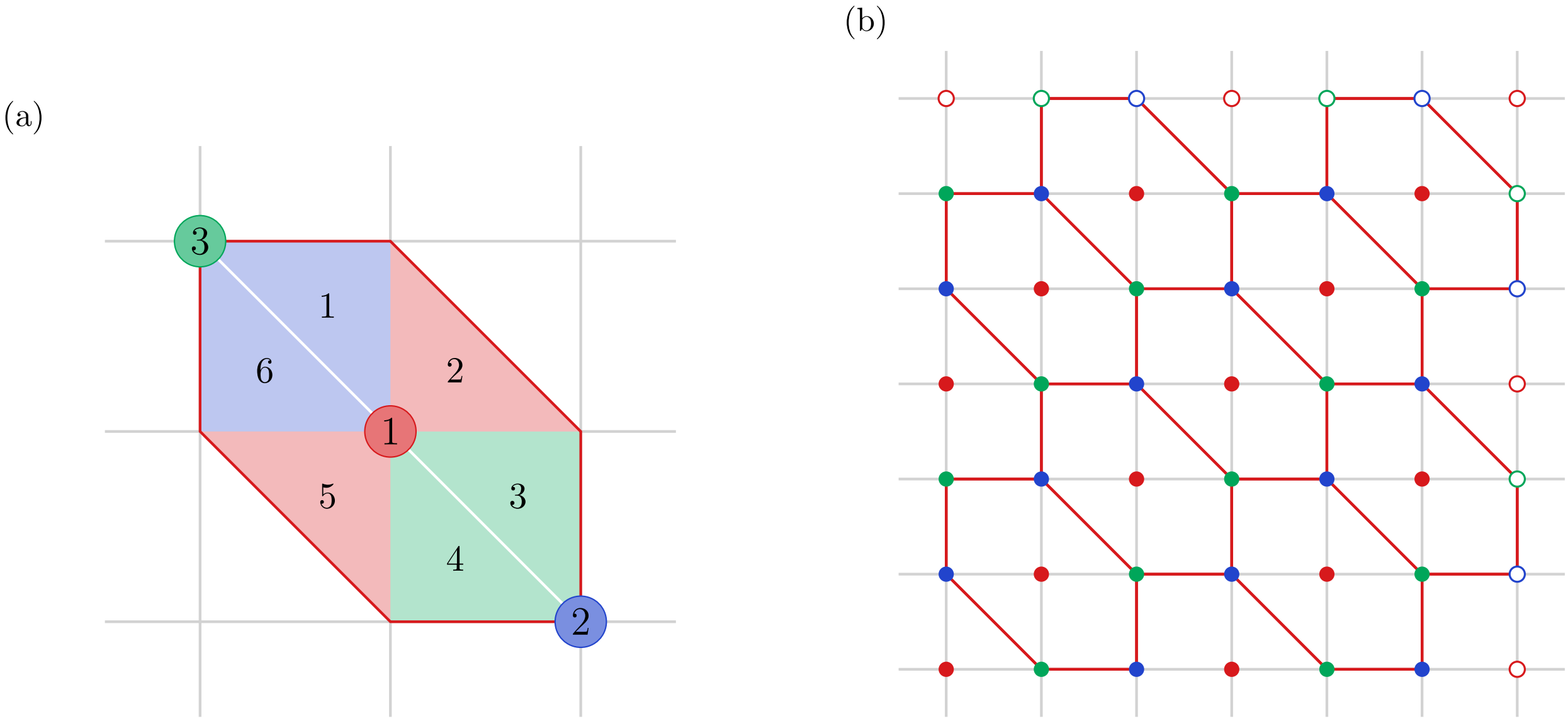
        \item The chain maps between the second and third rows map the color code to a polynomial description relative to the red vertices.
            The new unit cell, shown in \Cref{fig:newCChexcell}, contains one red, one green, and one blue vertex and two faces of each color.
            The numbering of vertices, edges, and faces is arbitrary but corresponds to the position of the corresponding summand in direct sums such as $R^r \oplus \ldots \oplus R^r$.

        In the old polynomial description, the second red triangle in \Cref{fig:newCChexcell} corresponded to $(0, x^iy^j) \in R \oplus R$.
        In the new unit-cell description relative to the red vertices, the same red triangle is assigned the fifth summand in $R^r \oplus R^r \oplus R^r \oplus R^r \oplus R^r \oplus R^r$.
        It belongs to the hexagon centered at the vertex at $x^{i+1}y^{j+1}$ to the top right of the triangle.
        The faces therefore get assigned to a new unit cell.
        For example,
        \begin{align*}
            &(0, x^iy^j) \in (R^r \oplus R^b \oplus R^g) \oplus (R^r \oplus R^b \oplus R^g) \\
            &\mapsto (0, 0, 0, 0, x^{i+1}y^{j+1}, 0) \in R^r \oplus R^r \oplus R^r \oplus R^r \oplus R^r \oplus R^r.
        \end{align*}
        This corresponds to multiplication by $xy$ and the following entry in the matrix:
    		\[
    			\begin{pmatrix}
    				0 & 0 & 0 & 0 & x & 0 \\
    				1 & 0 & 0 & 0 & 0 & 0 \\
    				0 & 0 & 0 & 0 & 0 & y \\
    				0 & 0 & y & 0 & 0 & 0 \\
    				0 & 0 & 0 & \textcolor{ccred}{xy} & 0 & 0 \\
    				0 & x & 0 & 0 & 0 & 0
    			\end{pmatrix}.
    		\]
        \item In going from the third to the fourth row, the color code is split into two copies of the toric code and an auxiliary system.
            Since the new hexagonal tessellation covers the whole torus, it suffices to restrict our argument to one hexagon.
            Each hexagon is interpreted as a \nkd{6}{4}{2} code and its logical qubits are assigned to the four qubits of two toric code unit cells.
            The morphing procedure also sends one destabilizer~\cite{aaronson2004improved} of weight 3 and one destabilizer of weight 6 to the operators on an auxiliary system.
            The logical operators of the \nkd{6}{4}{2} code are of weight 2.
            The mapping of single qubits is then the result of expressing every single qubit as a linear combination of logical operators, destabilizers, and stabilizers.

		As shown in the toric code column of \Cref{tab:morphingcolorcodequbitmap}, there are two blue edges connecting the blue vertices and two green edges connecting the green vertices.
		Each pair corresponds to the vertical and the horizontal edge of the unit cell in one of the toric code copies.
		The auxiliary system column tracks what happens to the auxiliary system.
		The map column expresses the mapping from the red hexagonal lattice to the square toric code lattices.
		The blue and green maps there correspond to different toric code copies, while the red map gives the action on the auxiliary system.
		The highlighted summand of $R^r \oplus R^r \oplus R^r \oplus R^r \oplus R^r \oplus R^r$ in the map column corresponds to the qubit that is considered in that row.
		The fifth row, for example, shows that the fifth qubit of the \nkd{6}{4}{2} quantum code gets mapped to the second qubit of the blue toric code, the first qubit of the green toric code, and a $Z$ operator on the second qubit of the auxiliary system.
		Continuing this argument for all hexagons yields a blue and a green toric code lattice, as shown in \Cref{fig:morphingcolorcodetoriccodelattice}.
    \end{itemize}
\end{rmk}


\vspace{-1em}

\begin{table}[p]
		\centering
			\def\diagcolsep{2.4em}
			\def\diagrowsep{5em}
			\def\labellift{0em}
			\begin{equation*}
			\renewcommand{\arraystretch}{1.3}
			\begin{array}{YYYY}
				\hline
				\text{qubit} & \text{morphed toric code} & \text{morphed auxiliary system} & \text{map} \\ \hline
				1 &
				\begin{hexgrid}
					\foreach \y in {0,1,2}{
						\draw[gridline] (-0.5,\y) -- (2.5,\y);
					}
					\foreach \x in {0,1,2}{
						\draw[gridline] (\x,-0.5) -- (\x,2.5);
					}

					\fill[fillred] (0,2) -- (1,2) -- (1,1) -- cycle;

					\draw[bond] (1,2) -- (2,1);
					\draw[bond] (2,1) -- (2,0);
					\draw[bond] (2,0) -- (1,0);
					\draw[bond] (1,0) -- (0,1);
					\draw[bond] (0,1) -- (0,2);
					\draw[bond] (0,2) -- (1,2);

					\node[rednode] at (1,1) {}; 
					\node[bluenode] at (2,0) {}; 
					\node[bluenode] at (1,2) {};
					\node[graynode] at (0,1) {};
					\node[graynode] at (0,2) {}; 
					\node[graynode] at (1,0) {};
					\node[graynode] at (2,1) {};

					\draw[bluebond] (1,2) -- (2,0);
				\end{hexgrid}
				& Z \otimes Z &
				\begin{tikzcd}[ampersand replacement=\&, row sep=\diagrowsep, column sep=\diagcolsep]
					R^r \textcolor{gray}{\oplus R^r \oplus R^r \oplus R^r \oplus R^r \oplus R^r}
					\arrow[d, "{
						{\color{ccblue}
							\begin{pmatrix}
								1 \\
								0
							\end{pmatrix}
						}
						{\color{ccgreen}
							\begin{pmatrix}
								0 \\
								0
							\end{pmatrix}
						}
						{\color{ccred}
							\begin{pmatrix}
								1 \\
								1
							\end{pmatrix}
						}
					}" {description}] \\
					R^r \oplus R^r
				\end{tikzcd} \\
				2 &
				\begin{hexgrid}
					\foreach \y in {0,1,2}{
						\draw[gridline] (-0.5,\y) -- (2.5,\y);
					}
					\foreach \x in {0,1,2}{
						\draw[gridline] (\x,-0.5) -- (\x,2.5);
					}

					\fill[fillred] (2,1) -- (1,2) -- (1,1) -- cycle;

					\draw[bond] (1,2) -- (2,1);
					\draw[bond] (2,1) -- (2,0);
					\draw[bond] (2,0) -- (1,0);
					\draw[bond] (1,0) -- (0,1);
					\draw[bond] (0,1) -- (0,2);
					\draw[bond] (0,2) -- (1,2);

					\node[rednode] at (1,1) {}; 
					\node[bluenode] at (2,0) {}; 
					\node[bluenode] at (1,2) {};
					\node[graynode] at (0,1) {};
					\node[greennode] at (0,2) {}; 
					\node[graynode] at (1,0) {};
					\node[greennode] at (2,1) {};

					\draw[bluebond] (1,2) -- (2,0);
					\draw[greenbond] (0,2) -- (2,1);
				\end{hexgrid}
				& Z \otimes Z &
				\begin{tikzcd}[ampersand replacement=\&, row sep=\diagrowsep, column sep=\diagcolsep]
					\textcolor{gray}{R^r \oplus } R^r \textcolor{gray}{\oplus R^r \oplus R^r \oplus R^r \oplus R^r}
					\arrow[d, "{
						{\color{ccblue}
							\begin{pmatrix}
								1 \\
								0
							\end{pmatrix}
						}
						{\color{ccgreen}
							\begin{pmatrix}
								0 \\
								1
							\end{pmatrix}
						}
						{\color{ccred}
							\begin{pmatrix}
								1 \\
								1
							\end{pmatrix}
						}
					}" {description}] \\
					R^r \oplus R^r
				\end{tikzcd} \\
				3 &
				\begin{hexgrid}
					\foreach \y in {0,1,2}{
						\draw[gridline] (-0.5,\y) -- (2.5,\y);
					}
					\foreach \x in {0,1,2}{
						\draw[gridline] (\x,-0.5) -- (\x,2.5);
					}

					\fill[fillred] (2,1) -- (2,0) -- (1,1) -- cycle;

					\draw[bond] (1,2) -- (2,1);
					\draw[bond] (2,1) -- (2,0);
					\draw[bond] (2,0) -- (1,0);
					\draw[bond] (1,0) -- (0,1);
					\draw[bond] (0,1) -- (0,2);
					\draw[bond] (0,2) -- (1,2);

					\node[rednode] at (1,1) {}; 
					\node[graynode] at (2,0) {}; 
					\node[graynode] at (1,2) {};
					\node[graynode] at (0,1) {};
					\node[greennode] at (0,2) {}; 
					\node[greennode] at (1,0) {};
					\node[graynode] at (2,1) {};

					\draw[greenbond] (0,2) -- (1,0);
				\end{hexgrid}
				& Z \otimes Z
				& \begin{tikzcd}[ampersand replacement=\&, row sep=\diagrowsep, column sep=\diagcolsep]
					\textcolor{gray}{R^r \oplus R^r \oplus} R^r \textcolor{gray}{\oplus R^r \oplus R^r \oplus R^r}
					\arrow[d, "{
						{\color{ccblue}
							\begin{pmatrix}
								0 \\
								0
							\end{pmatrix}
						}
						{\color{ccgreen}
							\begin{pmatrix}
								0 \\
								1
							\end{pmatrix}
						}
						{\color{ccred}
							\begin{pmatrix}
								1 \\
								1
							\end{pmatrix}
						}
					}" {description}] \\
					R^r \oplus R^r
				\end{tikzcd} \\
				4 &
				\begin{hexgrid}
					\foreach \y in {0,1,2}{
						\draw[gridline] (-0.5,\y) -- (2.5,\y);
					}
					\foreach \x in {0,1,2}{
						\draw[gridline] (\x,-0.5) -- (\x,2.5);
					}

					\fill[fillred] (1,0) -- (2,0) -- (1,1) -- cycle;

					\draw[bond] (1,2) -- (2,1);
					\draw[bond] (2,1) -- (2,0);
					\draw[bond] (2,0) -- (1,0);
					\draw[bond] (1,0) -- (0,1);
					\draw[bond] (0,1) -- (0,2);
					\draw[bond] (0,2) -- (1,2);

					\node[rednode] at (1,1) {}; 
					\node[graynode] at (2,0) {}; 
					\node[graynode] at (1,2) {};
					\node[graynode] at (0,1) {};
					\node[greennode] at (0,2) {}; 
					\node[greennode] at (1,0) {};
					\node[graynode] at (2,1) {};

					\draw[greenbond] (0,2) -- (1,0);
				\end{hexgrid}
				& I \otimes Z
				& \begin{tikzcd}[ampersand replacement=\&, row sep=\diagrowsep, column sep=\diagcolsep]
					\textcolor{gray}{R^r \oplus R^r \oplus R^r \oplus} R^r \textcolor{gray}{\oplus R^r \oplus R^r}
					\arrow[d, "{
						{\color{ccblue}
							\begin{pmatrix}
								0 \\
								0
							\end{pmatrix}
						}
						{\color{ccgreen}
							\begin{pmatrix}
								1 \\
								0
							\end{pmatrix}
						}
						{\color{ccred}
							\begin{pmatrix}
								0 \\
								1
							\end{pmatrix}
						}
					}" {description}] \\
					R^r \oplus R^r
				\end{tikzcd} \\
				5 &
				\begin{hexgrid}
					\foreach \y in {0,1,2}{
						\draw[gridline] (-0.5,\y) -- (2.5,\y);
					}
					\foreach \x in {0,1,2}{
						\draw[gridline] (\x,-0.5) -- (\x,2.5);
					}

					\fill[fillred] (0,1) -- (1,0) -- (1,1) -- cycle;

					\draw[bond] (1,2) -- (2,1);
					\draw[bond] (2,1) -- (2,0);
					\draw[bond] (2,0) -- (1,0);
					\draw[bond] (1,0) -- (0,1);
					\draw[bond] (0,1) -- (0,2);
					\draw[bond] (0,2) -- (1,2);

					\node[rednode] at (1,1) {}; 
					\node[bluenode] at (2,0) {}; 
					\node[graynode] at (1,2) {};
					\node[bluenode] at (0,1) {};
					\node[greennode] at (0,2) {}; 
					\node[greennode] at (1,0) {};
					\node[graynode] at (2,1) {};

					\draw[greenbond] (0,2) -- (1,0);
					\draw[bluebond] (0,1) -- (2,0);
				\end{hexgrid}
				& I \otimes Z
				& \begin{tikzcd}[ampersand replacement=\&, row sep=\diagrowsep, column sep=\diagcolsep]
					\textcolor{gray}{R^r \oplus R^r \oplus R^r \oplus R^r \oplus} R^r \textcolor{gray}{\oplus R^r}
					\arrow[d, "{
						{\color{ccblue}
							\begin{pmatrix}
								0 \\
								1
							\end{pmatrix}
						}
						{\color{ccgreen}
							\begin{pmatrix}
								1 \\
								0
							\end{pmatrix}
						}
						{\color{ccred}
							\begin{pmatrix}
								0 \\
								1
							\end{pmatrix}
						}
					}" {description}] \\
					R^r \oplus R^r
				\end{tikzcd} \\
				6 &
				\begin{hexgrid}
					\foreach \y in {0,1,2}{
						\draw[gridline] (-0.5,\y) -- (2.5,\y);
					}
					\foreach \x in {0,1,2}{
						\draw[gridline] (\x,-0.5) -- (\x,2.5);
					}

					\fill[fillred] (0,2) -- (1,1) -- (0,1) -- cycle;

					\draw[bond] (1,2) -- (2,1);
					\draw[bond] (2,1) -- (2,0);
					\draw[bond] (2,0) -- (1,0);
					\draw[bond] (1,0) -- (0,1);
					\draw[bond] (0,1) -- (0,2);
					\draw[bond] (0,2) -- (1,2);

					\node[rednode] at (1,1) {}; 
					\node[bluenode] at (2,0) {}; 
					\node[graynode] at (1,2) {};
					\node[bluenode] at (0,1) {};
					\node[graynode] at (0,2) {}; 
					\node[graynode] at (1,0) {};
					\node[graynode] at (2,1) {};

					\draw[bluebond] (0,1) -- (2,0);
				\end{hexgrid}
				& I \otimes Z
				& \begin{tikzcd}[ampersand replacement=\&, row sep=\diagrowsep, column sep=\diagcolsep]
					\textcolor{gray}{R^r \oplus R^r \oplus R^r \oplus R^r \oplus R^r \oplus} R^r
					\arrow[d, "{
						{\color{ccblue}
							\begin{pmatrix}
								0 \\
								1
							\end{pmatrix}
						}
						{\color{ccgreen}
							\begin{pmatrix}
								0 \\
								0
							\end{pmatrix}
						}
						{\color{ccred}
							\begin{pmatrix}
								0 \\
								1
							\end{pmatrix}
						}
					}" {description}] \\
					R^r \oplus R^r
				\end{tikzcd} \\ \hline
			\end{array}
			\end{equation*}
			\caption{Qubit-by-qubit mapping of a hexagon of the hexagonal color code.
			    Each qubit is mapped to qubits of the blue and green toric code copies and the red auxiliary system, as given by the corresponding column of the chain map in \Cref{fig:morphingcolorcodechainmorphism}.}
			\label{tab:morphingcolorcodequbitmap}
\end{table}


\begin{figure}[!htb]
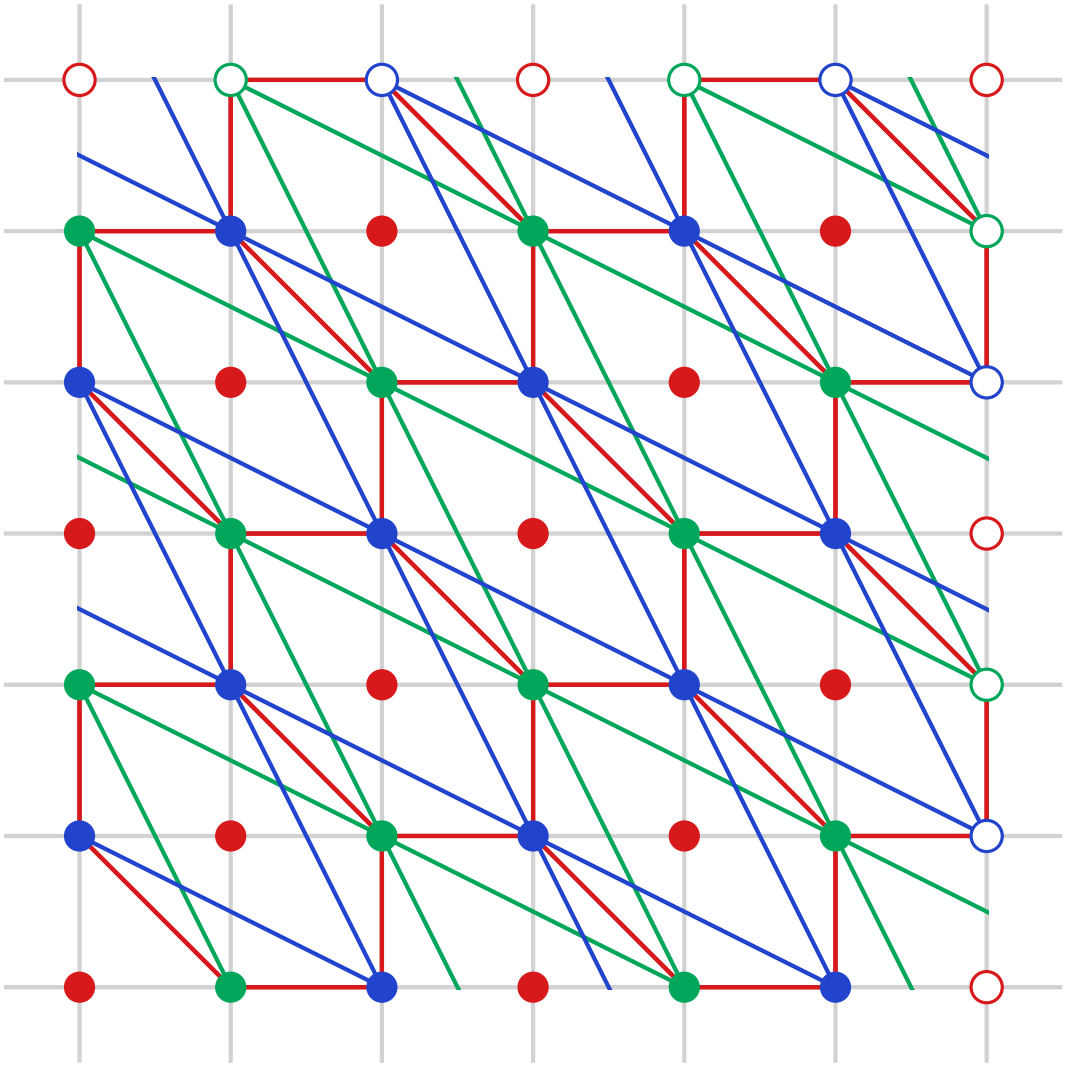

    \centering
    \begin{hexgrid}
        \foreach \y in {-1,0,1,2,3,4,5}{
            \draw[gridline, thick] (-1.5,\y) -- (5.5,\y);
        }
        \foreach \x in {-1,0,1,2,3,4,5}{
            \draw[gridline, thick] (\x,-1.5) -- (\x,5.5);
        }

        \def\l{6} 
        \def\m{6} 

        \begin{scope}
        \clip (-1.015,-1.015) rectangle (5.015,5.015);
        \foreach \sx in {-6,0,6}{
        \foreach \sy in {-6,0,6}{
        \begin{scope}[shift={(\sx,\sy)}]
        \foreach \y in {0,3}{
            \foreach \x in {0,1,2,3,4,5}{
                \draw[redbond] ({mod(\x+\y,\l)}, {mod(\x,\m)+1}) -- ({mod(\x+\y,\l)+1}, {mod(\x,\m)});
                \draw[redbond] ({mod(\x+\y,\l)+1}, {mod(\x,\m)}) -- ({mod(\x+\y,\l)+1}, {mod(\x,\m)-1});
                \draw[redbond] ({mod(\x+\y,\l)+1}, {mod(\x,\m)-1}) -- ({mod(\x+\y,\l)}, {mod(\x,\m)-1});
                \draw[redbond] ({mod(\x+\y,\l)}, {mod(\x,\m)-1}) -- ({mod(\x+\y,\l)-1}, {mod(\x,\m)});
                \draw[redbond] ({mod(\x+\y,\l)-1}, {mod(\x,\m)}) -- ({mod(\x+\y,\l)-1}, {mod(\x,\m)+1});
                \draw[redbond] ({mod(\x+\y,\l)-1}, {mod(\x,\m)+1}) -- ({mod(\x+\y,\l)}, {mod(\x,\m)+1});
            }
        }
        \end{scope}
        }
        }
        \end{scope}

        \begin{scope}
            \clip (-1.015,-1.015) rectangle (5.015,5.015);
            \foreach \c in {-1, 2, 5, 8, 11, 14}{
                \draw[greenbond] ({\c/2-15},30) -- ({\c/2+15},-30);
            }
             \foreach \c in {1, 4, 7, 10, 13}{
                \draw[greenbond] ({\c-40},20) -- ({\c+40},-20);
            }
            \foreach \c in {1, 4, 7, 10, 13}{
                \draw[bluebond] ({\c/2-15},30) -- ({\c/2+15},-30);
            }
             \foreach \c in {-1, 2, 5, 8, 11, 14}{
                \draw[bluebond] ({\c-40},20) -- ({\c+40},-20);
            }
        \end{scope}

        \foreach \y in {0,3}{
            \foreach \x in {1,2,3,4,5,6}{
                \foreach \dx/\dy/\col in {0/0/red, 1/-1/blue, -1/1/green}{
                    \pgfmathtruncatemacro{\vx}{mod(\x+\y+\dx+\l+1,\l)-1}
                    \pgfmathtruncatemacro{\vy}{mod(\x+\dy+\m+1,\m)-1}
                    \node[\col node] at (\vx,\vy) {};
                    \ifnum\vx=-1
                        \node[\col node, fill=white, draw=cc\col, line width=0.6pt] at (\vx+\l,\vy) {};
                    \fi
                    \ifnum\vy=-1
                        \node[\col node, fill=white, draw=cc\col, line width=0.6pt] at (\vx,\vy+\m) {};
                        \ifnum\vx=-1
                            \node[\col node, fill=white, draw=cc\col, line width=0.6pt] at (\vx+\l,\vy+\m) {};
                        \fi
                    \fi
                }
            }
        }
    \end{hexgrid}
    \captionof{figure}{Blue and green toric code copies obtained by morphing the hexagonal color code.
        Both live on tori with twisted boundary conditions.}
    \label{fig:morphingcolorcodetoriccodelattice}
\end{figure}

\end{document}